\documentclass[aps,prx,amsmath,amssymb,preprint,superscriptaddress,longbibliography]{revtex4-2}

\usepackage[margin=25mm]{geometry}
\usepackage{amsmath,amssymb,bm,mathtools}
\usepackage[nopatch=footnote]{microtype}
\usepackage{graphicx}
\usepackage[normalem]{ulem}

\newcommand{\dd}{\mathrm{d}}

\begin{document}

\title{Absolute thermodynamic limit to force sensing}
\author{Warwick P. Bowen}
\email{w.bowen@uq.edu.au}
\affiliation{The University of Queensland, St. Lucia, Queensland 4067, Australia}
\affiliation{ARC Centre of Excellence in Quantum Biotechnology, St. Lucia, Queensland 4067, Australia}

\author{Nishta Arora}
\affiliation{The University of Queensland, St. Lucia, Queensland 4067, Australia}
\affiliation{ARC Centre of Excellence in Quantum Biotechnology, St. Lucia, Queensland 4067, Australia}

\author{Nathaniel Bawden}
\affiliation{The University of Queensland, St. Lucia, Queensland 4067, Australia}
\affiliation{ARC Centre of Excellence in Quantum Biotechnology, St. Lucia, Queensland 4067, Australia}

\author{Benjamin J. Carey}
\affiliation{The University of Queensland, St. Lucia, Queensland 4067, Australia}
\affiliation{ARC Centre of Excellence in Quantum Biotechnology, St. Lucia, Queensland 4067, Australia}

\author{Chao Meng}
\affiliation{The University of Queensland, St. Lucia, Queensland 4067, Australia}
\affiliation{ARC Centre of Excellence in Quantum Biotechnology, St. Lucia, Queensland 4067, Australia}

\date{\today}

\begin{abstract}
Recent advances in nanomechanical engineering have dramatically reduced the dissipation of mechanical resonators, suppressing their thermal force noise. This raises fundamental questions about the ultimate limits of mechanical force sensing. Here, we derive an absolute thermodynamic limit from the fluctuation--dissipation theorem and establish the conditions under which it can be attained. We find that this limit is set by internal material dissipation and is independent of the dynamical response of the sensor, placing fundamental constraints on the benefits achievable through techniques such as dissipation dilution and soft clamping. State-of-the-art dissipation-diluted sensors fall many orders of magnitude short of the absolute limit. We discover that thermal forces driving different eigenmodes are correlated, and that these correlations strengthen with increasing dissipation dilution, driving single-mode force sensitivity progressively further from the absolute limit while providing opportunities for thermal noise cancellation. We show how exploiting these correlations through multimode measurements can enable near-optimal force sensitivity in a form of virtual soft clamping.  Localizing eigenmodes to enable phononic soft clamping introduces a further limitation, restricting the spatial extent over which correlated thermal forces can be cancelled. Our findings advance fundamental understanding of thermomechanical noise and open new avenues for improving the performance of mechanical systems through both their design and measurement, with implications for precision sensing, quantum technologies and experiments probing the foundations of physics.
\end{abstract}

\maketitle
\newpage

\section{Introduction}

The fluctuation--dissipation theorem is a cornerstone of statistical physics, connecting the fluctuations and dissipation of a physical system~\cite{CallenWelton1951,Kubo1957,kubo1966fluctuation}. It underpins our understanding of the thermodynamic limits of precision measurement. Over the past decade, advances in dissipation dilution, soft clamping and strain engineering have reduced the effective dissipation of nanomechanical resonators by many orders of magnitude~\cite{Engelsen2024,Sementilli2022,Tsaturyan2017,Ghadimi2018,Fedorov2019,Cupertino2024,Reetz2019}, allowing mechanical quality factors that exceed $10^{10}$~\cite{Beccari2022} and force sensing at sub-attonewton levels~\cite{Bereyhi2022,Moser2013,Fogliano2021,Tao2014}. These advances raise fundamental questions: is there an absolute thermodynamic limit to force sensitivity? If so, how can this limit be reached, how close are existing sensors to it, and what scope remains for improving sensitivity through mechanical engineering?

Here, we answer these questions by extending the fluctuation--dissipation framework, developing a general theory of optimal force sensing that exploits the information contained in the motion of the entire sensing body and the correlations between local thermal forces. We derive an absolute thermodynamic limit to force sensitivity that arises from internal material dissipation.
This limit is independent of the mechanical dynamics of the sensing body, being determined instead by its geometry and material dissipation together with the spatial distribution of the signal force. The theory applies broadly to reciprocal linear viscoelastic materials in thermal equilibrium, without requiring a particular microscopic model of dissipation or for the material or thermal baths to be Markovian. Our results show that mechanical structures that do not contribute to signal transduction cannot improve the absolute thermodynamic sensitivity limit. This places strict constraints on the fundamental benefits of dissipation dilution and soft clamping.

\begin{figure}[!htbp]
\centering
\includegraphics[width=\linewidth]{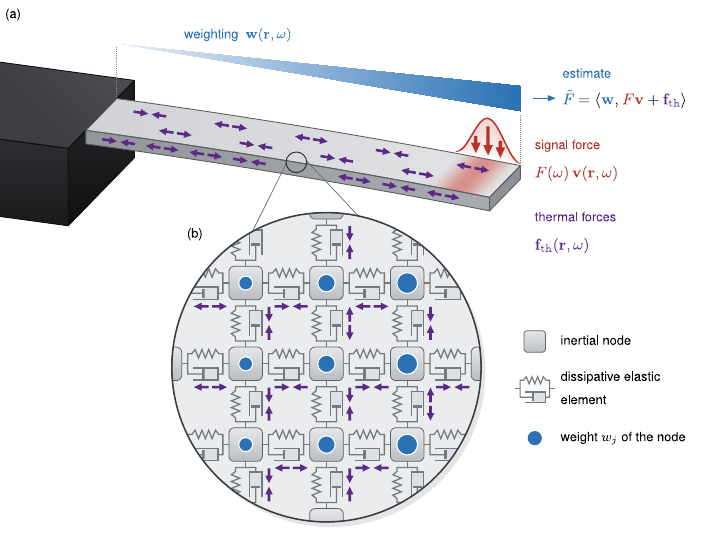} 
\caption{Illustration of a mechanical force sensor. ({\bf a}) A distributed signal force $F(\omega)\mathbf{v}(\mathbf{r},\omega)$ is applied to the sensing body (red arrows). 
Internal dissipation produces thermal forces $\mathbf{f}_{\rm th}(\mathbf{r},\omega)$ throughout the body, which act in equal and opposite pairs (purple arrows). The force estimate $\tilde{F}$ is given by weighting the combined signal and thermal driving force at each point with the estimator weighting field $\mathbf{w}(\mathbf{r},\omega)$ and integrating over the body. The blue band is one possible example weighting, with its thickness giving the weight at that position along the cantilever. The absolute thermodynamic limit is reached for the weighting  that maximizes the signal-to-noise.
({\bf b}) Microscopic node-and-bond model of the region circled in ({\bf a}). Inertial nodes are connected by dissipative elastic elements, drawn as a spring and a damper in parallel. Blue discs show the weight $w_j$ of each node. }
\label{fig:intro} 
\end{figure}

Conventional measurements of individual mechanical eigenmodes approach the absolute limit in some circumstances, but can also fall far short of it.
Dissipation-diluted nanomechanical resonators~\cite{Engelsen2024,Sementilli2022, Schmid2011} provide a particularly striking example.
We discover that dissipation dilution introduces thermal force correlations between eigenmodes that strengthen with increasing dilution. These correlations can be used to improve force sensitivity but currently are not, leaving achieved force sensitivities far from the absolute limit (e.g., Refs.~\cite{Unterreithmeier2010,VillanuevaSchmid2014}). We show how they can be exploited to recover near-optimal force sensitivity through a form of virtual soft clamping. Localizing eigenmodes using phononic crystal structures~\cite{Tsaturyan2017}, while allowing soft-clamping to reduce dissipation, also degrades sensitivity relative to the absolute limit. In this case, because it prevents cancellation of correlated thermal forces that extend across the resonator. Indeed, we find that state-of-the-art dissipation-diluted
resonators with localized modes~\cite{Beccari2022,Ghadimi2018,Cupertino2024} fall many orders of magnitude short of their absolute thermodynamic limits.

Low-noise mechanical resonators have broad applications. Their sensing applications range from nanoscale magnetic resonance imaging~\cite{Rugar2004,Degen2009,Fischer2019,Gisler2024} to ultrasensitive magnetic field~\cite{Forstner2012, gotardo2026silicon,Carey2026Ultrawide}, inertial~\cite{Krause2012,Bawden2025Precision,
Yazdi1998,
Krause2012, GuzmanCervantes2014, Zhou2021Accelerometer} and acoustic~\cite{BasiriEsfahani2019,Cao2026Ultrasound} sensing. They are also central to emerging quantum technologies, including quantum temperature standards~\cite{Purdy2015,Purdy2017}, quantum memories~\cite{Bozkurt2025, Kristensen2024, Wallucks2020}, and quantum interfaces between microwave and optical fields~\cite{Andrews2014, Mirhosseini2020, Urmey2025, Higginbotham2018, Bagci2014}, and to experiments probing the foundations of physics, such as searches for dark matter~\cite{Manley2021, DeyChowdhury2026} and tests of quantum collapse models~\cite{Vinante2016, Forstner2020, Vinante2020}. By establishing an absolute thermodynamic limit to force sensitivity, identifying how it can be improved through material and geometric design, and showing that 
thermal noise correlations can be exploited to reach it, our work opens new avenues to advance performance across this diverse range of applications.

\section{Force estimator thermal noise}
\label{sec:force_est_thermal_noise}

In its familiar form, the fluctuation--dissipation theorem relates the dissipation of a linear observable to the thermal-force fluctuations that drive it, imposing a fundamental thermal-noise limit on force sensitivity~\cite{CallenWelton1951,Kubo1957,kubo1966fluctuation,Saulson1990}. For a body with multiple degrees of freedom, however, thermal fluctuations measured through different observables are generally correlated. Previous work has demonstrated that these correlations can be exploited to reduce thermal noise in specific scenarios~\cite{SantamoreLevin2001,StriginVyatchanin2000,Cella2018}. This raises a more fundamental question: what is the absolute minimum thermal-force noise achievable when these correlations are exploited optimally, and what measurement strategy attains this limit?

To answer this question, we develop a theory for optimal mechanical force sensing in the presence of internal mechanical dissipation, beginning with a discretized reciprocal viscoelastic system consisting of multiple coupled linear mechanical degrees of freedom, and extending to a general linear continuum viscoelastic body. The underlying approach is more general, applying to linear measurements on any system for which the fluctuation--dissipation theorem is valid.

Figure~\ref{fig:intro} illustrates the physical picture behind our theory, taking the example of a cantilever.
The signal is applied as a spatially distributed force, while internal dissipation generates thermal forces throughout the body. Momentum conservation requires these thermal forces to be correlated~\cite{SharmaPatankar2004,Oliver2013}. This is evident in the node-and-bond model of Fig.~\ref{fig:intro}({\bf b}), where the dissipative bonds exert equal and opposite fluctuating forces on the two nodes that they connects. Our task is to determine how the forces across the body should be combined to optimally estimate the signal force given these correlations.

In the frequency domain, the restoring forces on the nodes are ${\bf f}_{\rm rest}=-{\bf K}(\omega)\,{\bf u}$, where $\bf u$ is a combined vector of their displacement vectors ${\bf u}_j$. ${\bf K}(\omega)={\bf K}'(\omega)+i{\bf K}''(\omega)$ is the complex mechanical stiffness matrix of the system, with storage and loss stiffness matrices, ${\bf K}'(\omega)$ and ${\bf K}''(\omega)$, accounting for elasticity and dissipation, respectively. In thermal equilibrium, the fluctuation--dissipation theorem relates the loss stiffness to the systems one-sided thermal-force cross-spectral-density matrix as~\cite{CallenBaraschJackson1952,KomoriEtAl2018}
\begin{equation}
{\bf S}_\mathrm{th}(\omega) \equiv \lim_{{\cal T}\rightarrow\infty}
\frac{2}{\cal T}
\left\langle {\bf f}_\mathrm{th}(\omega)\,
{\bf f}_\mathrm{th}^\dagger(\omega)\right\rangle
=\frac{4k_{\rm B}T}{\omega}{\bf K}''(\omega),
\label{eq:Sff_matrix}
\end{equation}
where $k_{\rm B}$ is Boltzmann's constant, $T$ is the temperature, $\omega$ is the angular frequency, and ${\bf f}_\mathrm{th}(\omega)$ is the frequency-domain vector of thermal forces acting on the nodes, related to the time-domain thermal forces ${\bf f}_{\rm th}(t)$ by the Fourier transform ${\bf f}_{\rm th}(\omega)=\int_{-\mathcal T/2}^{\mathcal T/2}{\bf f}_{\rm th}(t)\,e^{-i\omega t}\,dt$. The off-diagonal elements of ${\bf S}_\mathrm{th}(\omega)$ describe the correlations between thermal forces on different nodes. 

Consider now applying a scalar signal force $F(\omega)$ distributed across the body, so that the combined thermal and signal driving forces experienced by the nodes are
\begin{equation}
{\bf f}(\omega) = F(\omega) {\bf v}(\omega) + {\bf f}_\mathrm{th} (\omega), \label{eq:force_signal_as}
\end{equation}
where ${\bf v}(\omega)$ specifies the distribution of the signal force. Assuming that these forces can be perfectly measured, we may define the linear force estimator 
\begin{equation}
\tilde{F}(\omega) = {\bf w}^\dagger(\omega) {\bf f}(\omega), \label{eq:lin_f_est}
\end{equation}
where $\bf w$ is a vector of weights defining the contribution from each node.
Substituting  Eq.~\eqref{eq:force_signal_as} into this expression gives
\begin{equation}
\tilde{F}(\omega) = F(\omega) {\bf w}^\dagger (\omega) {\bf v}(\omega) + {\bf w}^\dagger (\omega) {\bf f}_\mathrm{th}(\omega).
\end{equation}

If no prior information is available about the signal force amplitude, any bias causes the estimation error to diverge when averaged over the unbounded range of possible amplitudes~\cite{Kay1993}. We therefore require that the estimator is unbiased, imposing the normalization
\begin{equation}
{\bf w}^\dagger (\omega) {\bf v} (\omega) =1,\label{unbiasedness_condition_simple_discrete}
\end{equation}
so that
\begin{equation}
\tilde{F}(\omega) = F(\omega) + {\bf w}^\dagger (\omega) {\bf f}_\mathrm{th}(\omega).
\end{equation}
The corresponding one-sided estimator-weighted thermal force-noise spectrum follows directly:
\begin{equation}
S_\mathrm{th}({\bf w}, \omega) = \lim_{{\cal T}  \rightarrow \infty} \frac{2}{\cal T} \left \langle \left ( {\bf w}^\dagger (\omega) {\bf f}_\mathrm{th} (\omega) \right ) \, \left (  {\bf w}^\dagger (\omega) {\bf f}_\mathrm{th} (\omega)\right )^\dagger \right \rangle\\ 
={\bf w}^{\dagger}(\omega){\bf S}_\mathrm{th}(\omega){\bf w}(\omega).
\label{eq:weighted_force_noise}
\end{equation}
Using Eq.~(\ref{eq:Sff_matrix}) therefore gives
\begin{equation}
S_\mathrm{th}({\bf w}, \omega)=\frac{4k_{\rm B}T}{\omega}{\bf w}^{\dagger}(\omega){\bf K}''(\omega){\bf w}(\omega).
\label{eq:SFF_discrete}
\end{equation}

At thermal equilibrium, thermal fluctuations are stationary, so that the cross-correlations between their Fourier components at distinct frequencies vanish in the limit of long measurement times~\cite{BendatPiersol2010}. Since the noise variance of a linear estimator depends only on these correlations, its minimization can be performed independently at each frequency, with estimates subsequently combined using standard matched-filtering methods when the signal waveform is known~\cite{Kay1993,AllenEtAl2012}. Henceforth, we therefore limit our analysis to estimation of a harmonic force at a single frequency $\omega$. For notational succinctness, we omit frequency arguments wherever unambiguous, retaining them for power spectral densities, stiffness quantities, and local material and strain fields.

\subsection{Illustrative example: a two-mass force sensor}
\label{subsec:two-mass}

\begin{figure}[htbp]
\centering
\includegraphics[width=\textwidth]{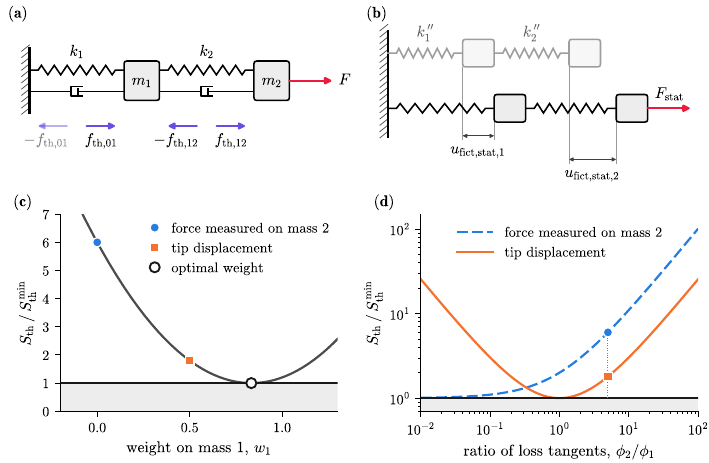}
\caption{Two-mass model of a force sensor. ({\bf a}) Two masses are connected in series to a rigid support by dissipative springs with complex stiffnesses $k_1(\omega)$ and $k_2(\omega)$. The signal force $F$ acts on mass~2. Each spring exerts equal and opposite thermal forces, $\pm f_{\mathrm{th},01}$ and $\pm f_{\mathrm{th},12}$, on the bodies at its ends. ({\bf b}) Fictitious static chain used to determine the optimal weights. The static stiffnesses of the springs ($k_1'(0)$ and $k_2'(0)$) are set equal to the loss stiffnesses $k_1''(\omega)$ and $k_2''(\omega)$, and a static force $F_{\mathrm{stat}}$ is applied to mass~2. The resulting static deformation gives $\mathbf{w}_{1,\mathrm{opt}}=\mathbf{u}_{\mathrm{fict,stat},1}/u_{\mathrm{fict,stat},2}$.
({\bf c},{\bf d}) Thermal-force noise of the two-mass chain relative to the absolute limit of Eq.~(\ref{eq:toy_limit}), for $k_1'=k_2'$ and small loss ($k_j'\gg k_j''\ \forall\, j$). ({\bf c}) Noise as a function of the weight $w_1$ given to the force on mass 1, when $k_2''=5k_1''$. The
symbols mark the estimate obtained by measuring only the force on mass 2 ($w_1=0$, blue circle), a `tip-displacement measurement' ($w_1=1/2$, orange square), corresponding to a displacement measurement on mass 2, and the optimal weight ($w_1=5/6$, hollow black circle).
({\bf d}) Relative thermal-force noise as a function of the ratio of the loss tangents for force (blue) and displacement (orange) measurement on mass 2, respectively. The symbols mark the case shown in ({\bf c}).}
\label{fig:toy_chain}
\end{figure}

Before transitioning to a continuum model, we illustrate the central ideas with a simple system: a linear chain of two masses, one connected to a rigid substrate and the other subject to the signal force. The connecting bonds between masses and substrate are modeled by dissipative springs, as shown in Fig.~\ref{fig:toy_chain}({\bf a}).
This can be regarded as a simplified model of the cantilever in Fig.~\ref{fig:intro}. 

We describe each spring by a complex stiffness $k_j(\omega)=k_j'(\omega)+ik_j''(\omega)$, with storage stiffness $k_j'(\omega)$, loss stiffness $k_j''(\omega)$, and loss tangent $\phi_j(\omega)=k_j''/k_j'$. In the frequency domain, the restoring forces on the two masses are $f_{\rm rest,1}=-k_1  u_1  +k_2  (u_2   -u_1  )$ and $f_{\rm rest,2}=-k_2 (u_2-u_1)$, where $u_1(\omega)$ and $u_2(\omega)$ are their (frequency-domain) displacements.
Writing these in the form ${\bf f}_{\rm rest}=-{\bf K}(\omega)\,{\bf u}$, with $\mathbf{u} \equiv (u_1,u_2)^{\rm T}$, we identify the complex stiffness matrix
\begin{equation}
{\bf K}(\omega)=
\begin{pmatrix}
k_1+k_2 & -k_2\\
-k_2 & k_2
\end{pmatrix},
\label{eq:toy_K}
\end{equation}
which exhibits the off-diagonal elements expected due to the equal-and-opposite thermal forces on spring 2. 
From Eq.~\eqref{eq:Sff_matrix}, the thermal-force cross-spectral-density matrix is
\begin{equation}
{\bf S}_{\mathrm{th}}(\omega)
=\frac{4k_{\mathrm B}T}{\omega}{\bf K}''(\omega)
=\frac{4k_{\mathrm B}T}{\omega}
\begin{pmatrix}
k_1''+k_2'' & -k_2''\\
-k_2'' & k_2''
\end{pmatrix}.
\label{eq:toy_Sth}
\end{equation}
$f_{\mathrm{th},1}=f_{\mathrm{th},01}-f_{\mathrm{th},12}$ and $f_{\mathrm{th},2}=f_{\mathrm{th},12}$. The fluctuating force generated by spring~2 contributes to the thermal forces acting on both masses, with opposite sign, giving rise to the correlations.

Since the signal force acts only on mass~2, its distribution is $\mathbf{v} \equiv (v_1,v_2)^{\rm T}=(0,1)^{\rm T}$. The unbiasedness condition of Eq.~\eqref{unbiasedness_condition_simple_discrete} therefore fixes $w_2=1$, leaving free the weight $w_1$ given to the force on mass~1, on which no signal acts. From Eq.~\eqref{eq:SFF_discrete}, the estimator-weighted thermal-force noise spectrum is then
\begin{equation}
S_{\mathrm{th}}(\mathbf{w},\omega)
=\frac{4k_{\mathrm B}T}{\omega}
\left ( k_1''(\omega) \, |w_1|^2+k_2''(\omega) \, |1-w_1|^2\right ). \label{eq:toy_noise}
\end{equation}
Each spring contributes to the estimator loss-stiffness in proportion to its loss stiffness and to the squared difference between the weights at its two ends, with the substrate carrying zero weight because its reaction force is inaccessible.

One might naturally expect the best estimate to be obtained by measuring only the force on the mass to which the signal is applied. This corresponds to $w_1=0$, for which the noise is $S_{\mathrm{th}}(\mathbf{w},\omega)=4k_{\mathrm B}Tk_2''(\omega)/\omega$. However, because the thermal forces on the two masses are correlated, giving some weight to the force on mass~1 cancels part of the thermal force of spring~2, at the expense of adding a contribution from spring~1. Minimizing Eq.~\eqref{eq:toy_noise} with respect to $w_1$ gives
\begin{equation}
w_{1,\mathrm{opt}}=\frac{k_2''}{k_1''+k_2''},
\qquad
S_{\mathrm{th}}^{\mathrm{min}}(\omega)
=\frac{4k_{\mathrm B}T}{\omega} \left (
\frac{k_1''k_2''}{k_1''+k_2''} \right ),
\label{eq:toy_limit}
\end{equation}
lower by a factor of $1+k_2''/k_1''$ than for a measurement of mass 2 alone
(Fig.~\ref{fig:toy_chain}({\bf c})). 
Since no unbiased linear combination of $f_1$ and $f_2$ has lower thermal-force noise, Eq.~(\ref{eq:toy_limit}) is the absolute thermodynamic limit to force sensing for this system under the assumptions of our analysis, and the weights $w_{1,\mathrm{opt}}$ and $w_2 = 1$ form the optimal weighting vector $\mathbf{w}_{\mathrm{opt}}$. Notably, Eq.~\eqref{eq:toy_limit} depends only on the loss stiffnesses of the two springs, and not their masses, storage stiffnesses or mechanical resonance frequencies. The absolute limit is therefore independent of the conservative dynamics of the system. We find later, in Section~\ref{sec:optimal_weighting_field}, that this is a general property.

Figure~\ref{fig:toy_chain}({\bf c}) shows the thermal-force noise of Eq.~\eqref{eq:toy_noise} as a function of $w_1$, for a chain in which the loss stiffness of spring~2 is five times that of spring~1. A measurement of the force on mass~2 alone ($w_1=0$) has six times the minimum noise. As $w_1$ increases, more of the thermal force of spring~2 is excluded and more of that of spring~1 is admitted. Their sum is smallest at $w_{1,\mathrm{opt}}=k''_2/(k''_1+k''_2)=5/6$, where the absolute limit is
reached. Beyond this the noise rises again. At $w_1=1$, the thermal force noise of spring~2 makes no contribution, but the sensitivity is 20\% above the absolute limit. 

It turns out that the optimal weights can be obtained by solving a simple static mechanics problem. 
Consider the fictitious elastic chain shown in Fig.~\ref{fig:toy_chain}({\bf b}), which retains the geometry and boundary conditions of the real chain but replaces each spring's static stiffness with its loss stiffness at the sensing frequency ($k_j'(0) \rightarrow k_j''(\omega)$).
Subjecting mass~2 of this fictitious chain to a static force $F_{\mathrm{stat}}$ produces the equilibrium deformation
\begin{equation}
u_{\mathrm{fict,stat},1}=\frac{F_{\mathrm{stat}}}{k_1''},
\qquad
u_{\mathrm{fict,stat},2}
=F_{\mathrm{stat}}\left(\frac{1}{k_1''}+\frac{1}{k_2''}\right).
\end{equation}
Normalizing this deformation to satisfy the unbiasedness condition yields precisely the optimal weights derived above, $\mathbf{w}_{\mathrm{opt}}=\mathbf{u}_{\mathrm{fict, stat}}/u_{\mathrm{fict,stat},2}$. We generalize this in Section~\ref{sec:optimal_weighting_field}, showing that the optimal weighting field for any linear viscoelastic force sensing body can be determined in the same manner.

In most experiments, we measure displacements of the sensing body rather than directly measuring the forces acting on it. Here, we consider a measurement of the displacement of mass~2, analogous to a measurement of the tip displacement of a cantilever. In the quasistatic regime, where inertial forces are negligible, this displacement is $u_2=(f_1+f_2)/k_1+f_2/k_2$. Normalizing by the response to the signal force gives the unbiased force estimator
\begin{equation}
\tilde{F}=\frac{u_2}{1/k_1+1/k_2}
=F+\left ( \frac{k_2}{k_1+k_2} \right ) f_{\rm th,1}+f_{\rm th,2}.
\end{equation}
Comparing with Eq.~\eqref{eq:lin_f_est}, we identify the estimator weights as $w_2=1$ and $w_1=k_2^*/(k_1^*+k_2^*)\simeq k_2'/(k_1'+k_2')$, where the approximation holds in the weak-loss regime ($k_j' \gg k_j'' \, \, \forall \, j$). Notably, in contrast to the optimal estimator, the weighting of the thermal forces in a conventional tip-displacement measurement is determined predominantly by the storage stiffnesses rather than the loss stiffnesses. Consequently, a conventional tip-displacement measurement will not, in general, reach the absolute thermodynamic limit.

Substituting the exact complex weights into Eq.~\eqref{eq:toy_noise}
gives the thermal-force noise spectrum for the tip-displacement
measurement
\begin{equation}
S_{\mathrm{th}}^{\mathrm{tip}}(\omega)
=\frac{4k_{\mathrm B}T}{\omega}
\operatorname{Im}\left[\frac{k_1k_2}{k_1+k_2}\right],
\label{eq:toy_tip}
\end{equation}
consistent with applying the fluctuation--dissipation theorem directly to the single observable $u_2$. Comparing with Eq.~\eqref{eq:toy_limit} gives, to leading order in the loss tangents,
\begin{equation}
\frac{S_{\mathrm{th}}^{\mathrm{tip}}(\omega)}
{S_{\mathrm{th}}^{\mathrm{min}}(\omega)}
\simeq 1+\frac{k_1'k_2'}{(k_1'+k_2')^2}
\frac{(\phi_1-\phi_2)^2}{\phi_1\phi_2} \ge 1.
\label{eq:toy_ratio}
\end{equation}
Evidently, the conventional tip-displacement measurement reaches the absolute limit only if the two springs have the same loss tangent, and is increasingly degraded as the difference between loss tangents grows. 

Figure~\ref{fig:toy_chain}({\bf d}) contrasts the absolute limit to the sensitivities achievable from both displacement and force measurements on mass 2 (solid orange and dashed blue curves, respectively) as a function of the ratio of loss tangents. The displacement
measurement corresponds to a weighting, $w_1=1/2$. Its noise reaches the absolute limit only for $\phi_2=\phi_1$ and, for  a large difference in loss tangents, grows in proportion to the ratio of the larger to smaller loss tangent. The force measurement approaches the absolute limit only when spring~2 is much less lossy than spring~1; it is already twice the limit for equal loss tangents, and is better than the tip-displacement measurement only for $\phi_2<\phi_1/3$. The symbols mark
the achievable force sensitivities for the ratio of loss tangents used in
Fig.~\ref{fig:toy_chain}({\bf c}), for which the tip-displacement measurement has 1.8 times the minimum noise and the force measurement six times.

This simple example illustrates the distinction between the absolute thermodynamic force-sensitivity limit, which is set by the internal dissipation, and the sensitivity of a particular measurement, which also depends on the mechanical response. 
In the following sections, we generalize it to continuous linear viscoelastic sensing bodies and investigate measurement strategies that allow the absolute limit to be approached.

\subsection{Continuum formulation}

The expression \({\bf w}^{\dagger}{\bf K}''(\omega){\bf w}\) in Eq.~\eqref{eq:SFF_discrete} has the same mathematical form as the familiar discrete expression for the elastic strain energy, which is proportional to \({\bf u}^{\dagger} {\bf K}'(\omega){\bf u} \).
When going from discrete to continuous domains for a linear viscoelastic body with internal dissipation, it is standard to transform this into a continuous integral over the volume of the body~\cite{Hughes1987,Bathe1996}:
\begin{equation}
{\bf u}^{\dagger}{\bf K}'(\omega){\bf u}\longrightarrow\int_V{\boldsymbol\epsilon}^*({\bf u}):{\bf C}'({\bf r},\omega):{\boldsymbol\epsilon}({\bf u})\,dV
\label{eq:continuum_Kp_displacement}
\end{equation}
where ${\bf C}'({\bf r},\omega)$ is the storage-stiffness tensor, $\bf u ({\bf r}, \omega)$ on the right-hand side is now a continuous vector deformation field throughout the material, $\bf r$ is the position within the body, and ${\boldsymbol\epsilon}({\bf u})$ is the linear-elastic strain operator. 
This is defined for an arbitrary complex vector field ${\bf a}({\bf r},\omega)$ as
\begin{equation}
\boldsymbol{\epsilon}({\bf a}) \equiv \tfrac12[\nabla{\bf a}+(\nabla{\bf a})^T]. \label{eq:strain_op}
\end{equation}

The transformation in Eq.~\eqref{eq:continuum_Kp_displacement} is the real component of the more general complex transformation of ${\bf u}^{\dagger}{\bf K}(\omega){\bf u}$.  The loss component, ${\bf u}^{\dagger}{\bf K}''(\omega){\bf u}$, is proportional to the dissipated energy, and is transformed into
\begin{equation}
{\bf u}^{\dagger}{\bf K}''(\omega){\bf u}\longrightarrow\int_V{\boldsymbol\epsilon}^*({\bf u}):{\bf C}''({\bf r},\omega):{\boldsymbol\epsilon}({\bf u})\,dV,
\label{eq:continuum_Kpp_displacement}
\end{equation}
where ${\bf C}''({\bf r},\omega)$ is the loss-stiffness tensor and, combined, ${\bf C}({\bf r},\omega) = {\bf C}'({\bf r},\omega) + i{\bf C}''({\bf r},\omega)$ is the complex elastic-stiffness tensor. 

We apply the same correspondence to the estimate weighting vector ${\bf w}$:
\begin{equation}
{\bf w}^{\dagger}{\bf K}''(\omega){\bf w}\longrightarrow\int_V{\boldsymbol\epsilon}^*({\bf w}):{\bf C}''({\bf r},\omega):{\boldsymbol\epsilon}({\bf w})\,dV,
\label{eq:continuum_Kpp}
\end{equation}
where the estimate weights $\bf w ({\bf r},\omega)$ are now a continuous vector field. With this transformation to a continuum description, the drive force, estimator and unbiasedness condition (Eqs.~\eqref{eq:force_signal_as},~\eqref{eq:lin_f_est}~and~\eqref{unbiasedness_condition_simple_discrete}) become  
\begin{eqnarray}
& {\bf f}({\bf r},\omega) = F(\omega) {\bf v}({\bf r},\omega) + {\bf f}_\mathrm{th}({\bf r}, \omega) \label{eq:force_signal_as_cont}  \hspace{4.5mm} & \mathrm{(drive \, \, force)}\\
& \tilde F (\omega) = \left \langle {\bf w}({\bf r},\omega), {\bf f} ({\bf r},\omega) \right \rangle  \hspace{4.5mm} & \mathrm{(estimator)} \label{eq:force_est_gen}\\
& \left \langle {\bf w}({\bf r},\omega), {\bf v}({\bf r},\omega) \right \rangle = 1  \hspace{4.5mm} & \mathrm{(unbiasedness \, \, condition)},\label{unbiasedness_condition_simple_cont}
\end{eqnarray}
where the force distribution $\bf v ({\bf r},\omega)$, thermal force ${\bf f}_\mathrm{th}({\bf r}, \omega)$, and drive force ${\bf f}({\bf r},\omega)$ are also now  continuous vector fields, and for notational succinctness we have introduced the overlap integral between any two complex vector fields ${\bf a} ({\bf r},\omega)$ and ${\bf b} ({\bf r},\omega)$:
\begin{equation}
\left \langle {\bf a}, {\bf b} \right \rangle \equiv \int_V {\bf a}^* \cdot {\bf b} \, \, dV.  \label{eq:gen_overlap}
\end{equation}
It is useful to note that, when ${\bf a} ({\bf r},\omega)$ is a force distribution such as $\bf v ({\bf r},\omega)$, with inverse-volume units, and ${\bf b} ({\bf r},\omega)$ the resulting physical deformation,
\begin{equation}
q({\bf a},{\bf b}) = \left \langle {\bf a}, {\bf b} \right \rangle \label{eq:gen_disp}
\end{equation}
is the associated scalar generalized displacement.

Unlike the displacement field \({\bf u}\), the estimator weighting field \({\bf w}\) is dimensionless. Consequently, the integral in Eq.~\eqref{eq:continuum_Kpp} has units of stiffness rather than energy. We therefore define the {\it estimator loss-stiffness}:
\begin{equation}
k''({\bf w}, \omega) \equiv  \int_V{\boldsymbol\epsilon}^*({\bf w}):{\bf C}''({\bf r},\omega):{\boldsymbol\epsilon}({\bf w})\,dV. \label{eq:sdgfwef}
\end{equation}
Inserting Eq.~\eqref{eq:sdgfwef} into Eq.~\eqref{eq:SFF_discrete}, the estimator-weighted thermal force noise is then:
\begin{equation}
S_\mathrm{th}({\bf w}, \omega)=\frac{4k_{\rm B}T}{\omega}k''({\bf w},\omega).
\label{eq:SFF_continuum}
\end{equation}
This expression implicitly accounts for the correlations between thermal forces generated by internal viscoelastic dissipation, discussed above. As illustrated in our simple two-mass example of Section~\ref{subsec:two-mass}, these correlations 
can be exploited to improve force estimation: thermal noise from neighbouring regions cancels if weighted equally, while differences in weighting lead to incomplete cancellation. Consequently, slowly varying weighting fields generally produce lower thermal-force noise. This is reflected mathematically in Eq.~\eqref{eq:sdgfwef}, where the thermal-force noise depends on the gradient of the weighting field through the strain operator (Eq.~\eqref{eq:strain_op}), rather than directly on the weighting field itself.

\section{Absolute thermodynamic limit to force sensing}
\label{sec:optimal_weighting_field}

Following our approach in Section~\ref{subsec:two-mass}, we define the absolute thermodynamic limit to force sensing as the minimum of Eq.~\eqref{eq:SFF_continuum} over all weighting fields that satisfy the unbiasedness condition of Eq.~\eqref{unbiasedness_condition_simple_cont}:
\begin{eqnarray}
S_\mathrm{th}^{\rm min}(\omega) &=& \frac{4k_BT}{\omega}\min_{\langle {\bf w}, {\bf v} \rangle=1}k''({\bf w}, \omega) \label{SFF_min_minimization}\\
&=&  \frac{4k_BT}{\omega} k''({\bf w}_\mathrm{opt}, \omega), \label{SFF_min_minimization_opt} 
\end{eqnarray}
where ${\bf w}_\mathrm{opt}$ is the optimal weighting field.
This absolute limit applies to any sensing body in thermal equilibrium whose mechanical response is linear, passive and reciprocal, and whose dissipation can be represented by a local loss-stiffness tensor ${\bf C}''({\bf r},\omega)$.
It is valid for all equilibrium thermal baths with Gaussian thermal-force statistics. This includes any bath that interacts with the system via linear dissipative and fluctuating forces, irrespective of the microscopic bath dynamics and including memory-dependent dissipation~\cite{Reimann2001}. More broadly, even when the instantaneous thermal forces are non-Gaussian, the central limit theorem causes their Fourier amplitudes to approach Gaussian statistics over sufficiently long measurement times, provided that the thermal forces are stationary, ergodic, and have finite variance, and that the distant past contains no information about their present values~\cite{PeligradWu2010}. Consequently, the absolute limit also applies asymptotically to force estimation based on these Fourier amplitudes, even when the underlying thermal forces are non-Gaussian.

The restriction to Gaussian thermal noise is required for Eq.~\eqref{SFF_min_minimization_opt} to represent an absolute limit over all possible estimation strategies because the thermal-force covariance then contains all statistical information needed for optimal estimation. For non-Gaussian noise, nonlinear estimators may exploit higher-order statistics to achieve lower estimation error~\cite{Kay1993}.
However, since the thermal-force noise of linear estimators depends only on the covariance, Eq.~\eqref{SFF_min_minimization_opt} remains the minimum thermal-force noise achievable by linear estimation, irrespective of any higher-order thermal-force statistics~\cite{Kay1993}.

\subsection{Rigid-body motion}
\label{sec:regid_mot}

Fluctuation-dissipation imposes no thermal force noise on rigid-body translational or rotational modes because rigid-body motions introduce no internal deformations and therefore no internal dissipation.  Consequently, if any component of the signal force couples to such modes, the absolute thermodynamic force-sensitivity limit is zero:
\begin{equation}
S_\mathrm{th}^{\rm min, rigid}(\omega) = 0.
\end{equation}
For example, if the signal force coupled to rigid-body translation, a uniformly weighted sum of the forces across the body would include a component of signal. On the other hand, since the thermal forces due to internal dissipation  conserve momentum the same weighting would include no net thermal force so that the signal could be perfectly resolved.

Henceforth, we consider cases where the signal force cannot excite rigid-body modes. This includes forces with zero net force and torque, such as forces arising from internal tension. It also includes the common practical situation in which the sensing body is attached to a much larger substrate, providing effectively fixed boundary conditions that prevent rigid-body motion. 

\subsection{Optimal weighting field}
\label{sec:opt_weight_field}

\begin{figure}[!htbp]
\centering
\includegraphics[width=0.95\linewidth]{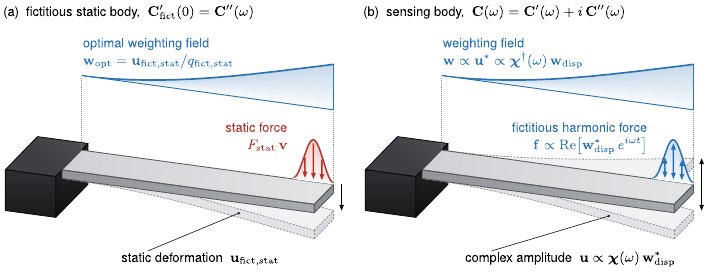}
\caption{Fictitious constructions used to determine $({\bf a})$ the optimal force-estimator weighting field ${\bf w}_\mathrm{opt}$, and $({\bf b})$ the force-estimator weighting field $\bf w$ associated with a particular displacement readout distribution ${\bf w}_\mathrm{disp}$. In $({\bf a})$, a fictitious body is constructed, with the same geometry and boundary conditions as the sensing body but with its static  ($\omega=0$) elastic stiffness replaced with its loss stiffness at $\omega$. When applied to this body, a static force with distribution equal to the force distribution $\bf v$ results in a static deformation that, appropriately normalized, equals the optimal weighting field ${\bf w}_\mathrm{opt}$.  In $({\bf b})$, the actual sensing body is driven at frequency $\omega$ by a fictitious force with distribution matching the displacement readout distribution. The complex amplitude distribution of the resulting oscillation, again appropriately normalized, equals the associated force-estimator weighting field $\bf w$.}
\label{fig:fictitious_methods} 
\end{figure}

Our task is now to find the optimal weighting field ${\bf w}_\mathrm{opt}$ for cases where there is no rigid-body motion. We begin by establishing a relationship between the estimator loss-stiffness $k''({\bf w},\omega)$ and the potential energy of a fictitious body. This body has the geometry and boundary conditions of the sensing body but, inspired by our observations in Section~\ref{subsec:two-mass}, its static elastic-stiffness tensor is set equal to the loss-stiffness tensor of the real body at the measurement frequency, i.e.:
\begin{equation}
{\bf C}'_{\rm fict}({\bf r},0)={\bf C}''({\bf r},\omega).
\end{equation}
We subject the fictitious body to a static force with arbitrary real amplitude $F_{\rm stat}$ and complex distribution ${\bf v} = {\bf v}^R + i {\bf v}^I$, where throughout we use the superscripts $R$ and $I$ to respectively label the real and imaginary parts of the associated complex field. Since ${\bf v}$ may be complex, we use the complex displacement field ${\bf u} = {\bf u}^R + i {\bf u}^I$ to represent the corresponding static deformation. This is mathematical shorthand for two independent real static problems for which the forces $F_{\rm stat} {\bf v}^R$ and $F_{\rm stat} {\bf v}^I$ respectively introduce real deformations ${\bf u}^R$ and ${\bf u}^I$, made possible by the linearity of the governing equations.

The strain energy of a body under a real static deformation ${\bf u}_\mathrm{real}$ is
\begin{equation}
U({\bf u}_\mathrm{real},0)=\frac{1}{2}\int_V{\boldsymbol\epsilon}({\bf u}_\mathrm{real}):{\bf C}'({\bf r},0):{\boldsymbol\epsilon}({\bf u}_\mathrm{real})\,dV. \label{eq:strain_energy}
\end{equation}
For the fictitious body, we replace ${\bf C}'({\bf r},0)$ with ${\bf C}''({\bf r},\omega)$. The total static strain energy of the fictitious body is then
\begin{eqnarray}
U_{\rm fict}({\bf u},\omega) & =& U({\bf u}^R,\omega) + U({\bf u}^I,\omega) \label{eq:asgaergbbd}\\
& =& \frac{1}{2}\int_V{\boldsymbol\epsilon}^*({\bf u}):{\bf C}''({\bf r},\omega):{\boldsymbol\epsilon}({\bf u})\,dV\label{eq:asgaergb}\\
&=& \frac{1}{2}k''({\bf u},\omega), \label{eq:asgaergbb}
\end{eqnarray}
where we have employed Eq.~\eqref{eq:sdgfwef}, and to reach 
Eq.~\eqref{eq:asgaergb} we have used the fact that, for a reciprocal 
viscoelastic material, ${\bf C}''({\bf r},\omega)$ is real and major 
symmetric~\cite{Kubo1957,Muhlestein2016}, so that ${\boldsymbol\epsilon}({\bf u}^R):{\bf C}''({\bf r},\omega):{\boldsymbol\epsilon}({\bf u}^I)={\boldsymbol\epsilon}({\bf u}^I):{\bf C}''({\bf r},\omega):{\boldsymbol\epsilon}({\bf u}^R)$.

The total work required to introduce the static deformation is
\begin{eqnarray}
W_\mathrm{fict}({\bf u}) &=& F_\mathrm{stat} \, q({\bf v}^R,{\bf u}^R) + F_\mathrm{stat} \, q({\bf v}^I,{\bf u}^I),\\
&=& F_\mathrm{stat}\operatorname{Re} \left [q_\mathrm{fict} \right ],
\end{eqnarray}
where the generalized displacement $q ({\bf a},{\bf b})$ is defined in Eq.~\eqref{eq:gen_disp}, we have defined the complex generalized displacement of the fictitious body $q_\mathrm{fict} \equiv q ({\bf v},{\bf u})=\langle{\bf v},{\bf u}\rangle$, and we have used the relation $\operatorname{Re} \left [ \langle{\bf v},{\bf u}\rangle \right ]=\langle{\bf v}^R,{\bf u}^R\rangle+\langle{\bf v}^I,{\bf u}^I\rangle$.
The corresponding total potential energy, accounting for the required work, is
\begin{eqnarray}
\Pi_\mathrm{fict}({\bf u},\omega) &=& U_{\rm fict}({\bf u},\omega)- W_\mathrm{fict}({\bf u}) \\
&=& \frac{1}{2}k''({\bf u},\omega) -F_{\rm stat}\operatorname{Re} \left [q_\mathrm{fict}  \right ].
\end{eqnarray}

We now show that minimizing this potential energy is equivalent to minimizing the estimator loss-stiffness under the unbiasedness constraint. Writing ${\bf u}=q_\mathrm{fict} {\bf w}$, where ${\bf w}$ satisfies the unbiasedness condition of Eq.~\eqref{unbiasedness_condition_simple_cont}, the total potential energy is
\begin{equation}
\Pi_\mathrm{fict}({\bf u},\omega)=\frac{|q_\mathrm{fict} |^2}{2}k''({\bf w},\omega)-F_{\rm stat}\operatorname{Re} \left [ q_\mathrm{fict}  \right ].
\end{equation}
Minimizing this expression over the complex generalized displacement $q_\mathrm{fict} $ gives
\begin{equation}
\min_{q_\mathrm{fict}} \left [ \Pi_\mathrm{fict}({\bf u},\omega) \right ]=-\frac{F_{\rm stat}^2}{2k''({\bf w},\omega)},
\end{equation}
where we have used the fact that $k''({\bf w},\omega)$ is real, as evident from Eqs.~\eqref{eq:asgaergbbd}~and~\eqref{eq:asgaergbb}. Passivity requires $k''({\bf w},\omega)>0$, so that the minimum potential energy becomes more negative as the estimator loss-stiffness decreases. Consequently, minimizing the fictitious potential energy over all displacement fields is equivalent to minimizing $k''({\bf w},\omega)$ over all unbiased weighting fields.

By the principle of minimum potential energy, the fictitious potential energy is minimized when the deformation is equal to the static equilibrium deformation ${\bf u}_{\rm fict,stat}$ of the fictitious body under the force $F_{\rm stat}{\bf v}$. The corresponding normalized weighting field,
\begin{equation}
{\bf w}_{\rm fict, stat}=\frac{{\bf u}_{\rm fict, stat}}{q_{\rm fict, stat}}, \label{eq:q_static_doubleprime}
\end{equation}
therefore  minimizes the estimator loss-stiffness, with $q_{\rm fict, stat} \equiv \langle{\bf v},{\bf u}_{\rm fict, stat}\rangle$ satisfying the unbiasedness condition. Thus, ${\bf w}_\mathrm{opt}={\bf w}_{\rm fict, stat}$, and the absolute thermodynamic force-sensitivity limit of Eq.~\eqref{SFF_min_minimization_opt} becomes
\begin{equation}
S_\mathrm{th}^{\rm min}(\omega)=\frac{4k_BT}{\omega}k''({\bf w}_{\rm fict, stat},\omega). \label{SFF_min_minimization_opt_2}
\end{equation}
This is a primary result of the paper: the absolute thermodynamic limit to force sensitivity is determined by the static deformation of a fictitious body whose elastic stiffness at zero frequency is set equal to the loss stiffness of the real body at the measurement frequency. The fictitious deformation is calculated by applying the signal-force distribution as a static load, with the complex static load $F_{\rm stat}{\bf v}$ representing two independent real static load cases, as illustrated in Fig.~\ref{fig:fictitious_methods}({\bf a}).  

A striking consequence of the result is that, generalizing our findings for a simple two-mass system in Section~\ref{subsec:two-mass}, the absolute thermodynamic limit is independent of the elastic response of the sensing body, including both its mechanical resonance spectrum and its quasistatic deformation under the signal force.
It is also notable that the optimal weighting field is not directly proportional to either the real static deformation of the body or the force distribution applied to the body. One might naturally expect that the latter would be optimal, under the assumption that the best estimate of a signal force should be obtained by making force measurements at the locations where it is applied.
As discussed above, this is not the case because the elementary thermal fluctuations exhibit correlations.
The optimal weighting field exploits these correlations to suppress thermal noise in the force estimate.

To provide an example of this effect, in Supplementary Material Section~\ref{sec:supp_discrete_minimization}~\cite{SupplementalMaterial} we derive the equivalent of the absolute thermodynamic limit of Eq.~\eqref{SFF_min_minimization_opt_2} for an arbitrary discrete coupled mass--spring system. 
In Supplementary Material Section~\ref{sec:ex_1D_free_fixed_tens}~\cite{SupplementalMaterial}, we then extend the two-mass model of Section~\ref{subsec:two-mass} to a one-dimensional chain of $N$ masses connected by identical springs to a fixed support and subject to a uniform tension force. Although the signal forces on the interior masses cancel, a weighting field that increases linearly from the fixed support to the free end provides the optimal force estimate. The force-noise power spectral density of this estimate is a factor of $N$ below that obtained by measuring only the force on the free-end mass, because the interior measurements allow progressively more of its thermal-force noise to be cancelled as the chain length increases.

\section{Influence of external structures}

\begin{figure}[!htbp]
 \centering
\includegraphics[width=0.9\linewidth]{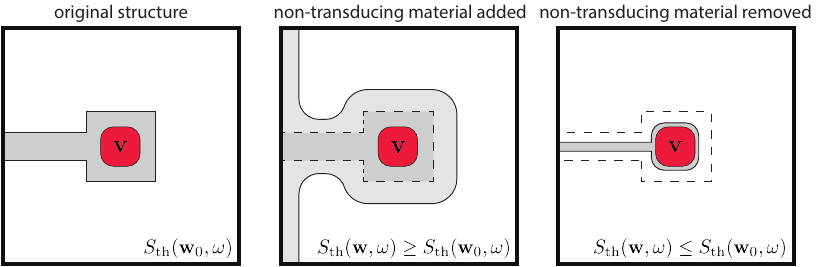} 
\caption{Adding and removing non-signal-transducing material from a sensing body. The leftmost schematic illustrates a hypothetical original sensing structure,  with an estimate weighting field ${\bf w}_0$ and the red region indicating an example distribution of the applied force ${\bf v}$. The square bounding box represents perfect clamping to a substrate, which may be located far from the sensing region and is fixed. In practice, this idealization is appropriate when measurements beyond the boundary cannot exploit additional thermal-force correlations to improve sensitivity. The middle schematic illustrates the addition of non-transducing material to the structure, weighted in the estimate via ${\bf w}_\mathrm{add}$.  In this case, the estimator-weighted thermal power spectral density cannot improve (decrease), so long as  the weighting field $\bf w$ within $V_0$ remains fixed, satisfying Eq.~\eqref{eq:w_restrict}. The rightmost schematic illustrates the removal of non-transducing material, with consequent truncation of the estimate weighting field to the retained structure. Here, the estimator-weighted power spectral density either improves or stays the same, so long as the estimator weighting field within the retained part of the sensing body remains fixed. It is assumed that the added material does not alter the material dissipation or signal transduction within $V_0$, and that removing material does not alter these within the retained part.}
	\label{fig:add_subt} 
\end{figure}

It is common in mechanical sensor design to attach sensing bodies to additional external mechanical structures such as cantilevers or membranes, so as to enhance the mechanical response to the signal or control dissipation~~\cite{Krause2012,Gavartin2012Hybrid, Tsaturyan2017,Fedorov2019}. However, the absolute thermodynamic limit (Eq.~\eqref{SFF_min_minimization_opt_2}) is independent of the elastic response of the sensing body, as is the thermal force sensitivity for any fixed estimator weighting field (Eq.~\eqref{eq:SFF_continuum}). This raises a fundamental question: to what extent can engineering such structures improve force sensitivity?
In this section, we show that passive mechanical structures that do not alter the sensing body's loss-stiffness or interaction with the signal cannot improve the fixed-estimator-weighted thermal force sensitivity or absolute thermodynamic limit.

Consider an original sensing body spanning the region $V_0$ with signal-force distribution ${\bf v}$, as illustrated in Fig.~\ref{fig:add_subt}~({\it left}). We attach an additional structure spanning the region $V_{\rm add}$ (Fig.~\ref{fig:add_subt}~({\it middle})). Assuming that the additional structure leaves the sensing body's loss-stiffness tensor ${\bf C}_0''({\bf r},\omega)$ unchanged, 
the total estimator loss-stiffness (Eq.~\eqref{eq:sdgfwef}) can be expanded as:
\begin{eqnarray}
k_{\rm full}''({\bf w}, \omega) 
\! \! &=& \!\! \! \int_{V_0\cup V_{\rm add}} \! \! \! \! {\boldsymbol\epsilon}^*({\bf w}):{\bf C}''({\bf r},\omega):{\boldsymbol\epsilon}({\bf w})\,dV.\\
\! \!&=& \!\!\! \int_{V_0} \! {\boldsymbol\epsilon}^*({\bf w}_0):{\bf C}_0''({\bf r},\omega):{\boldsymbol\epsilon}({\bf w}_0)\,dV+ \! \int_{V_{\rm add}} \!\!\!\!\!\! {\boldsymbol\epsilon}^*({\bf w}_{\rm add}):{\bf C}_{\rm add}''({\bf r},\omega):{\boldsymbol\epsilon}({\bf w}_{\rm add})\,dV, \label{eq:sdgwef}\\
\!\! &=& \!\! k_0''({\bf w}_0, \omega)+k_{\rm add}''({\bf w}_{\rm add}, \omega), \label{eq:continuum_loss_partition}
\end{eqnarray}
where ${\bf w}_0$ and ${\bf w}_{\rm add}$ are the weighting fields within $V_0$ and $V_\mathrm{add}$, 
\begin{equation}
{\bf w}({\bf r})= 
\begin{cases}
{\bf w}_0({\bf r}), & {\bf r}\in V_0,\\
{\bf w}_{\rm add}({\bf r}), & {\bf r}\in V_{\rm add},
\end{cases} \label{eq:w_restrict}
\end{equation}
and $k_0''({\bf w}_0, \omega)$ and $k_{\rm add}''({\bf w}_{\rm add}, \omega)$ are the estimator loss-stiffnesses of the sensing body and additional structure. 

Because the additional structure neither participates in signal transduction (${\bf v}=0$ within $V_{\rm add}$) nor changes the interaction of the signal with the sensing body, the unbiasedness condition (Eq.~\eqref{unbiasedness_condition_simple_cont}) remains identical to that of the original structure,
\begin{equation}
\left \langle {\bf w}_0, {\bf v} \right \rangle =1.
\label{eq:nontransducing_unbiasedness}
\end{equation}
Thus, ${\bf w}_0$ remains an unbiased estimator weighting, while the unbiasedness condition places no restrictions on ${\bf w}_{\rm add}$.

Since the loss-stiffness tensor ${\bf C}_{\rm add}''({\bf r},\omega)$ is positive semidefinite for a passive material,
\begin{equation}
k_{\rm add}''({\bf w}_{\rm add}, \omega )\geq0, \label{eq:continuum_added_positive}
\end{equation}
so that
\begin{equation}
k_{\rm full}''({\bf w}, \omega)\geq k_0''({\bf w}_0, \omega )\geq\min_{\langle {\bf w}_0, {\bf v} \rangle=1}k_0''({\bf w}_0, \omega). \label{eq:continuum_attachment_k_bound}
\end{equation}
where the second inequality applies because ${\bf w}_0$ satisfies the original unbiasedness condition. Thus, provided that the loss-stiffness of the sensing body and its interaction with the signal are unchanged, additional non-signal transducing structures cannot reduce the thermal force noise below that of the original sensing body for any fixed estimator weighting, or improve the absolute thermodynamic force-sensitivity limit. Conversely, removing non-transducing material from the sensing body, as illustrated in Fig.~\ref{fig:add_subt}~({\it right}), neither increases the thermal force noise for fixed estimator weighting nor degrades the absolute thermodynamic force-sensitivity limit. 

In the special case that the added structure is purely conservative, ${\bf C}_{\rm add}''({\bf r},\omega)=0$, so that 
$k_{\rm add}''({\bf w}_{\rm add}, \omega)=0$ for every weighting field. The thermal force noise of the estimate then remains unchanged by the additional structure, even though the mechanical eigenmodes, resonance frequencies and quality factors may change substantially. 
While it may appear that  $k_{\rm add}''({\bf w}_{\rm add}, \omega )$ could also be made zero by choosing ${\bf w}_{\rm add}=0$,
 this is not generally possible. If ${\bf w}_0$ is nonzero and ${\bf C}_{\rm add}''({\bf r},\omega) \neq 0$ at any part of 
 the interface, setting ${\bf w}_{\rm add}=0$ would introduce a discontinuity in the weighting field, generating a divergent contribution to $k_{\rm full}''({\bf w},\omega)$ (see Eqs.~\eqref{eq:strain_op}~and~\eqref{eq:sdgfwef}). Instead, ${\bf w}_{\rm add}$ must match ${\bf w}_0$ at the interface, and any decay towards zero must occur over a finite distance. Such spatial variation produces a nonzero contribution to the estimator loss-stiffness integral from the added region, reflecting incomplete cancellation of the correlated thermal forces generated within that material. Consequently, $k_{\rm full}''({\bf w},\omega)$ is generally greater than $k_0''({\bf w}_0,\omega)$.
 
We note that the addition or removal of non-signal-transducing material can also introduce or alter clamping constraints. Removing non-signal-transducing material can relax constraints and make previously inaccessible rigid-body motions available, potentially reducing the absolute thermodynamic force-sensitivity limit to zero (see Section~\ref{sec:regid_mot}). Conversely, adding material can increase constraints, eliminating these noiseless signal channels and increasing the limit. These effects are consistent with Eq.~\eqref{eq:continuum_attachment_k_bound}.

\subsection{Implications for dissipation dilution and soft clamping}
\label{sec_diss_dil}

\begin{figure}[!htbp]
  \centering
  \includegraphics[width=0.9\linewidth]{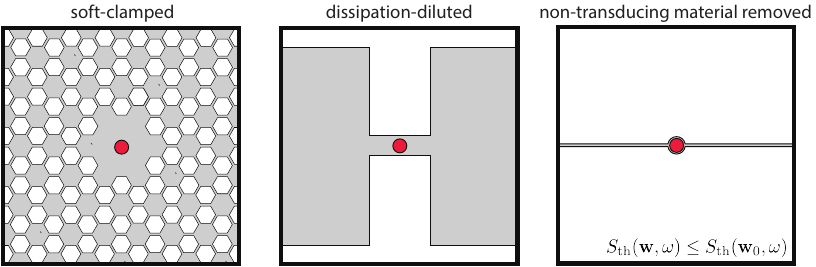}
	\caption{The thermal-noise limited force sensitivity of a mechanical sensor can only be improved or remain unchanged when removing non-signal-transducing or enhancing material, both when operating at the absolute thermodynamic limit and for a fixed estimator weighting field within the retained region.
    The leftmost and middle schematics represent soft-clamped and dissipation-diluted structures. 
	The rightmost schematic provides one example of a structure that can be created from either of the other two structures by removing non-signal-transducing material. As before, the red circles illustrate an example distribution of the applied force, and the square bounding boxes represent perfect clamping to a substrate. Here, ${\bf w}_0$ and  ${\bf w}$ are, respectively, the estimator weighting fields before and after the material is removed, with ${\bf w}$ equaling ${\bf w}_0$ over the retained region.}
	\label{fig:diss_dil}
\end{figure}

The conclusions drawn above are particularly relevant in the context of recent advances in nanomechanical resonator design, with techniques such as dissipation dilution and soft clamping allowing large increases in mechanical quality factor~\cite{Sementilli2022,Tsaturyan2017,Bereyhi2022,Beccari2022,Engelsen2024}.

Dissipation dilution increases the energy stored in a mechanical mode relative to the energy dissipated per cycle~\cite{Sementilli2022,Engelsen2024}, while soft clamping engineers eigenmodes to suppress dissipative bending~\cite{Tsaturyan2017,Sementilli2022,Engelsen2024, Bereyhi2022}, particularly near mechanical supports.
Both can  greatly improve mechanical quality factors, as well as enhance the mechanical response to an applied force relative to displacement-readout noise, improving practical sensitivity when readout imprecision is significant. Soft clamping can also substantially improve the  thermal-noise-limited force sensitivity of individual mechanical modes, even when the intrinsic material loss is unchanged.

However, improvements in mechanical quality factor do not necessarily translate into reduced thermal noise. For example, Bonhomme and Evans~\cite{Bonhomme2026} recently showed that introducing a lossless restoring stiffness in parallel with a dissipative stiffness leaves the above-resonance thermal displacement noise unchanged despite reducing the effective mechanical loss angle. Our results establish a more general limitation: Eq.~\eqref{eq:continuum_attachment_k_bound} shows that adding non-signal-transducing structures, without changing the original signal interaction or dissipative response, cannot improve the fixed-estimator-weighted thermal-force sensitivity or the absolute thermodynamic force-sensitivity limit.
Once this limit is reached, alternative strategies are needed to improve thermal-force sensitivity. The absolute thermodynamic limit can be improved by reducing material loss within the sensing body~\cite{Romero2020, VillanuevaSchmid2014}, removing non-signal-transducing material (as illustrated in Fig.~\ref{fig:diss_dil}), or enhancing the physical signal interaction, for example through stronger signal coupling or additional signal-transducing elements \cite{Fescenko2020Diamond,Carey2026Ultrawide}. Where the absolute limit has not been reached, further improvements can also be achieved by engineering the readout to realize more optimal estimator weighting fields.

\section{Displacement-based sensing}
\label{sec:displace_sens}

\begin{figure}[!htbp]
 \centering
\includegraphics[width=1.00\linewidth]{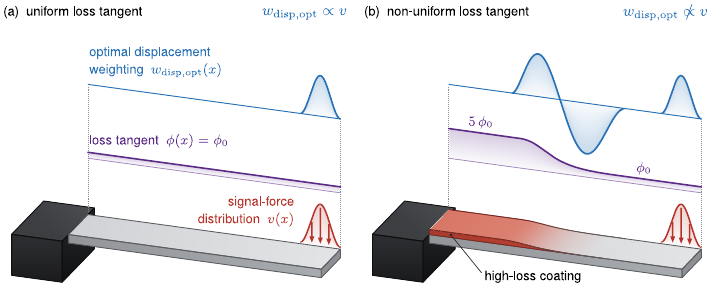} 
\caption{Optimal displacement weighting for a force applied near the tip of a cantilever, for ({\bf a}) a uniform loss tangent and ({\bf b}) a non-uniform loss tangent that tapers near the center of the cantilever. The signal force has the distribution $v(x)$ (red distribution and arrows). The loss tangents $\phi(x)$ and optimal displacement weightings $w_{\rm disp,opt}(x)$ are drawn above the cantilever in purple and blue, respectively. Dotted lines mark the clamp and the tip. For ({\bf a}) $w_{\rm disp,opt}\propto v$ (Eq.~\eqref{eq:u_eq_v}), and the absolute thermodynamic limit is reached by a displacement measurement with the same distribution $\bf v$ as the force. For ({\bf b}) the optimal weighting still follows $v(x)$ where the force acts, but also has positive and negative lobes where the loss tangent varies.}
	\label{fig:disp_weighting}
\end{figure}

We have so far constructed estimates of the signal force from spatial weightings of the forces acting across the sensing body.
However, mechanical force sensors generally measure displacements of the sensing body, or the motion of individual eigenmodes, rather than directly measuring local forces. 
We now consider these two measurement strategies in turn, beginning in this Section with displacement-based force sensing, as commonly employed, for instance, in atomic force microscopy~\cite{Binnig1986atomic} and micromechanical accelerometry~\cite{Yazdi1998,
Krause2012, GuzmanCervantes2014, Zhou2021Accelerometer}. 

\subsection{Sensitivity of distributed displacement measurements}

We consider a measurement of the displacement field ${\bf u}({\bf r}, \omega)$ across the sensing body, weighted by the displacement-estimator weighting field ${\bf w}_{\rm disp}({\bf r}, \omega)$.
Following a similar approach to that in Section~\ref{sec:force_est_thermal_noise}, the force estimate is obtained  as 
\begin{equation}
\tilde F=\langle{\bf w}_{\rm disp},{\bf u}\rangle
=\langle{\bf w}_{\rm disp},\boldsymbol\chi(\omega)\,{\bf f}\rangle
=\langle\boldsymbol\chi^\dagger(\omega)\,{\bf w}_{\rm disp},{\bf f}\rangle,
\label{eq:disp_est_gen}
\end{equation}
where $\boldsymbol\chi(\omega)$ is the mechanical susceptibility operator, relating the force distribution ${\bf f}$ to the resulting displacement field ${\bf u}$ by ${\bf u}=\boldsymbol\chi(\omega)\,{\bf f}$, we have used the definition of the adjoint to obtain the final expression, and the displacement weighting field ${\bf w}_{\rm disp}$ is normalized to satisfy the unbiasedness condition
\begin{equation}
\left\langle{\bf w}_{\rm disp},\boldsymbol\chi(\omega)\,{\bf v}\right\rangle=1. \label{eq:unbias_disp}
\end{equation}
Comparing Eq.~\eqref{eq:disp_est_gen}~to~Eq.~\eqref{eq:force_est_gen}, it is evident that the force-estimator weighting field that corresponds to a given  displacement estimator weighting is
\begin{equation}
{\bf w}=\boldsymbol\chi^\dagger(\omega) \, {\bf w}_{\rm disp}.
\label{eq:displacement_to_force_weighting}
\end{equation}
The thermal force noise of the measurement can then be directly obtained from our estimator loss-stiffness formalism (Eqs.~\eqref{eq:sdgfwef}~and~\eqref{eq:SFF_continuum}).
Eq.~\eqref{eq:displacement_to_force_weighting} can also be inverted to find the distributed displacement measurement which reaches the absolute thermodynamic limit:
\begin{equation}
{\bf w}_{\mathrm{disp},\mathrm{opt}}
=(\boldsymbol\chi^{-1}(\omega))^\dagger \, {\bf w}_\mathrm{opt}.
\label{eq:optimal_displacement_weighting}
\end{equation}

For a reciprocal mechanical system, the mechanical susceptibility satisfies $\boldsymbol\chi^\dagger(\omega)=\boldsymbol\chi^*(\omega)$. Consequently,  as illustrated in Fig.~\ref{fig:fictitious_methods}({\bf b}), the force-estimator weighting field can be determined via a mechanical simulation for any given displacement weighting field ${\bf w}_{\rm disp}$ without explicitly constructing the mechanical susceptibility operator. To do so, a  fictitious harmonic force is applied at the sensing frequency $\omega$ with complex amplitude proportional to ${\bf w}_{\rm disp}^*$. Conjugating and appropriately normalizing the complex amplitude of the resulting steady-state deformation then yields $\bf w$.  A similar computational procedure arises in Levin's approach to calculating the thermal displacement noise of mirrors in gravitational-wave interferometers~\cite{Levin1998}, where the displacement noise is related to the mechanical power dissipated under a fictitious oscillatory pressure with spatial profile matching the intensity distribution of the optical readout. For such a measurement, the deformation governing the dissipated power in Levin's calculation also determines our force-estimator weighting field.

\subsection{Uniform-phase sensing bodies}
\label{sec:uniform_phase}

The optimal displacement weighting field has a particularly simple form when the mechanical susceptibility satisfies
\begin{equation}
\operatorname{Re}[\boldsymbol\chi^{-1}(\omega)]
=g(\omega)\operatorname{Im}[\boldsymbol\chi^{-1}(\omega)]
\label{eq:uniform_phase_condition}
\end{equation}
at the sensing frequency across the full sensing body, where $g(\omega)$ is a position-independent scalar. 
We refer to sensing bodies satisfying this condition as {\it uniform-phase}, since the deformation field produced by any real harmonic force distribution at the sensing frequency has constant phase (modulo $\pi$) throughout the body.
To derive this simple form,
we return to our fictitious static elasticity construction of Section~\ref{sec:opt_weight_field}, where the static elastic stiffness of the body is replaced by its loss stiffness at the sensing frequency $\omega$. The optimal force-estimator weighting field is then determined from the deformation of this fictitious body under a static force $F_{\rm stat}{\bf v}$ with distribution matching that of the signal force. 

In terms of the mechanical susceptibility, the replacement corresponds to $\operatorname{Re}[\boldsymbol\chi^{-1}(0)]\rightarrow\operatorname{Im}[\boldsymbol\chi^{-1}(\omega)]$. Since the mechanical response in the time domain is real, the inverse susceptibility satisfies $\boldsymbol\chi^{-1}(-\omega)=[\boldsymbol\chi^{-1}(\omega)]^*$ and is therefore real at zero frequency. Consequently, the static susceptibility of the fictitious body satisfies
\begin{equation}
\boldsymbol\chi_{\rm fict}(0)
=\operatorname{Im}[\boldsymbol\chi^{-1}(\omega)]^{-1}.
\label{eq:fictitious_static_susceptibility}
\end{equation}
The equilibrium deformation of the fictitious body is then
\begin{equation}
{\bf u}_\mathrm{fict, stat}=F_\mathrm{stat}\,
\boldsymbol\chi_{\rm fict}(0)\,{\bf v}.
\end{equation}
Normalizing this deformation to satisfy the unbiasedness condition yields the optimal force-estimator weighting field
\begin{equation}
{\bf w}_\mathrm{opt}
=\frac{\boldsymbol\chi_{\rm fict}(0)\,{\bf v}}
{\langle{\bf v},\boldsymbol\chi_{\rm fict}(0)\,{\bf v}\rangle}.
\label{eq:asrgaerh}
\end{equation}

For a uniform-phase sensing body, combining Eqs.~\eqref{eq:uniform_phase_condition} and~\eqref{eq:fictitious_static_susceptibility} gives $\boldsymbol\chi^{-1}(\omega)=(g(\omega)+i)\,[\boldsymbol\chi_{\rm fict}(0)]^{-1}$. Substituting into Eq.~\eqref{eq:optimal_displacement_weighting} along with Eq.~\eqref{eq:asrgaerh}, and noting that $\boldsymbol\chi_{\rm fict}(0)$ is real and reciprocal, we find that
\begin{equation}
{\bf w}_{\mathrm{disp},\mathrm{opt}}
\propto {\bf v}.
\label{eq:u_eq_v}
\end{equation}
That is, for a uniform-phase sensing body, the optimal displacement weighting has precisely the same spatial profile as the signal force.

A sensing body can be approximately uniform-phase when its mechanical response is dissipation dominated at the sensing frequency, such that $\boldsymbol\chi^{-1}(\omega)\simeq i\operatorname{Im}[\boldsymbol\chi^{-1}(\omega)]$. 
In the quasistatic regime, where inertial forces are negligible, it can also be uniform-phase when its loss stiffness is proportional to its storage stiffness with spatially uniform, but potentially frequency-dependent, proportionality factor, i.e., ${\bf C}''({\bf r},\omega)=f(\omega){\bf C}'({\bf r},\omega)$, in the absence of additional lossless restoring forces. This encompasses a broad class of linear viscoelastic materials with spatially uniform loss angles, including structural damping ($f(\omega)=\phi$)~\cite{Saulson1990,Lakes2009,Fedorov2018,Meng2022} and Kelvin--Voigt damping ($f(\omega)=\omega\tau$, where $\tau$ is the retardation time)~\cite{Christensen1982,Lakes2009}.

In the common scenario where the signal force is applied as a surface traction, a useful consequence of Eq.~\eqref{eq:u_eq_v} is that the absolute force-sensitivity limit can be reached by measuring the surface displacement with the same spatial weighting as the traction. Although the thermal forces originate throughout the body, the mechanical response maps this surface displacement measurement onto the optimal weighting of those internal force fluctuations. Figure~\ref{fig:disp_weighting}({\bf a}) shows an example: a cantilever with a spatially uniform loss tangent, with the signal force distributed over a short length at its tip. The optimal
displacement weighting is zero away from the force and follows the force distribution where it acts. For a point force at the tip, it reduces to a measurement of the tip deflection alone.

\subsection{Non-uniform phase sensing bodies}
\label{sec:nonuniform_loss}

For sensing bodies that do not satisfy the uniform-phase condition, matching the spatial weighting of the displacement measurement to the signal-force distribution is generally not optimal, and can yield force sensitivities far below the absolute thermodynamic limit. 
A common scenario in which this can occur is when the ratio of loss to storage stiffness varies spatially, for example in composite mechanical sensors functionalized to respond to electric or magnetic fields~\cite{schonenberger1990observation,sidles1995magnetic,gotardo2026silicon,Yu2012}, or to allow electrical readout~\cite{li2007ultra}.

As an example, we consider an Euler--Bernoulli cantilever with spatially varying loss tangent $\phi(x,\omega)$, where $x$ is the longitudinal coordinate along the beam,  as illustrated in Fig.~\ref{fig:disp_weighting}({\bf b}).  For such one-dimensional beams, the elasticity and dissipation are quantified by the elastic and dissipative bending rigidities $D'(x,\omega)$ and $D''(x,\omega)$, respectively, with $\phi(x,\omega)\equiv D''(x,\omega)/D'(x,\omega)$ (Supplementary Material, Section~\ref{suppsec:dd_string_1d}~\cite{SupplementalMaterial}). For simplicity, we take $D'(x,\omega)$ to be spatially uniform, varying only $D''(x,\omega)$.
We then compare the absolute thermodynamic force-sensitivity limit with the sensitivity of a conventional measurement of the tip deflection, in both cases for a transverse force applied at the tip.

In the quasistatic, low-loss ($\phi(x,\omega)\ll 1,\ \forall\,x$) regime, we show in Supplementary Material Section~\ref{sec:cant_nonuni_loss}~\cite{SupplementalMaterial} that the conventional and absolute limits are determined by the bending-energy-weighted means of the loss tangent and inverse-loss tangent, respectively. Their ratio is
\begin{equation}
\frac{S_\mathrm{th}^{\rm tip}(\omega)}
{S_\mathrm{th}^{\rm min}(\omega)}
\simeq
\langle\phi(x,\omega)\rangle_\mathrm{bend}
\left\langle\frac{1}{\phi(x,\omega)}\right\rangle_\mathrm{\! \! bend}
\geq1.
\label{eq:cantilever_nonuniform_ratio}
\end{equation}
Evidently, the tip-deflection measurement reaches the absolute limit when $\phi$ is spatially uniform, consistent with the general result for uniform-phase sensing bodies derived in the previous subsection and with our simple two-mass model in Section~\ref{subsec:two-mass}. Any spatial non-uniformity in the loss tangent causes it to fall short of the absolute thermodynamic limit.
Physically, the optimal estimator suppresses the contribution of highly dissipative regions by redistributing the curvature of the weighting field towards regions of low mechanical loss. 

Figure~\ref{fig:disp_weighting}({\bf b}) shows the displacement measurement which obtains the absolute limit, for the example of a cantilever with a factor of five larger loss tangent near the clamp than at its tip, tapering between these values near its center. The force is applied in a region near the tip, as in our earlier uniform loss example in Fig.~\ref{fig:disp_weighting}({\bf a}).
As in the uniform case, the optimal displacement weighting follows the force distribution where the force acts, but it is no longer zero elsewhere. It has a positive and a negative lobe in the region where the loss tangent changes. To understand their origin, consider that thermally driven bending of the high-loss section both displaces
and rotates the low-loss section of the cantilever. Consequently, the thermal displacement of the tip is correlated with both the displacement and slope at the transition between the two sections. The two lobes exploit these correlations to partially cancel the thermal noise arising from bending of the high-loss section.
If the measurement did not include the lobes, only including displacements where the force acts, the thermal force-noise spectrum would be around 28\% above the absolute limit.

In the special case that the cantilever is partitioned along its length into two regions with identical storage stiffness but different loss tangents $\phi_1$ and $\phi_2$, we find that
\begin{equation}
\frac{S_\mathrm{th}^{\rm tip}(\omega)}{S_\mathrm{th}^{\rm min}(\omega)} \simeq
1+\frac{U_1U_2}{U^2}
\frac{(\phi_2-\phi_1)^2}{\phi_1\phi_2},
\label{eq:two_region}
\end{equation}
where $U=U_1+U_2$ is the total static elastic bending energy of the cantilever, with $U_1$ and $U_2$ the bending energy in each region.  As in the two-mass model of Section~\ref{subsec:two-mass},
the divergence from the absolute limit becomes increasingly large as the difference in loss tangents grows~\footnote{Perhaps interestingly, we find that the two-mass model and partitioned cantilever model yield identical ratios of conventional to absolute thermal-noise limits. This can be observed by substituting $U_j\propto1/k_j'$ into Eq.~\eqref{eq:toy_ratio} and comparing to \eqref{eq:two_region}.}.

These results have implications for mechanical sensor design: where the displacement readout is constrained, materials that yield a worse absolute thermodynamic sensitivity limit can nevertheless provide better force sensitivity by virtue of their more uniform loss tangent. Thus, material selection based solely on minimizing mechanical dissipation need not yield the best sensor performance. Conversely, where non-uniform loss is unavoidable, engineering the spatial profile of the displacement measurement provides a route to improved force sensitivity.

\section{Eigenmode-based sensing}
\label{sec:force_sens_eig}

A common alternative approach to force sensing is to derive force estimates from measurements of  the motion of a single eigenmode of a high-quality mechanical resonator~\cite{Saulson1990,Moser2013,Gavartin2012Hybrid, Bawden2025Precision}. This represents a special case of displacement sensing, for which the readout is dominated at the signal frequency by the dynamics of a single eigenmode of the sensing body.
We now examine how closely such a measurement can approach the absolute thermodynamic force-sensitivity limit, and whether combining measurements of multiple modes can improve sensitivity.

Consider a mechanical eigenmode with displacement field ${\bf u}_n$. A force estimator constructed using only this mode weights the local forces proportionally to its displacement field,
\begin{equation}
{\bf w}_n=\frac{{\bf u}_n}{q_n},
\end{equation}
where normalization by the generalized displacement $q_n=\langle{\bf v},{\bf u}_n\rangle$ ensures that the unbiasedness condition (Eq.~\eqref{unbiasedness_condition_simple_cont}) is satisfied.
From Eq.~\eqref{eq:sdgfwef}, the estimator loss stiffness associated with this mode is
\begin{equation}
k_n''(\omega)\equiv k''({\bf w}_n,\omega)=\int_V\boldsymbol\epsilon^*({\bf w}_n):{\bf C}''({\bf r},\omega):\boldsymbol\epsilon({\bf w}_n)\,dV,
\end{equation}
and from Eq.~\eqref{eq:SFF_continuum}, the corresponding thermal-force noise is
\begin{equation}
S_\mathrm{th}^{(n)}(\omega)=\frac{4k_BT}{\omega}k_n''(\omega). \label{eq:modal_continuum_noise}
\end{equation}
Comparing this to the absolute thermodynamic limit of Eq.~\eqref{SFF_min_minimization_opt_2}, we may define the eigenmode force sensing efficacy, $\eta_n \equiv k''({\bf w}_\mathrm{opt}, \omega)/k''_n(\omega)$, which is zero if no information about the signal force is contained in the mode and is one at the absolute limit. The eigenmode thermal-force noise can then be expressed as
\begin{equation}
S_\mathrm{th}^{(n)}(\omega) = \frac{1}{\eta_n} \, S_\mathrm{th}^\mathrm{min}(\omega).
\end{equation}

In Supplementary Material Section~\ref{sec:supp_eigen_sens}~\cite{SupplementalMaterial}, we examine how combining measurements of multiple mechanical modes can improve force sensitivity. When the thermal forces acting on different eigenmodes are uncorrelated, the optimal estimator combines the force estimates obtained from individual modes with weights inversely proportional to their estimator loss stiffnesses. Measurement of a complete set of modes then allows the absolute thermodynamic limit to be reached. In this case, $\eta_n \rightarrow 1$ only when the inverse estimator loss stiffness of mode $n$ dominates the contributions from all other modes.

As an example of a sensing body with uncorrelated eigenmode thermal forces, Supplementary Material Section~\ref{sec:supp_eigenmode_exs}~\cite{SupplementalMaterial} considers a spatially uniform Euler--Bernoulli cantilever. Two different signal-force distributions are assessed: a transverse force on the tip of the cantilever, and tension applied to its upper surface. In the first case, we find that force sensing using the lowest-frequency eigenmode reaches within 3\% of the absolute thermodynamic limit. In the second case the departure is more significant, at 117\%.

While it is common to assume that orthogonal eigenmodes experience uncorrelated thermal forces~\cite{Abdi2012,Saulson1990,PinardCohadonBriantHeidmann2000},
this assumption is valid only in certain special cases in which the underlying correlations cancel when weighted over the eigenmode distributions~\cite{Levin1998,Yamamoto2001,Bonhomme2026}. Spatial non-uniformities in the ratio of loss to elasticity or in the bath temperature can prevent this cancellation~\cite{Yamamoto2001}.
Because measurements on individual eigenmodes cannot employ the correlations this introduces, as with displacement-based sensing, they can fall far short of the absolute thermodynamic limit.

Correlations arising from spatial variations in the ratio of loss to elasticity are already captured by our estimator loss-stiffness formalism. Assuming local thermal equilibrium, spatial variations in temperature can also be incorporated by replacing the uniform temperature $T$ in Eq.~\eqref{SFF_min_minimization_opt} with a spatially dependent temperature $T({\bf r})$ inside the estimator loss-stiffness integral of Eq.~\eqref{eq:sdgfwef}.

One common non-uniform scenario, already discussed in Section~\ref{sec:nonuniform_loss}, is a composite sensor constructed from more than one material. Another is if actuation or sensing elements introduce localized heating, and therefore a temperature gradient across the sensor~\cite{Shaniv2023}. In the following section we examine a particularly striking example: that of a dissipation-diluted resonator~\cite{Sementilli2022,Engelsen2024}.

\section{Application to dissipation-diluted structures}
\label{sec:dd_string}

\begin{figure}[!htbp]
 \centering
\includegraphics[width=0.6\linewidth]{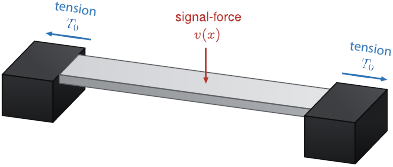} 
\caption{Illustration of a dissipation-diluted slender beam.}
	\label{fig:disp_dil_string}
\end{figure}

We now apply our general theory to a dissipation-diluted mechanical resonator, comparing the sensitivity achievable by measuring its fundamental transverse eigenmode with the absolute thermodynamic limit. For simplicity, we consider the well-studied case of a uniform slender beam that is doubly-clamped and under tension~\cite{Fedorov2019,Bokaian1990}, as illustrated in Fig.~\ref{fig:disp_dil_string}. We show that the thermal-force noise of the fundamental eigenmode becomes progressively larger than the absolute limit as the  length of the beam increases due to bending-induced dissipation near the clamps~\cite{Tsaturyan2017, Fedorov2019}. We then show that the thermal forces acting on different eigenmodes become strongly correlated, and that these correlations can be exploited to suppress clamp-associated thermal noise through a form of virtual soft clamping.

We adopt the Euler--Bernoulli approximation, neglecting shear deformation and rotational inertia~\cite{Bokaian1990,Fedorov2019}. As in the standard dissipation-dilution model, we also assume that the static tension contributes conservative geometric stiffness but no dissipative stiffness~\cite{Fedorov2019}. Under these assumptions, the estimator loss stiffness of Eq.~\eqref{eq:sdgfwef} reduces to the one-dimensional expression (Supplementary Material Section~\ref{suppsec:dd_string_1d}~\cite{SupplementalMaterial})
\begin{equation}
k''(w,\omega)=D''(\omega)\int_0^L|w''(x)|^2\,dx, \label{eq:dd_string_loss_reduction}
\end{equation}
where $L$ is the beam length, $x$ is its longitudinal coordinate, $w(x)$ is a one-dimensional transverse estimator weighting field,  and, here and below, primes on the estimator weighting field denote spatial derivatives with respect to $x$, whereas primes on material parameters denote their storage and loss components. 
Evidently, the estimator loss stiffness, and hence the thermal force-noise spectrum, is proportional to the mean-square curvature of the weighting field along the beam. Thus, the force sensitivity is maximized by the estimator weighting field that has minimum mean-square curvature, whilst remaining unbiased.
For simplicity, we take the applied signal to be a transverse point force at the center of the beam, represented by the normalized distribution $v(x)=\delta(x-L/2)$. The unbiasedness condition of Eq.~\eqref{unbiasedness_condition_simple_cont} then requires $w(L/2)=1$.

\subsection{Absolute thermodynamic sensitivity}
\label{subsec:dd_string_absolute}

To determine the absolute thermodynamic limit to force sensitivity, we must first find the optimal estimator weighting field $w_{\rm opt}(x)$. The tensile prestress introduces no dissipation, with the dissipative bending rigidity $D''(\omega)$ accounting for all internal dissipation. 
As such, following the fictitious static method of Section~\ref{sec:optimal_weighting_field}, the optimal weighting field is proportional to the static transverse deformation of a fictitious beam with identical structure to the sensing beam, but with static elastic bending rigidity $D'(0)$ replaced with $D''(\omega)$. Applying clamped boundary conditions, under which both the displacement and its first spatial derivative vanish at $x=0$ and $x=L$, the fictitious deformation $u_{\rm opt}(x)$ then satisfies the static Euler--Bernoulli equation~\cite{GereGoodno2013}
\begin{equation}
D''(\omega)\frac{d^4u_{\rm opt}(x)}{dx^4}=F_{\rm stat}\delta(x-L/2), \label{eq:dd_string_fictitious_beam}
\end{equation}
where $F_{\rm stat}$ is an arbitrary static force amplitude~\footnote{We use $u_{\rm opt}(x)$ rather than our earlier notation ${\bf u}_{\rm stat}''(x)$ for the fictitious static deformation, to avoid confusion with primes denoting spatial derivatives.} .

The solution of Eq.~\eqref{eq:dd_string_fictitious_beam}  is cubic on either side of the central force. Applying the clamped boundary conditions and symmetry about the center, and normalizing the static deformation into an unbiased weighting field with $w(L/2)=1$, gives  
\begin{equation}
w_{\rm opt}(x)=\frac{4}{L^3}
\begin{cases}
x^2(3L-4x), & 0\leq x\leq L/2,\\
(L-x)^2(4x-L), & L/2<x\leq L.
\end{cases}
\label{eq:dd_string_optimal_weighting}
\end{equation}
This optimal weighting field and its curvature, 
\begin{equation}
w_{\rm opt}''(x)=\frac{24}{L^2}
\begin{cases}
1-4x/L, & 0\leq x\leq L/2,\\
4x/L-3, & L/2<x\leq L,
\end{cases} \label{eq:curv_diss}
\end{equation}
are plotted in blue in 
Fig.~\ref{fig:cm_sec5_twomode}({\bf a})~and~({\bf b}), respectively.
Substituting the curvature into Eq.~\eqref{eq:dd_string_loss_reduction} gives the estimator loss-stiffness
\begin{equation}
k''(w_{\rm opt},\omega) =2D'' (\omega) \int_0^{L/2} \left[\frac{24(L-4x)}{L^3}\right]^2 dx =\frac{192 \, D''(\omega)}{L^3}. \label{eq:dd_string_absolute_loss}
\end{equation}
From Eq.~\eqref{SFF_min_minimization_opt_2}, the absolute thermodynamic limit is therefore
\begin{equation}
S_\mathrm{th}^{\rm min}(\omega) =\frac{ 768 \, k_BT}{\omega} \frac{D''(\omega)}{L^3},
\label{eq:dd_string_absolute_noise}
\end{equation}
scaling linearly with the dissipative bending rigidity and inversely with length-cubed.

\subsection{Sensitivity of eigenmode sensing}
\label{subsec:dd_string_fundamental}

For comparison, we now consider the thermal-force limited sensitivity that can be achieved by measuring a single transverse eigenmode of the beam for the same central force distribution. 

\begin{figure*}[htbp]
\centering
\includegraphics[width=\linewidth]{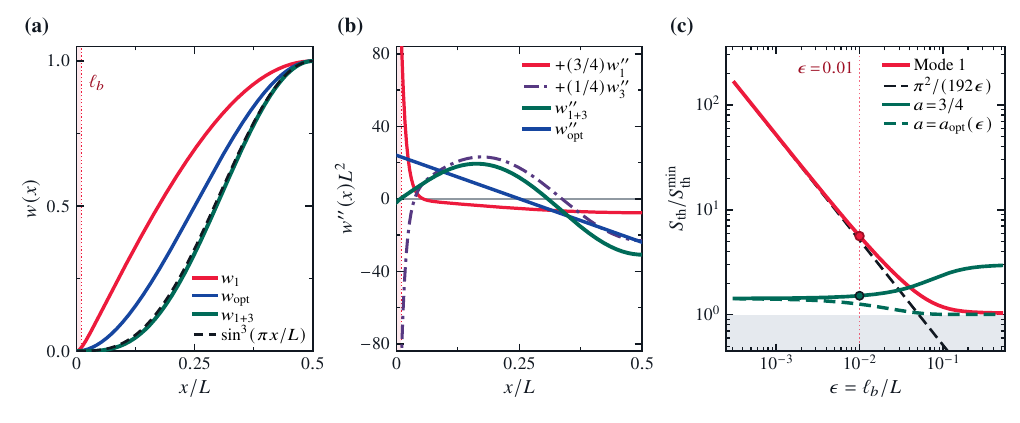}
\caption{Performance of force sensing with a dissipation-diluted doubly-clamped beam. ({\bf a}) and ({\bf b}), compare the estimator weighting fields and curvatures for the fundamental mode (red), fixed-weight two-mode estimator ($a=3/4$, green), and optimal estimator (blue) for $\epsilon=0.01$. ({\bf b}) also shows the weighting field curvature of the third mode (dash-dotted purple). The light-red shading and red vertical dotted line marking the bending boundary-layer scale $x=\ell_b$, with horizontal axis spanning $0 \le x/L \le 0.5$ and reflection symmetry about $x/L=0.5$. The eigenmode curvatures in ({\bf b}) lie well outside the vertical span of the figure at small $\epsilon$. 
({\bf c}) compares the sensitivity of the 
fundamental eigenmode, fixed-weight two-mode estimator, and optimal two-mode estimator ($a=a_\mathrm{opt}(\epsilon)$, dashed green) to the absolute limit as a function of $\epsilon$. The red vertical dotted line and filled circles indicate $\epsilon=0.01$ from panels~({\bf a},{\bf b}). The dashed black line shows the $1/\epsilon$ scaling of single-eigenmode sensing at small $\epsilon$. As $\epsilon \rightarrow \infty$, fundamental mode readout saturates at a factor of only $1.034$ above the absolute limit.}
\label{fig:cm_sec5_twomode}
\end{figure*}

For a slender, doubly clamped beam under tension, the zero-slope boundary conditions alter the mechanical eigenmodes, producing bending boundary layers near the clamps with characteristic length $\ell_b=\sqrt{D'/T_0}$, where $T_0$ is the static tension~\cite{Bokaian1990,Fedorov2019}. These modified eigenmodes are specified, for example, in Ref.~\cite{Bokaian1990}. In Supplementary Material Section~\ref{suppsec:dis_eigen}~\cite{SupplementalMaterial}, we normalize them following Section~\ref{sec:force_sens_eig} to provide the unbiased estimator weighting field and curvature in the case of a central force. The weighting field and curvature of the fundamental mode are compared to those of the optimal weighting field in Fig.~\ref{fig:cm_sec5_twomode}({\bf a})~and~({\bf b}) (red and blue). In a crucial distinction, the eigenmode curvature exhibits large bending curvature concentrated near the clamping points, while that of the optimal weighting field is distributed over the full length of the beam, vanishing at $x = \{L/4, 3L/4\}$ and bounded at all points by $|w_{\rm opt}''(x)| \le 24/L^2$.

The estimator curvature can be separated into an interior component $w_{n,\mathrm{int}}''(x)$, which arises from the standard sinusoidal part of the mode, and a near-clamp boundary layer component $w_{n,\mathrm{clamp}}''(x)$, due to the boundary conditions:
\begin{equation}
w_n''(x)=w_{n,\mathrm{int}}''(x)+w_{n,\mathrm{clamp}}''(x),\hspace{3mm} n\ \mathrm{odd},
\end{equation}
where we have restricted the mode number $n$ to be odd because even modes have a node at the center of the beam and therefore do not respond to a central force. 

For simplicity, we take the elastic bending rigidity $D'$ to be frequency-independent and consider the strongly dissipation-diluted regime, where $\ell_b/L \equiv \epsilon \ll1$. In this limit, the two curvature components 
can be expanded in powers of $\epsilon$ as
(Supplementary Material Section~\ref{suppsec:dis_eigen}~\cite{SupplementalMaterial}):
\begin{eqnarray}
w_{n,\mathrm{int}}''(x)&=&-\frac{n^2\pi^2}{L^2}\left[\cos\left(\frac{n\pi(x-L/2)}{L}\right)+O(\epsilon)\right], \label{eq:dd_string_clamp_curvature_expansion_int} \\
w_{n,\mathrm{clamp}}''(x) &=& (-1)^{(n-1)/2}\frac{n\pi}{L\ell_b}\left[\left(1+2\epsilon+4\epsilon^2\right)G(x)-\frac{n^2\pi^2\epsilon^2}{2}H(x)+O(\epsilon^3)\right],
\label{eq:dd_string_clamp_curvature_expansion_clamp}
\end{eqnarray}
where the latter is strongly concentrated near the clamps as a result of the spatial dependence of the functions
\begin{equation}
G(x)= e^{-x/\ell_b} + e^{-(L-x)/\ell_b} \, \, \,   \mathrm{and} \, \, \, H(x)= \frac{x}{\ell_b} e^{-x/\ell_b} + \frac{L-x}{\ell_b} e^{-(L-x)/\ell_b}. \label{eq:fnG}
\end{equation}
$G(x)$ decays exponentially away from the clamps with characteristic lengthscale $\ell_b$, while $H(x)$ is similarly localized but peaks approximately one bending length $\ell_b$ away from the clamps and approaches zero at them. We retain terms through to second order in $\epsilon$ for the near-clamp curvature because these terms are consequential when developing a two-mode estimator in Section~\ref{subsec:dd_string_two_modes}.

In the strongly dissipation-diluted regime,  substituting the leading-order terms of Eqs.~\eqref{eq:dd_string_clamp_curvature_expansion_int} and \eqref{eq:dd_string_clamp_curvature_expansion_clamp} into Eq.~\eqref{eq:dd_string_loss_reduction} yields the eigenmode estimator loss stiffness, were it fully dominated by the interior or near-clamp contributions, respectively (Supplementary Material, Section~\ref{suppsec:dd_string_analytic_loss}~\cite{SupplementalMaterial}):
\begin{eqnarray}
k''_{n,\mathrm{int}} &=&  k''(w_{n,\mathrm{int}}, \omega) \simeq D''(\omega) \frac{n^4\pi^4}{2L^3}
\label{eq:dd_string_modal_loss_int}
\\
k''_{n,\mathrm{clamp}} &=&  k''(w_{n,\mathrm{clamp}}, \omega) \simeq D''(\omega) \frac{n^2\pi^2}{L^2\ell_b}. \label{eq:dd_string_modal_loss_components}
\end{eqnarray}
Their ratio is
\begin{equation}
\frac{k''_{n,\mathrm{int}}}{k''_{n,\mathrm{clamp}}}\simeq\frac{n^2\pi^2\ell_b}{2L} = \frac{n^2\pi^2}{2} \epsilon.
\label{eq:dd_string_modal_loss_ratio}
\end{equation}
Thus, although the interior curvature extends over the entire beam, its contribution to the dissipation is negligible relative to the clamp contribution in the strongly dissipation diluted regime where $\epsilon$ approaches zero (specifically for $n^2\pi^2\epsilon/2\ll 1$ as shown in Eq.~\eqref{eq:supp_kn_loss_series}). When calculating the estimator loss stiffness from the full curvature, combining both interior and near-clamp components, there is also a cross-term (see Eq.~\eqref{eq:dd_string_loss_reduction}). However, when $k''_{n,\mathrm{clamp}} \gg  k''_{n,\mathrm{int} }$ the Cauchy--Schwarz inequality bounds this term so it is also negligible relative to the dominant near-clamp contribution. Consequently, to leading-order,
\begin{equation}
k_n''\equiv k''(w_n,\omega)\simeq k''_{n,\mathrm{clamp}} \simeq  D''(\omega) \frac{n^2\pi^2}{L^2\ell_b}, \hspace{3mm} n~\mathrm{odd}. \label{eq:dd_string_modal_loss}
\end{equation}
From Eq.~\eqref{eq:modal_continuum_noise}, the corresponding thermal-force-noise spectrum is
\begin{equation}
S_\mathrm{th}^{(n)}(\omega)\simeq\frac{4k_BT D''(\omega)}{\omega}\frac{n^2\pi^2}{L^2\ell_b}. \label{eq:dd_string_modal_noise}
\end{equation}
Comparing with the absolute thermodynamic limit of Eq.~\eqref{eq:dd_string_absolute_noise}, we obtain
\begin{equation}
\frac{S_\mathrm{th}^{(n)}(\omega)}{S_\mathrm{th}^{\rm min}(\omega)}\simeq\frac{n^2\pi^2}{192}\frac{L}{\ell_b} =  \frac{1}{3} \left (\frac{n \pi}{8} \right )^{\! 2}   \frac{1}{\epsilon} , \hspace{3mm} n~\mathrm{odd}. \label{eq:dd_string_noise_ratio}
\end{equation}
Thus, the force sensitivity achievable by measuring an individual eigenmode diverges progressively further from the absolute thermodynamic limit as the beam becomes increasingly dissipation diluted, as shown in Fig.~\ref{fig:cm_sec5_twomode}({\bf c}) (dashed-black and blue), for instance by increasing its length or axial tension. 
 
Bonhomme and Evans~\cite{Bonhomme2026} identified circumstances in which dissipation dilution does not reduce thermal displacement noise. Our result in Eq.~\eqref{eq:dd_string_noise_ratio} goes further, showing that increasing axial tension actually increases the thermal force noise associated with individual eigenmodes by enhancing bending loss near the clamps, driving their force sensitivity progressively further from the absolute thermodynamic limit.

It is interesting to examine how the sensitivity of eigenmode-based force sensing departs from the absolute limit as the dissipation dilution increases and the eigenmodes transition from beam-like to string-like (i.e., as $\epsilon$ decreases from the untensioned limit, $\epsilon\gg 1$, toward zero).  To this end, we calculate the exact solution for the sensitivity of the fundamental eigenmode in Supplementary Material Sections~\ref{suppsec:dis_eigen} and~\ref{suppsec:dd_string_analytic_loss}~\cite{SupplementalMaterial}. Figure~\ref{fig:cm_sec5_twomode}({\bf c}) compares this (red) to the leading-order string approximation (dashed-black). As can be seen, the leading-order approximation becomes invalid beyond the transition to beam-like behaviour ($\epsilon \gtrsim 0.05$), with the exact solution plateauing close to the absolute limit at low dissipation dilution (with $S_{\mathrm{th}}^{(1)}(\omega)/S_{\mathrm{th}}^{\min}(\omega)\rightarrow 1.034$ as $\epsilon \rightarrow \infty$).

\subsection{Correlations between thermal forces acting on different eigenmodes}
\label{subsec:dd_modal_correlations}

While eigenmode sensing in dissipation-diluted structures is strongly degraded by dissipation near the clamps, this dissipation turns out to introduce strongly {\it correlated} thermal noise between modes, which can be exploited to recover much of the lost sensitivity.

To understand the origin of these correlations, consider an estimator formed from measurements on two orthogonal modes, $m$ and $n$. For an unbiased estimator, the combined estimator weighting field can be expressed as
\begin{equation}
w_{m+n}(x) = a w_m(x) + (1-a) w_n(x), \label{eq:comb_est}
\end{equation}
where $a$ is a complex weighting factor that determines the contributions of each mode to the final estimate. 
Expanding the estimator loss stiffness of Eq.~\eqref{eq:dd_string_loss_reduction} in terms of this combined weighting field gives
\begin{equation}
k''_{m+n} \equiv k''(w_{m+n},\omega)=|a|^2k_m''+|1-a|^2k_n''+2\operatorname{Re} \! \left [ a^*(1-a) \,k_{nm}''(\omega) \right ], \label{eq:dd_string_loss_expansion}
\end{equation}
where 
\begin{equation}
k_{nm}''(\omega)=D''(\omega)\int_0^L {w_n''}^*(x) \, w_m''(x)\,dx \label{eq:dd_string_cross_loss}
\end{equation}
is the cross-mode estimator loss stiffness defined analogously to the one-dimensional estimator loss-stiffness in Eq.~\eqref{eq:dd_string_loss_reduction}. Non-zero $k_{nm}''(\omega)$ implies that the thermal noise of the two modes is correlated.

To show that $k_{nm}''(\omega)$ can be nonzero, we recall that the transverse eigenmodes of a tensioned Euler--Bernoulli beam satisfy~\cite{Bokaian1990,Fedorov2019}
\begin{equation}
D' \, w_n''''(x)-T_0 \, w_n''(x)=\mu \, \Omega_n^2 \, w_n(x), \label{eq:dd_string_eigen_equation}
\end{equation}
where $\mu$ is the mass per unit length and, for simplicity, we again assume that $D'$ is frequency-independent.
Taking the complex conjugate, multiplying by $w_m(x)$, integrating along the beam, and integrating by parts while applying the clamped boundary conditions ($w_j(0)=w_j(L)=w_j'(0)=w_j'(L)=0$ for $j=n,m$) gives
\begin{equation}
D'  \int_0^L {w_n''}^*(x) \, w_m'' (x)\,dx+T_0\int_0^L {w_n'}^*(x) \, w_m'(x)\,dx=\mu\Omega_n^2\int_0^L w_n^*(x) \, w_m(x)\,dx. \label{eq:dd_string_mode_orthogonality}
\end{equation}
Since the mechanical eigenmodes are orthogonal, the weighting field overlap on the right-hand side vanishes for $n \ne m$.  Consequently,
\begin{equation}
D' \int_0^L {w_n''}^*(x) \, w_m''(x)\,dx= - T_0\int_0^L {w_n'}^*(x) \, w_m'(x)\,dx, \hspace{3mm}  n\ne m,\label{eq:dd_string_bending_tension_overlap}
\end{equation}
and Eq.~\eqref{eq:dd_string_cross_loss} may be reformulated as
\begin{equation}
k_{nm}''(\omega)=- T_0 \frac{D''(\omega)}{D'} \! \int_0^L {w_n'}^*(x) \, w_m'(x)\,dx, \hspace{3mm} n\ne m. \label{eq:dd_string_correlated_loss}
\end{equation}

Equation~\eqref{eq:dd_string_correlated_loss} shows that tension introduces thermal-force correlations between eigenmodes when the gradients of their weighting fields have nonzero overlap. Physically, these correlations arise because different modes couple to the same fluctuating bending stresses within the material. Measurements of higher odd modes therefore provide information about the thermal forces acting on the fundamental mode. The potential benefit of exploiting this information is particularly large at small $\epsilon$ (large $T_0$), where the ratio $S_{\mathrm{th}}^{(1)}(\omega)/ S_{\mathrm{th}}^{\min}(\omega)$ diverges as $\epsilon^{-1}$ (Eq.~\eqref{eq:dd_string_noise_ratio} and Fig.~\ref{fig:cm_sec5_twomode}({\bf c}). By contrast, in the absence of tension ($T_0\rightarrow 0$, $\epsilon\rightarrow\infty$), $k_{nm}''\rightarrow 0$ for $n\ne m$, and the fundamental mode alone reaches within a factor of $1.034$ of the absolute limit (Eq.~\eqref{eq:supp_untensioned_beam_limit}).

\subsection{Approaching the absolute limit using two modes}
\label{subsec:dd_string_two_modes}

The strong correlations between the thermal forces acting on different modes provide a means to suppress the dominant clamp-associated thermal noise.  As shown by Eq.~\eqref{eq:dd_string_clamp_curvature_expansion_clamp}, the near-clamp curvatures of all odd modes have the same spatial dependence at leading and first order in $\epsilon$, differing only by the factor $(-1)^{(n-1)/2}n$. 
As the beam becomes increasingly dissipation diluted, these common clamp curvatures increasingly dominate the estimator loss stiffness. Consequently, the thermal forces acting on any two odd modes approach perfect correlation or anticorrelation as $L/\ell_b\rightarrow\infty$. This suggests that a suitable combination of two modes could cancel the dominant clamp-associated bending dissipation.

To cancel the leading contributions to the clamp curvature, we choose
\begin{equation}
a=\frac{n}{n-(-1)^{(m-n)/2}m}, \label{eq:dd_string_dark_coefficient}
\end{equation}
in the two-mode estimator of Eq.~\eqref{eq:comb_est}.
This cancels all terms proportional to $G(x)$ in the clamp curvature of Eq.~\eqref{eq:dd_string_clamp_curvature_expansion_clamp}, including those at second order in $\epsilon$. In this sense, it acts as a virtual form of soft clamping~\cite{Tsaturyan2017,Fedorov2019}: rather than physically suppressing the curvature by mechanical design, the curvature is virtually suppressed in the estimation process alone. 

The leading nonvanishing clamp curvature  comes from the mode-dependent term proportional to $H(x)$ in Eq.~\eqref{eq:dd_string_clamp_curvature_expansion_clamp}:
\begin{equation}
w_{m+n,\mathrm{clamp}}''(x) = a w_{m,\mathrm{clamp}}''(x) + (1-a) w_{n,\mathrm{clamp}}''(x) \simeq \frac{\pi^3s_{nm} (n^2-m^2)}{2}\left ( \frac{\ell_b}{L^3} \right ) H(x), \label{eq:dd_string_dark_clamp_residual}
\end{equation}
where, for succinctness, we have defined the mode-dependent coefficient
\begin{equation}
s_{nm}=\frac{m n}{(-1)^{(m-1)/2}n-(-1)^{(n-1)/2}m}.
\end{equation}
It is notable that even this leading residual curvature is strongly suppressed at the clamps themselves, where $G(x)\simeq1$ but 
$H(x)\simeq e^{-1/\epsilon}/\epsilon$ (Eq.~\eqref{eq:fnG}), which vanishes exponentially as $\epsilon\rightarrow0$. 
Using Eq.~\eqref{eq:dd_string_clamp_curvature_expansion_int}, the leading-order interior curvature contribution is
\begin{equation}
w_{m+n,\mathrm{int}}''(x)=  a w_{m,\mathrm{int}}''(x) + (1-a) w_{n,\mathrm{int}}''(x)  \simeq\frac{\pi^2s_{nm}}{L^2}\left[n\sin\left(\frac{n\pi x}{L}\right)-m\sin\left(\frac{m\pi x}{L}\right)\right]. \label{eq:dd_string_dark_interior}
\end{equation}

Calculating the estimator loss stiffness for both the clamp and interior curvature contributions using Eq.~\eqref{eq:dd_string_loss_reduction}, 
we obtain
\begin{eqnarray}
k''_{m+n,\mathrm{clamp}} &\simeq& \pi^6 (m^2-n^2 )^2 s_{nm}^2  \frac{D''(\omega)}{8}\left ( \frac{\ell_b}{L^2} \right )^3 \label{eq:dd_string_dark_clamp_loss}\\
k''_{m+n,\mathrm{int}} &\simeq& \pi^4 (m^2+n^2) s_{nm}^2 \frac{D''(\omega)}{2} \left ( \frac{1}{L} \right)^3, \label{eq:dd_string_dark_interior_loss}
\end{eqnarray}
where we have used the relation $\int_0^L H(x)^2dx\simeq\ell_b/2$ and the orthogonality of distinct sinusoidal harmonics.

The ratio of the clamp and interior contributions is therefore
\begin{equation}
\frac{k''_{m+n,\mathrm{clamp}}}{k''_{m+n,\mathrm{int}}}\simeq\frac{\pi^2}{4} \frac{(m^2-n^2)^2}{(m^2+n^2)}\epsilon^3. \label{eq:dd_string_dark_loss_ratio}
\end{equation}
This ratio approaches zero as $\epsilon\rightarrow0$, in which limit the contribution from clamp curvature becomes negligible compared to the interior contribution. Similarly to the preceding section, the Cauchy--Schwarz inequality ensures that the cross term between the clamp and interior curvatures is also negligible. Consequently, the combined estimator loss stiffness is dominated by the sinusoidal interior (Eq.~\eqref{eq:dd_string_dark_interior_loss}), with
corresponding thermal-force-noise spectrum:
\begin{equation}
S_\mathrm{th}^{(m+n)}(\omega)\simeq\frac{2k_BT }{\omega} \left (  \frac{\pi^4 (m^2+n^2) s_{nm}^2}{L^3} \right )D''(\omega). \label{eq:dd_string_dark_modal_noise}
\end{equation}
Comparing with the absolute thermodynamic limit of Eq.~\eqref{eq:dd_string_absolute_noise}, we obtain
\begin{equation}
\frac{S_\mathrm{th}^{(m+n)}(\omega)}{S_\mathrm{th}^{\rm min}(\omega)}\simeq\frac{\pi^4 (m^2+n^2)s_{nm}^2}{384}. \label{eq:dd_string_dark_absolute_ratio}
\end{equation}
Unlike single-mode sensing, where this ratio increases as $1/\epsilon$ (Eq.~\eqref{eq:dd_string_noise_ratio}), the combined estimator approaches a fixed multiple of the absolute thermodynamic limit as $\epsilon\rightarrow0$.

As an example, we consider two-mode estimation using the first and third modes ($m=1$ and $n = 3$). In this case,
Eq.~\eqref{eq:dd_string_dark_coefficient} gives $a=3/4$, so that the estimator weighting field is
\begin{equation}
w_{1+3}(x)\simeq\frac{3\sin(\pi x/L)-\sin(3\pi x/L)}{4}=\sin^3(\pi x/L).
\end{equation}
This is compared to the optimal weighting field and the fundamental mode weighting field in Fig.~\ref{fig:cm_sec5_twomode}({\bf a})~and~({\bf b}) (green). Evidently, compared to the fundamental mode, it has greatly suppressed slope near the clamps. Fig.~\ref{fig:cm_sec5_twomode}({\bf b}) compares the curvatures of the weighting fields, including the third mode. 
The exponentially-increasing near-clamp curvature of the fundamental (red) and third (purple, dot-dashed) modes destructively interfere in the two-mode estimator. This results in significantly improved sensitivity. Fig.~\ref{fig:cm_sec5_twomode}({\bf c}) compares the sensitivity of the different estimators as a function of $\epsilon$, showing the divergence of the fundamental mode estimator from both the absolute thermodynamic limit and the two-mode estimator as $\epsilon \rightarrow 0$.  From Eq.~\eqref{eq:dd_string_dark_absolute_ratio}, in the limit that $\epsilon \ll 1$, the two-mode estimator closely approaches the absolute limit, achieving a sensitivity of 
\begin{equation}
S_\mathrm{th}^{(1+3)}(\omega)\simeq\frac{15\pi^4}{1024} \,S_\mathrm{th}^{\rm min}(\omega) \simeq 1.43 \, S_\mathrm{th}^{\rm min}(\omega).
\end{equation}

The improvement in force sensitivity arises primarily from exploiting correlations, rather than simply obtaining an additional independent measurement. If the net thermal forces on the modes were uncorrelated, from Eq.~\eqref{eq:dd_string_noise_ratio} their individual loss stiffnesses would provide an improvement factor of only  $1 + m^2/n^2$, or 10/9 for $m=1$ and $n=3$, relative to the fundamental mode. By exploiting the correlations, the improvement instead becomes
\begin{equation}
\frac{S_{\mathrm{th}}^{(1)}}{S_{\mathrm{th}}^{(1+3)}}
\simeq\frac{16}{45\pi^2}\frac{L}{\ell_b} = \frac{16}{45\pi^2  \epsilon},
\label{eq:dd_string_correlation_gain}
\end{equation}
where we have used Eqs.~\eqref{eq:dd_string_noise_ratio}~and~\eqref{eq:dd_string_dark_absolute_ratio}. The improvement therefore grows linearly with beam length, whereas the information obtained from an uncorrelated  third-mode measurement would provide only a bounded improvement. Thus, measurements combining just two eigenmodes can recover a thermal-force sensitivity close to the absolute limit, despite the strong dissipation dilution and large clamp-associated noise of the individual modes. This provides a measurement-based analogue of soft clamping~\cite{Tsaturyan2017,Fedorov2019}.

For instance, a typical high-stress $\mathrm{Si_3N_4}$ nanostring~\cite{Schmid2011,Fedorov2019,Sementilli2022} might have $\epsilon = \ell_b/L = 3\times 10^{-4}$ (e.g, taking $L = 0.76~\mathrm{mm}$, thickness $h = 50~\mathrm{nm}$, prestress $\sigma_0 = 1~\mathrm{GPa}$, Young's modulus $E' = 250~\mathrm{GPa}$), placing it on the far left of Fig.~\ref{fig:cm_sec5_twomode}({\bf c}). Eq.~\eqref{eq:dd_string_noise_ratio} then gives a fundamental-mode thermal noise limit a factor of  $S_\mathrm{th}^{(1)}/S_\mathrm{th}^{\rm min} \simeq \pi^2/(192\epsilon) \simeq 171$ above the absolute limit ($13\times$ in amplitude). Combining the first and third modes to reach $1.43\,S_\mathrm{th}^{\rm min}$ would reduce the noise by $171/1.43 \simeq 120$ ($11\times$ in force sensitivity) -- with even larger gains for centimeter-scale strings reaching $\epsilon \sim 10^{-5}$~\cite{Cupertino2024}.

While it does allow the absolute limit to be approached, the two-mode estimator constructed above is not optimal -- further improved sensitivity can be obtained by balancing minimization of curvature near the clamping points against minimization of interior curvature, rather than setting the weighting factor $a$ to precisely cancel the low-order curvature near the clamps. 
This non-optimality is illustrated in Fig.~\ref{fig:cm_sec5_twomode}({\bf c}), where measurements on the fundamental mode alone outperform the fixed-weight ($a=3/4$, solid green) two-mode estimator for $\epsilon\gtrsim 0.040$. At arbitrary $\epsilon$, setting $\partial k_{m+n}''/\partial a=0$ in Eq.~\eqref{eq:dd_string_loss_expansion} yields the optimal weighting factor
\begin{equation}
a_{\mathrm{opt}}(\epsilon)= \frac{k_n''-k_{nm}''}{k_m''+k_n''-2k_{nm}''},
\end{equation}
For $m=1$ and $n=3$, $a_{\mathrm{opt}}$ is always greater than $3/4$ but approaches it as $\epsilon \rightarrow 0$.
Inserting it into Eq.~\eqref{eq:dd_string_loss_expansion} gives the optimal two-mode estimator loss stiffness
\begin{equation}
k_{m+n,\mathrm{opt}}''=
k_m''-\frac{(k_m''-k_{nm}'')^2}
{k_m''+k_n''-2k_{nm}''}.
\end{equation}
Since $k_{nm}'' < (k_m''+k_n'')/2$, this is always smaller than the single mode loss stiffness, as shown for $m=1$ and $n=3$ by the dash-dotted green curve in Fig.~\ref{fig:cm_sec5_twomode}({\bf c}).

While we have focused here on force estimation, the cancellation of near-clamp curvature could also be physically realized by coherently driving two modes at a common frequency with appropriately chosen relative amplitudes and phases.
This could be viewed as a form of dissipatively dark mode, analogous to dark modes in plasmonic and optomechanical systems~\cite{Lukyanchuk2010,Dong2012,WangClerk2012}, where destructive interference suppresses far-field radiation. Unlike radiatively dark modes, which suppress coupling to external radiation channels, it would suppress coupling to the internal stresses responsible for material dissipation.

To practically realize the improvement  predicted here, one would need to implement measurements of the two modes that are sufficiently precise to resolve their thermal noise at the estimation frequency $\omega$ \cite{Meng2022}. In general, the mode frequencies will be non-degenerate, in which case at least one measurement must be off-resonance, setting a stringent requirement on measurement precision. Alternatively, it may be possible to evade this requirement by designing mechanical sensing structures that feature two degenerate eigenmodes, clamped at the same clamping points and with overlapping curvature at these points.

\subsection{Comparison with existing nanomechanical force sensors}

\begin{figure*}[htbp]
\centering
\includegraphics[width=\linewidth]{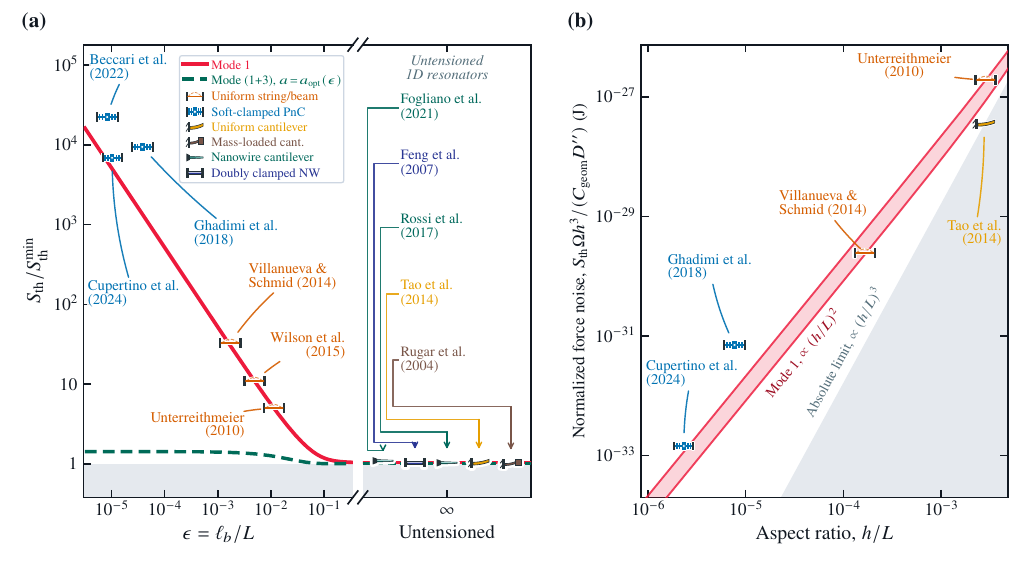}
\caption{Performance of state-of-the-art one-dimensional nanomechanical resonators compared to the  absolute thermodynamic limit. ({\bf a})~Ratio of eigenmode sensitivity to absolute limit as a function of $\epsilon$, showing untensioned resonators ($\epsilon \rightarrow \infty$; green to brown) close to the absolute limit and dissipation diluted resonators diverging from it ($\epsilon \ll 1$; strings: orange; soft-clamped phononic crystals: blue). Red solid and dashed green lines: fundamental mode and two-mode ($1+3$) estimator sensitivities for doubly clamped slender beam, respectively; grey shading: unattainable region below the absolute limit ($S_{\mathrm{th}}/S_{\mathrm{th}}^{\min}<1$). ({\bf b})~Normalized thermal force noise power $S_{\mathrm{th}}\Omega h^3/(C_{\mathrm{geom}} D'') = 4 k_{\mathrm{B}} T\,(S_{\mathrm{th}}/S_{\mathrm{th}}^{\min})\,(h/L)^3$ versus aspect ratio $h/L$ for room-temperature resonators, showing the $(h/L)^2$ scaling of eigenmode sensing (shaded red band; calculated across the $\mathrm{SiN}$ prestress range $\sigma_0\simeq 0.2\text{--}1.1~\mathrm{GPa}$) and $(h/L)^3$ scaling of the fundamental limit (boundary of the grey unattainable region). Here $\Omega$ is the angular resonance frequency of the measured mode, $D''(\Omega)$ is the dissipative bending rigidity (evaluated at the minimum width for phononic crystals), and $C_{\mathrm{geom}}\equiv k''(w_{\mathrm{opt}},\Omega)\,L^3/D''(\Omega)$ is the dimensionless static bending-loss prefactor. $C_{\mathrm{geom}}=3$ for the uniform cantilever~\cite{Tao2014} (Supplementary Information, Eq.~\eqref{eq:cantilever_absolute}), $192$ for the uniform doubly clamped strings~\cite{Unterreithmeier2010,VillanuevaSchmid2014} (Eq.~\eqref{eq:dd_string_absolute_loss}), and $246$~\cite{Ghadimi2018} and $721$~\cite{Cupertino2024} for the phononic-crystal nanobeams obtained from finite-element static bending calculations.}
\label{fig:cm_famous_devices}
\end{figure*}

These results raise two practical questions: how close do existing nanomechanical force sensors come to their absolute thermodynamic limits, and -- given that single-mode readout falls progressively further from that limit as $\epsilon = \ell_b/L$ decreases -- whether dissipation-diluted resonators remain advantageous for force sensing at all. Figure~\ref{fig:cm_famous_devices} addresses both questions. 

Figure~\ref{fig:cm_famous_devices}~({\bf a}) plots the ratio of force sensitivity to absolute limit for representative state-of-the-art nanomechanical resonators as a function of dissipation dilution.
Untensioned cantilevers and nanowires ($\epsilon \to \infty$)~\cite{Tao2014,Rugar2004,Rossi2017,Fogliano2021,Feng2007SiNW} already operate within $10\%$ 
of their $Q$-calibrated bending-loss limits (green to brown resonators, Fig.~\ref{fig:cm_famous_devices}({\bf a})).
By contrast, uniform high-stress $\mathrm{Si_3N_4}$ strings~\cite{Unterreithmeier2010,Wilson2015,VillanuevaSchmid2014} follow the clamped--clamped fundamental-mode curve (red), with thermal noise power spectra a factor of $5\, \text{--}\, 30$ times above the absolute limit (orange resonators, Fig.~\ref{fig:cm_famous_devices}({\bf a})). Here, the departure from the absolute limit arises predominantly from near-clamp bending, with single-mode measurements failing to exploit the associated thermal noise correlations between eigenmodes. 

Soft-clamped phononic-crystal nanobeams~\cite{Ghadimi2018,Beccari2022,Cupertino2024} fall even further short of their absolute limits, by roughly four orders of magnitude ($7 \times 10^3 \, \text{--} \, 2 \times 10^4$ times), as evaluated using finite-element simulations (blue resonators, Fig.~\ref{fig:cm_famous_devices}({\bf a})). Although phononic soft clamping suppresses bending at the physical clamps, it localizes the eigenmode to a small region of the beam. 
By contrast, the optimal estimator weighting field exploits correlations between local thermal forces over a much larger region of the sensing body. This is analogous to the discrete one-dimensional chain example in Section~\ref{sec:opt_weight_field}, in which including a longer chain allows progressively more of the correlated thermal noise to be cancelled.

Taken alone, Fig.~\ref{fig:cm_famous_devices}({\bf a}) might suggest abandoning dissipation dilution in favor of untensioned sensors that already approach the absolute limit. However, dissipation dilution has an important practical advantage: the presence of tension stabilizes the structures, allowing the use of ultra-thin, millimeter-to-centimeter-long resonators. The experimental data in Fig.~\ref{fig:cm_famous_devices}({\bf b}) illustrate the substantial force sensitivity gains that such extreme aspect ratios enable. 
For eigenmode sensing with dissipation-diluted beams, the thermal force-noise power spectral density scales approximately as $(h/L)^2$ (red band), where $h$ is the device thickness. By contrast, the absolute thermodynamic limit scales as $(h/L)^3$ (boundary of grey shaded region). This is only approach by the untensioned uniform cantilever of Tao~{\it et al.}~\cite{Tao2014} in Fig.~\ref{fig:cm_famous_devices}({\bf b}), but -- due to its high aspect ratio -- at thermal force-noise power far from the state-of-the-art. Consequently, reducing the aspect ratio ($h/L$) improves force sensitivity while simultaneously driving eigenmode sensing further from the absolute limit.

This explains why dissipation-diluted resonators achieve state-of-the-art force sensitivity in the kilohertz to megahertz frequency range~\cite{Cupertino2024,Ghadimi2018,Beccari2022}. That they achieve this while operating far from their absolute thermodynamic limits, indicates that large further sensitivity gains are available, for instance through multimode readout or nanomechanical engineering that suppresses near-clamp bending while maintaining a spatially extended estimator weighting field.

\section{Conclusion}

We have established an absolute thermodynamic limit to mechanical force sensing, together with a general prescription for the measurement required to attain it. The limit is a property of the dissipative response of the sensing material and its interaction with the signal, rather than of its mechanical eigenmodes. This places fundamental constraints on the sensitivity gains available from mechanical sensor engineering.

Our results show that even mechanical resonators engineered to have eigenmodes with exceptionally low dissipation can operate far from their absolute thermodynamic sensitivity limit. In particular, we find that the sensitivity of eigenmode-based sensing with dissipation diluted resonators becomes progressively worse as the dissipation dilution or mode localization increases,
and that these effects result from  thermal noise correlations. We introduce the concept of virtual soft clamping, which exploits the correlations between eigenmodes to largely eliminate the degradation due to increasing dissipation dilution. Realizing these improvements experimentally will require sufficiently precise measurements of multiple mechanical modes, motivating the development of both new measurement techniques and new mechanical structures. More broadly, our work provides a framework for the joint optimization of mechanical sensors and their readout, guided by a fundamental understanding of the sensitivity that is ultimately achievable.

\begin{acknowledgments}

The authors acknowledge insightful conversations with David John and Aditya Aditya. This work was primarily supported by the Australian Research Council Centre of Excellence in Quantum Biotechnology (QUBIC, CE230100021). It was also supported by the Australian Research Council and Lockheed Martin Corporation through the Australian Research Council Linkage Grant No. LP190101159;
received Australian Government grant funding through the Critical Technologies Challenge Program (CTCP); and was funded by the Queensland Government through the Department of Environment, Tourism, Science and Innovation’s (DETSI) Quantum 2032 Challenge Program. The Quantum 2032 Challenge Program accelerates quantum sportstech, connects Queensland's research sector with industry, and showcases the state's quantum capabilities as part of Brisbane 2032's legacy.

\end{acknowledgments}

\section*{Author contributions}
W.P.B. led the project, conceptualized the idea, formalized the theoretical approach, derived most results, and led the writing of the manuscript. N.A. and C.M. developed the two-mass force sensor model and prepared most of the figures, with assistance from B.J.C.. C.M. developed the full analytic model for dissipation dilution and the model for optimal two-mode estimation, and performed the comparison to existing nanomechanical force sensors. N.B., B.J.C., and C.M., validated the theoretical results. All authors participated in writing the manuscript. 

\section*{Data Availability}
The numerical data and computational code supporting the findings of this work are available upon request. The experimental results used for comparison are obtained from the published literature cited in the manuscript.

\section*{Conflicts of Interest}
The authors declare no conflicts of interest.

\section*{AI Use Disclosure}
\vspace{12pt}
The authors collaborated with OpenAI's ChatGPT (GPT-5 and GPT-6 series models) as an interactive aid in scientific discussions, mathematical derivations, literature searches, and manuscript preparation. The authors critically evaluated the AI-generated outputs, independently verified the results, and take responsibility for the scientific content of the manuscript.

\bibliographystyle{apsrev4-2}
\bibliography{references}

% ============================================================
% Supplementary Material
% ============================================================

\clearpage

\begin{center}
{\Large\bfseries Supplementary Material\par}
\vspace{0.8em}
{\large\bfseries Absolute thermodynamic limit to force sensing\par}
\vspace{0.8em}
Warwick P. Bowen, Nishta Arora, Nathaniel Bawden, Benjamin J. Carey, Chao Meng
\end{center}

\vspace{1.5em}

% Independent numbering for supplementary material
\setcounter{section}{0}
\setcounter{equation}{0}
\setcounter{figure}{0}
\setcounter{table}{0}

\renewcommand{\thesection}{S\arabic{section}}
\renewcommand{\theequation}{S\arabic{equation}}
\renewcommand{\thefigure}{S\arabic{figure}}
\renewcommand{\thetable}{S\arabic{table}}

% ============================================================
% SUPPLEMENTARY SECTIONS
% ============================================================

\section{Discrete minimization of thermal-force noise}
\label{sec:supp_discrete_minimization}

In this Section we derive the absolute thermodynamic limit based on a discrete node-and-bond model. We first express it as a minimization over the weighting coefficients in the discrete node-and-bond model introduced in Section~\ref{sec:force_est_thermal_noise}. As in the main text, the signal force has the spatial distribution ${\bf v}$, and an unbiased estimator of its amplitude is obtained by weighting the inferred forces on the individual nodes, $\tilde F(\omega)={\bf w}^\dagger{\bf f}(\omega)$, subject to ${\bf w}^\dagger{\bf v}=1$.

Given the discrete noise spectrum of the estimator of Eq.~\eqref{eq:SFF_discrete}, the absolute thermodynamic force-sensitivity limit can be immediately expressed as
\begin{equation}
S_\mathrm{th}^{\rm min}(\omega)=\frac{4k_{\rm B}T}{\omega}\min_{{\bf w}^\dagger{\bf v}=1}{\bf w}^\dagger{\bf K}''(\omega){\bf w}. \label{eq:supp_discrete_minimization}
\end{equation}
This is the discrete counterpart of Eq.~\eqref{SFF_min_minimization}. We now derive analytical expressions for the optimal weighting coefficients and the corresponding minimum noise spectrum using standard results from least-squares estimation of complex parameters.

In particular, we employ the generalized least-squares result introduced by Aitken~\cite{aitken1936iv}, using its extension to complex-valued observations and parameters by Miller~\cite{miller1973complex}. The appropriate estimator is the best linear unbiased estimator (BLUE), since we seek an estimator that is linear in the observations, unbiased with respect to the applied force, and has minimum variance.

Miller considers the complex linear model
\begin{equation}
{\bf z}=H{\boldsymbol\beta}+{\boldsymbol\xi},
\end{equation}
where ${\bf z}$ is a vector of observations, $H$ is a known fixed complex design matrix, ${\boldsymbol\beta}$ is a vector of unknown parameters, and ${\boldsymbol\xi}$ is a zero-mean noise vector with covariance matrix
\begin{equation}
\boldsymbol\Sigma=\left\langle{\boldsymbol\xi}{\boldsymbol\xi}^\dagger\right\rangle.
\end{equation}
Miller denotes the estimator of ${\boldsymbol\beta}$ by ${\bf b}$ and shows that its BLUE is
\begin{equation}
{\bf b}=\left(H^\dagger\boldsymbol\Sigma^{-1}H\right)^{-1}H^\dagger\boldsymbol\Sigma^{-1}{\bf z}. \label{eq:BLUE_general}
\end{equation}
Writing the estimator as ${\bf b}=W^\dagger{\bf z}$, we define the corresponding optimal weighting matrix by
\begin{equation}
W_{\rm opt}^\dagger=\left(H^\dagger\boldsymbol\Sigma^{-1}H\right)^{-1}H^\dagger\boldsymbol\Sigma^{-1}. \label{eq:BLUE_weights_general}
\end{equation}
The covariance matrix of the estimation error, which quantifies the uncertainties in the estimated parameters and the correlations between them, is
\begin{equation}
\left\langle({\bf b}-{\boldsymbol\beta})({\bf b}-{\boldsymbol\beta})^\dagger\right\rangle=\left(H^\dagger\boldsymbol\Sigma^{-1}H\right)^{-1}. \label{eq:BLUE_cov_general}
\end{equation}
The formalism accommodates unequal noise variances through $\boldsymbol\Sigma$ and permits correlations between observation channels.

To apply these results to our problem, at each frequency $\omega$ we collect the inferred force components on all masses into the concatenated observation vector
\begin{equation}
{\bf f}(\omega)=\begin{pmatrix}{\bf f}_1(\omega)\\{\bf f}_2(\omega)\\\vdots\end{pmatrix}=\begin{pmatrix}f_{1x}(\omega)\\f_{1y}(\omega)\\f_{1z}(\omega)\\f_{2x}(\omega)\\f_{2y}(\omega)\\f_{2z}(\omega)\\\vdots\end{pmatrix}.
\end{equation}
Similarly, the known coefficients ${\bf v}_j$ describing the spatial distribution of the signal force are collected into
\begin{equation}
{\bf v}=\begin{pmatrix}{\bf v}_1\\{\bf v}_2\\\vdots\end{pmatrix}=\begin{pmatrix}v_{1x}\\v_{1y}\\v_{1z}\\v_{2x}\\v_{2y}\\v_{2z}\\\vdots\end{pmatrix}.
\end{equation}
We similarly concatenate the signal forces on each mass, ${\bf f}^{\rm signal}_j$, into ${\bf f}^{\rm signal}$, and ${\bf f}^{\rm noise}_j$ into ${\bf f}^{\rm noise}$, so that
\begin{equation}
{\bf f}(\omega)={\bf f}^{\rm signal}(\omega)+{\bf f}^{\rm noise}(\omega),
\end{equation}
with
\begin{equation}
{\bf f}^{\rm signal}(\omega)={\bf v}F(\omega). \label{F_coeff}
\end{equation}
In Miller's notation,
\begin{equation}
{\bf z}\rightarrow{\bf f}(\omega),\qquad H\rightarrow{\bf v},\qquad{\boldsymbol\beta}\rightarrow F(\omega),\qquad\boldsymbol\Sigma\propto{\bf S}_\mathrm{th}(\omega).
\end{equation}
The proportionality in the final correspondence reflects the conversion between the covariance of finite-time Fourier-domain observations and the thermal-force spectral-density matrix. Its scalar factor cancels when calculating the optimal weights.

For the node-and-bond model, write the thermal-force spectral matrix of an individual bond $[jk]$ as
\begin{equation}
{\bf S}_{{\rm th},jk}(\omega)=4k_{\rm B}T\,\mathrm{Re}[\Gamma_{jk}(\omega)]\,\hat{\bf n}_{jk}\hat{\bf n}_{jk}^{\rm T},
\end{equation}
where $\hat{\bf n}_{jk}$ is the bond direction and $\mathrm{Re}[\Gamma_{jk}(\omega)]$ is its dissipative response coefficient. The diagonal $3\times3$ block of the total thermal-force cross-spectral-density matrix is
\begin{equation}
\left[{\bf S}_\mathrm{th}(\omega)\right]_{jj}=\sum_{k\ne j}{\bf S}_{{\rm th},jk}(\omega),
\end{equation}
while the off-diagonal block connecting two masses joined by a bond is
\begin{equation}
\left[{\bf S}_\mathrm{th}(\omega)\right]_{jk}=-{\bf S}_{{\rm th},jk}(\omega),\qquad j\ne k,
\end{equation}
with the block equal to zero when masses $j$ and $k$ are not directly connected, reflecting the equal-and-opposite thermal forces exerted by each bond on its two endpoints.

Since $F(\omega)$ is a single scalar parameter, Miller's parameter estimate ${\bf b}$ reduces to the scalar estimate $\tilde F(\omega)$. Correspondingly, the weighting matrix $W$ defined above has only a single column, which we denote by the weighting vector
\begin{equation}
{\bf w}(\omega)=\begin{pmatrix}{\bf w}_1(\omega)\\{\bf w}_2(\omega)\\\vdots\end{pmatrix}=\begin{pmatrix}w_{1x}(\omega)\\w_{1y}(\omega)\\w_{1z}(\omega)\\w_{2x}(\omega)\\w_{2y}(\omega)\\w_{2z}(\omega)\\\vdots\end{pmatrix}.
\end{equation}
Thus, for our single-parameter problem, $W={\bf w}$ and the force estimator is $\tilde F(\omega)={\bf w}^\dagger(\omega){\bf f}(\omega)$. Employing the unbiasedness condition of Eq.~\eqref{unbiasedness_condition_simple_discrete} together with 
Eq.~\eqref{eq:BLUE_general} then gives
\begin{equation}
\tilde F(\omega)=\frac{{\bf v}^\dagger{\bf S}_\mathrm{th}^{-1}(\omega){\bf f}(\omega)}{{\bf v}^\dagger{\bf S}_\mathrm{th}^{-1}(\omega){\bf v}}. \label{eq:F_optimal_estimator}
\end{equation}
and, comparing with $\tilde F(\omega)={\bf w}^\dagger(\omega){\bf f}(\omega)$, Eq.~\eqref{eq:BLUE_weights_general} gives
\begin{equation}
{\bf w}_\mathrm{opt}(\omega)=\frac{{\bf S}_\mathrm{th}^{-1}(\omega){\bf v}}{{\bf v}^\dagger{\bf S}_\mathrm{th}^{-1}(\omega){\bf v}}. \label{eq:optimal_weights}
\end{equation}
The minimum thermal-noise spectrum can now be obtained by substituting these optimal weights into the sum of the contributions from all bonds:
\begin{eqnarray}
S_{\rm th}^{\rm min}(\omega)&=&\sum_{[jk]}\left({\bf w}_{j, \mathrm{opt}}(\omega)-{\bf w}_{k, \mathrm{opt}}(\omega)\right)^\dagger{\bf S}_{{\rm th},jk}(\omega)\left({\bf w}_{j, \mathrm{opt}}(\omega)-{\bf w}_{k, \mathrm{opt}}(\omega)\right)\label{eq:min_force_noise_bonds}\\
&=&4k_{\rm B}T\sum_{[jk]}\mathrm{Re}[\Gamma_{jk}(\omega)]\left|\hat{\bf n}_{jk}\cdot\left({\bf w}_{j, \mathrm{opt}}(\omega)-{\bf w}_{k, \mathrm{opt}}(\omega)\right)\right|^2.
\end{eqnarray}
Thus, the absolute thermal-noise limit is determined entirely by the dissipation of the individual bonds and by how the optimal estimator weights project onto their directions. Notably, only the {\it differences} between weights on pairs of masses connected by bonds matter.

Substituting the optimal weights of Eq.~\eqref{eq:optimal_weights} into Eq.~\eqref{eq:weighted_force_noise}, we can equivalently express the minimum thermal-force noise spectrum as
\begin{equation}
S_{\rm th}^{\rm min}(\omega)=\left[{\bf v}^\dagger{\bf S}_\mathrm{th}^{-1}(\omega){\bf v}\right]^{-1}. \label{eq:min_force_noise}
\end{equation}
Using Eq.~\eqref{eq:Sff_matrix}, we can equivalently express the optimal estimator and absolute thermodynamic limit in terms of the discrete loss-stiffness matrix:
\begin{equation}
{\bf w}_\mathrm{opt}(\omega)=\frac{[{\bf K}''(\omega)]^{-1}{\bf v}}{{\bf v}^\dagger[{\bf K}''(\omega)]^{-1}{\bf v}}. \label{eq:supp_opt_weights_K}
\end{equation}
\begin{equation}
S_{\rm th}^{\rm min}(\omega)=\frac{4k_{\rm B}T}{\omega}\left[{\bf v}^\dagger[{\bf K}''(\omega)]^{-1}{\bf v}\right]^{-1}. \label{eq:supp_min_force_noise_K}
\end{equation}
These expressions agree with the fictitious static deformation construction in the main text: solving ${\bf K}''(\omega){\bf u}_{\rm fict, stat} =F_{\rm stat}{\bf v}$ and normalizing the resulting deformation gives precisely ${\bf w}_\mathrm{opt}={\bf w}_{\rm fict, stat}$.

For use in the following examples, we note that the bond decomposition of Eq.~\eqref{eq:min_force_noise_bonds} applies equally to non-optimal estimators. For an arbitrary weighting vector ${\bf w}$ satisfying the unbiasedness condition, the thermal-force noise spectrum is
\begin{equation}
S_{\rm th}({\bf w},\omega)
=4k_{\rm B}T\sum_{[jk]}\mathrm{Re}[\Gamma_{jk}(\omega)]
\left|\hat{\bf n}_{jk}\cdot
\left({\bf w}_j-{\bf w}_k\right)\right|^2.
\label{eq:force_noise_bonds}
\end{equation}

\section{Example: tension-force sensing with a one-dimensional chain}
\label{sec:ex_1D_free_fixed_tens}

\begin{figure}[!htbp]
  \centering
  \includegraphics[width=1\linewidth]{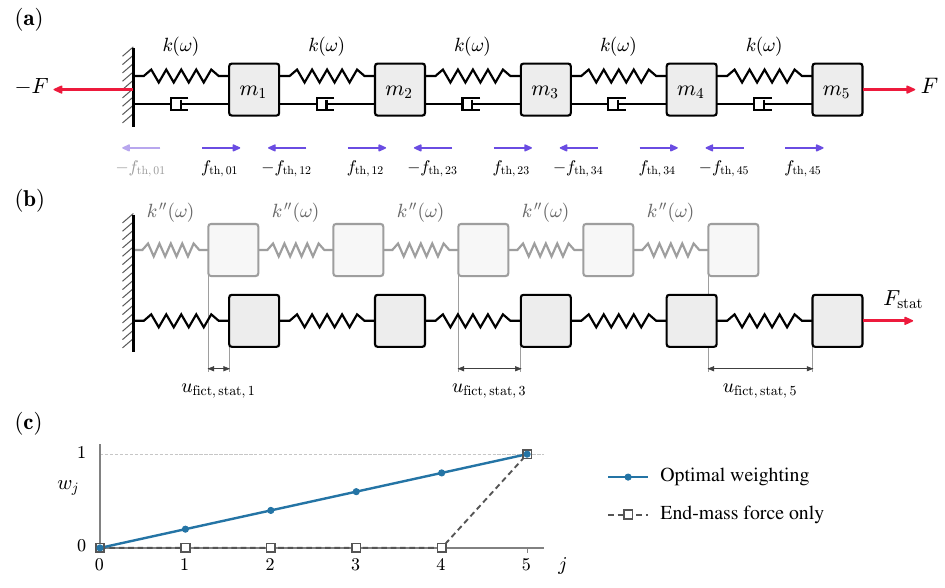}
  \caption{Depiction of a one-dimensional force sensor comprising $N$ masses connected in series to a fixed support by identical dissipative springs ($N=5$ shown). (a) A uniform tension force produces equal and opposite net signal forces at the endpoints (red), while each spring exerts equal and opposite fluctuating thermal forces (purple) on the bodies it connects. (b) Fictitious elastic chain with static spring stiffnesses $k''(\omega)$, whose normalised static deformation reveals the optimal estimator weights. (c) Comparison of the optimal estimator weights with those corresponding to the free-end mass alone.}
  \label{fig:linear_chain}
\end{figure}

As an illustrative application of the discrete results derived in the preceding section, we extend the two-mass model of Section~\ref{subsec:two-mass} to a one-dimensional chain of $N$ masses connected in series to a fixed support by $N$ identical dissipative springs. The sensing masses are labelled $j=1,\ldots,N$, with the fixed environmental mass labelled $j=0$. Each spring has loss stiffness $k''(\omega)$, or equivalently dissipative response coefficient $\mathrm{Re}[\Gamma(\omega)]=k''(\omega)/\omega$.

We restrict the motion and forces to the axial direction of the chain, so that the vector weights ${\bf w}_j$ and signal-force coefficients ${\bf v}_j$ reduce to scalars $w_j$ and $v_j$, respectively. The bond-noise expression of Eq.~\eqref{eq:force_noise_bonds} then simplifies to
\begin{equation}
S_{\rm th}({\bf w},\omega)
=\frac{4k_{\rm B}T}{\omega}k''(\omega)
\sum_{j=0}^{N-1}|w_{j+1}-w_j|^2.
\label{eq:chain_noise}
\end{equation}
The absolute thermodynamic limit is obtained by minimizing this expression subject to the unbiasedness condition of Eq.~\eqref{unbiasedness_condition_simple_discrete}. Since we consider real signal-force coefficients and the loss-stiffness matrix is real, the optimal weights can be chosen to be real. Defining the weight differences $\delta w_j=w_{j+1}-w_j$, we therefore have
\begin{equation}
S_{\rm th}({\bf w},\omega)
=\frac{4k_{\rm B}T}{\omega}k''(\omega)
\sum_{j=0}^{N-1}\delta w_j^2,
\end{equation}
with unbiasedness requiring
\begin{equation}
\sum_{j=0}^{N}w_jv_j=1.
\label{unbiassed_1D}
\end{equation}

We consider a uniform tension force $F$ across the chain. The equal and opposite signal forces exerted by neighbouring springs cancel on the interior masses, leaving only signal forces on the two endpoints, with force coefficients
\begin{equation}
v_0=-1,\qquad v_N=1,\qquad v_j=0
\quad (1\leq j<N).
\end{equation}
For this one-dimensional chain, the estimator noise spectrum of Eq.~\eqref{eq:force_noise_bonds} reduces to
\begin{equation}
S_{\rm th}({\bf w},\omega)
=\frac{4k_{\rm B}T}{\omega}k''(\omega)
\sum_{j=0}^{N-1}|\delta w_j|^2,
\label{eq:chain_noise_reduced}
\end{equation}
where $\delta w_j=w_{j+1}-w_j$ is the difference in the estimator weights across the spring connecting masses $j$ and $j+1$.

\subsection{Absolute thermodynamic limit}

The unbiasedness condition requires $w_N-w_0=1$, or equivalently
\begin{equation}
\sum_{j=0}^{N-1}\delta w_j=1.
\end{equation}
Applying the Cauchy--Schwarz inequality gives
\begin{equation}
N\sum_{j=0}^{N-1}|\delta w_j|^2
\geq
\left|\sum_{j=0}^{N-1}\delta w_j\right|^2=1.
\end{equation}
Equality is achieved when all weight differences are equal, giving
\begin{equation}
\delta w_{j,\rm opt}=\frac{1}{N}.
\end{equation}
Taking the force on the fixed environmental mass to be inaccessible ($w_0=0$), the optimal weights therefore increase linearly along the chain,
\begin{equation}
w_{j,\rm opt}=\frac{j}{N}.
\label{eq:chain_opt_weights}
\end{equation}
As expected from the general theory, these weights are proportional to the static deformation of a fictitious chain in which each spring has static stiffness $k''(\omega)$ and a static tension force is applied. Substitution into Eq.~\eqref{eq:chain_noise} gives the absolute thermodynamic limit
\begin{equation}
S_{\rm th}^{\rm min}(\omega)
=\frac{4k_{\rm B}T}{\omega}\frac{k''(\omega)}{N}.
\label{fixed_tension_limit}
\end{equation}
Since the estimator noise depends only on the differences between the weights, allowing the force on the environmental mass to be measured introduces an arbitrary additive constant into the optimal weights but does not improve the absolute thermodynamic limit.

\subsection{Force sensing on only the end mass}

For comparison, consider estimating the tension force from a measurement of the driving force on the free-end mass alone, since this is the only sensing mass on which a nonzero signal force acts. This corresponds to $w_N=1$ and all other weights being zero. From Eq.~\eqref{eq:chain_noise}, the resulting thermal-force noise spectrum is
\begin{equation}
S_{\rm th}^{\rm end}(\omega)
=\frac{4k_{\rm B}T}{\omega}k''(\omega),
\end{equation}
a factor of $N$ above the absolute thermodynamic limit of Eq.~\eqref{fixed_tension_limit}.

The physical origin of this improvement can be understood by explicitly constructing the optimal force estimator. Denoting the fluctuating force exerted by the spring connecting masses $j$ and $j+1$ on mass $j+1$ by $f_{\rm th,j(j+1)}$, and recalling that each spring exerts equal and opposite fluctuating forces on the masses it connects, we obtain
\begin{equation}
\tilde F_{\rm opt}
=F+\sum_{j=0}^{N-1}\delta w_{j,\rm opt}
f_{\rm th,j(j+1)}
=F+\frac{1}{N}\sum_{j=0}^{N-1}f_{\rm th,j(j+1)}.
\label{eq:chain_opt_estimator}
\end{equation}
Thus, rather than being subject to the thermal-force noise of a single spring, the optimal estimator is subject to the average of the uncorrelated thermal forces generated by all $N$ springs. This reduces the thermal-force noise power spectral density by a factor of $N$.

\section{Estimator loss-stiffness for a slender one-dimensional beam}
\label{suppsec:dd_string_1d}

Here, we reduce the estimator loss-stiffness of Eq.~\eqref{eq:sdgfwef} to one dimension for a slender beam, allowing for both longitudinal and transverse deformation and spatially non-uniform mechanical loss. We use the Euler--Bernoulli approximation, in which shear deformation and rotary inertia are neglected~\cite{Bokaian1990,Fedorov2019}. For a slender beam bending in the $x$--$z$ plane, where $x$ is the longitudinal coordinate along the beam, and with stress-free lateral surfaces, $\sigma_{xx}$ is the only nonzero stress component to leading order~\cite{UguralFenster2003}. The three-dimensional constitutive relation $\boldsymbol{\sigma}={\bf C}:\boldsymbol{\epsilon}$ can then be reduced to the uniaxial relation~\cite{Obermayer2022}
\begin{equation}
\sigma_{xx}=E(x,\omega)\epsilon_{xx}, \qquad E(x,\omega)=\frac{1}{[{\bf C}^{-1}(x,\omega)]_{xxxx}},
\label{eq:dd_string_youngs_modulus}
\end{equation}
where $E(x,\omega)=E'(x,\omega)+iE''(x,\omega)$ is the complex Young's modulus in the longitudinal direction. We allow the material properties to vary along the beam but assume them to be uniform across its cross-section. The mechanical response of the beam to bending is then governed by its complex bending rigidity~\cite{Bokaian1990,Fedorov2019}
\begin{equation}
D(x,\omega)=E(x,\omega)I=D'(x,\omega)+iD''(x,\omega),
\end{equation}
where $I=\int_A z^2\,dA$ is the second moment of area about the centroidal bending axis. Here, $D'(x,\omega)$ and $D''(x,\omega)$ are the elastic and dissipative bending rigidities, respectively, with loss tangent $\phi(x,\omega)=D''(x,\omega)/D'(x,\omega)=E''(x,\omega)/E'(x,\omega)$.

We consider longitudinal and transverse displacements $u_\parallel(x)$ and $u(x)$ of the beam's centerline, respectively. Within the Euler--Bernoulli approximation, the leading-order vector displacement field is~\cite{Fedorov2019,Sementilli2022,Heyliger2013}
\begin{equation}
{\bf u}({\bf r})\simeq\left(u_\parallel(x)-zu'(x),\,0,\,u(x)\right),
\label{eq:dd_string_vector_displacement}
\end{equation}
where $z$ is measured from the centroid of the cross-section and, here and below, primes on functions of position denote spatial derivatives, whereas primes on material parameters denote their storage and loss components. The axial strain can then be obtained from Eq.~\eqref{eq:strain_op} as
\begin{equation}
\epsilon_{xx}({\bf u})=u_\parallel'(x)-zu''(x).
\label{eq:dd_string_bending_strain}
\end{equation}
The smaller displacement corrections associated with transverse Poisson relaxation are accounted for through the effective Young's modulus in Eq.~\eqref{eq:dd_string_youngs_modulus}.

Using the uniaxial constitutive relation, the dissipative strain-energy density can be written
\begin{equation}
\boldsymbol{\epsilon}^*({\bf u}):{\bf C}'':\boldsymbol{\epsilon}({\bf u})=\operatorname{Im}\left[\epsilon_{xx}^*({\bf u})\sigma_{xx}\right]=E''(x,\omega)|\epsilon_{xx}({\bf u})|^2.
\label{eq:dd_string_loss_density}
\end{equation}
The same expression applies to an arbitrary estimator weighting field within the reduced beam model, replacing $u_\parallel(x)$ and $u(x)$ by longitudinal and transverse weighting fields $w_\parallel(x)$ and $w(x)$, respectively. Substituting into Eq.~\eqref{eq:sdgfwef} gives
\begin{equation}
k''({\bf w},\omega)=\int_0^L E''(x,\omega)\int_A\left|w_\parallel'(x)-zw''(x)\right|^2\,dA\,dx.
\end{equation}
Since $z$ is measured from the centroid, $\int_A z\,dA=0$, so that the cross-terms between longitudinal and bending deformation vanish.
Integrating over the cross-section then yields the one-dimensional estimator loss-stiffness
\begin{equation}
k''({\bf w},\omega)=\int_0^L\left[E''(x,\omega)A|w_\parallel'(x)|^2+D''(x,\omega)|w''(x)|^2\right]dx,
\label{eq:beam_loss_reduction_general}
\end{equation}
where $L$ and $A$ are the length and cross-sectional area of the beam, respectively. As in the standard dissipation-dilution model, we assume that any static axial tension contributes conservative geometric stiffness but no additional dissipative stiffness~\cite{Fedorov2019}. The estimator loss-stiffness is therefore the sum of independent longitudinal and bending contributions.

For purely transverse weighting fields in a uniform beam, Eq.~\eqref{eq:beam_loss_reduction_general} reduces to
\begin{equation}
k''(w,\omega)=D''(\omega)\int_0^L|w''(x)|^2\,dx.
\label{eq:dd_string_loss_reduction_supp}
\end{equation}

\section{Example: cantilever with non-uniform loss}
\label{sec:cant_nonuni_loss}

We now illustrate how spatially non-uniform mechanical loss can cause conventional force measurements to fall substantially short of the absolute thermodynamic limit. We consider a slender Euler--Bernoulli cantilever of length $L$ subject to a transverse signal force at its free end. We take it to have spatially uniform elastic bending rigidity $D'(\omega)$ but spatially varying loss tangent $\phi(x,\omega)$, so that it has complex bending rigidity $D(x,\omega)=D'(\omega)+iD''(x,\omega)$, with dissipative bending rigidity
\begin{equation}
D''(x,\omega)=\phi(x,\omega)D'(\omega).
\end{equation}
We compare the absolute thermodynamic force sensitivity to that obtained by measuring the displacement of the tip in the quasistatic limit. From Section~\ref{sec:displace_sens}, these sensitivities coincide for a spatially uniform loss tangent.

From Eq.~\eqref{eq:beam_loss_reduction_general}, the estimator loss-stiffness for a purely transverse weighting field is
\begin{eqnarray}
k''(w,\omega)&=&\int_0^L D''(x,\omega)|w''(x)|^2\,dx\\
&=& D'(\omega) \int_0^L \phi(x,\omega)|w''(x)|^2\,dx,
\end{eqnarray}
where the weighting field must satisfy the clamped boundary conditions $w(0)=w'(0)=0$ and, since the signal is a transverse point force at the tip, the unbiasedness condition is $w(L)=1$.

\subsection{Absolute thermodynamic sensitivity limit}

To determine the absolute thermodynamic limit, we apply the fictitious static elasticity method developed in the main text. In the quasistatic limit, the bending moment induced by a force $F$ on the beam is 
\begin{equation}
M(x)=F(L-x).
\end{equation}
 The Euler--Bernoulli moment--curvature relation relates this bending moment to the resulting beam curvature as~\cite{GereGoodno2013} 
 \begin{equation}
 M(x)=D(x,0)u''(x).
 \end{equation}
Following our fictitious static elasticity method, we replace the zero-frequency elastic bending rigidity $D'(0)$ with the dissipative bending rigidity at the signal frequency $D''(x,\omega)$, setting $D(x,0)=D''(x,\omega)$. Under a static transverse tip force $F_{\rm stat}$ at the end of the beam, we then find that the curvature of the fictitious beam is
\begin{equation}
u_{\rm fict}''(x)=\frac{M(x)}{D''(x,\omega)} = \frac{F_{\rm stat}(L-x)}{D''(x,\omega)} = \frac{1}{D'(\omega)} \frac{F_{\rm stat}(L-x)}{\phi(x,\omega)}.
\end{equation}
Integrating twice subject to the clamped boundary conditions gives the tip displacement
\begin{equation}
u_{\rm fict}(L)=\frac{F_{\rm stat}}{D'(\omega)}\int_0^L\frac{(L-x)^2}{\phi(x,\omega)}\,dx.
\end{equation}
The optimal weighting field is $w_{\rm opt}(x)=u_{\rm fict}(x)/u_{\rm fict}(L)$, and its curvature is therefore
\begin{equation}
w_{\rm opt}''(x)=\frac{(L-x)}{\phi(x,\omega)}\left [ \displaystyle\int_0^L\frac{(L-x)^2}{\phi(x,\omega)}\,dx \right ]^{-1}.
\label{eq:cantilever_nonuniform_optimal_curvature}
\end{equation}
Substituting into the one-dimensional estimator loss-stiffness gives
\begin{equation}
k''(w_{\rm opt},\omega)= D'(\omega) \left[\int_0^L\frac{(L-x)^2}{\phi(x,\omega)}\,dx\right]^{-1} = \frac{3D'(\omega)}{L^3} \left \langle \frac{1}{\phi (x,\omega)} \right \rangle_\textrm{bend}^{-1},
\label{eq:cantilever_Kmin_nonuniform}
\end{equation}
where we have defined the normalised bending-energy-weighted average
\begin{equation}
\langle g(x)\rangle_\mathrm{bend}=\frac{3}{L^3}\int_0^L(L-x)^2g(x)\,dx, \label{suppeq_bend_ave}
\end{equation}
The absolute thermodynamic force-noise spectrum then follows as
\begin{equation}
S_\mathrm{th}^{\rm min}(\omega)=\frac{4k_BT}{\omega}\frac{3 D'(\omega)}{L^3}\left\langle\frac{1}{\phi(x,\omega)}\right\rangle_{\rm bend}^{-1}. \label{suppeq_tip_abs}
\end{equation}

\subsection{Tip-deflection measurement}

From Section~\ref{sec:displace_sens}, in the quasistatic regime a cantilever with spatially uniform loss tangent and no additional lossless restoring forces is a uniform-phase sensing body. Under conditions of thermal equilibrium, the optimal displacement measurement for a transverse force applied at the tip is therefore simply a measurement of the tip deflection. Here we determine the sensitivity of this measurement for a cantilever with spatially non-uniform loss.

From Eq.~\eqref{eq:displacement_to_force_weighting}, the force-estimator weighting field associated with a displacement measurement is ${\bf w}=\boldsymbol\chi^\dagger(\omega)\,{\bf w}_{\rm disp}$. For a tip-deflection measurement, the displacement weighting matches the signal-force distribution, ${\bf w}_{\rm disp}\propto{\bf v}$. Imposing the unbiasedness condition of Eq.~\eqref{eq:unbias_disp} gives
\begin{equation}
{\bf w}_{\rm tip}=\frac{\boldsymbol\chi^\dagger(\omega)\,{\bf v}}{\langle{\bf v},\boldsymbol\chi^\dagger(\omega)\,{\bf v}\rangle}.
\label{supp_eq_asdg}
\end{equation}
Since the mechanical response is reciprocal and the signal-force distribution ${\bf v}$ is real, we have
\begin{equation}
{\bf w}_{\rm tip}=\left(\frac{{\bf u}_{\rm def}}{q_{\rm def}}\right)^*,
\end{equation}
where ${\bf u}_{\rm def}=F^{\rm signal}\boldsymbol\chi(\omega)\,{\bf v}$ is the complex amplitude of the deformation of the real beam under the signal force and $q_{\rm def}=\langle{\bf v},{\bf u}_{\rm def}\rangle$ is the resulting tip displacement. We calculate this deformation in the quasistatic limit.

Using the expressions for the quasistatic bending moment and the Euler--Bernoulli moment--curvature relation introduced in the preceding subsection, but now retaining the complex bending rigidity of the real beam, we obtain
\begin{equation}
u_{\rm def}''(x)=\frac{F^{\rm signal}(L-x)}{D'(\omega)+iD''(x,\omega)}=\frac{F^{\rm signal}(L-x)}{D'(\omega)[1+i\phi(x,\omega)]}.
\end{equation}
In the weak-loss limit, $\phi(x,\omega)\ll1$ throughout the cantilever, this reduces to
\begin{equation}
u_{\rm def}''(x)\simeq\frac{F^{\rm signal}(L-x)}{D'(\omega)}.
\end{equation}
Integrating twice subject to the clamped boundary conditions $u_{\rm def}(0)=u_{\rm def}'(0)=0$ gives
\begin{equation}
u_{\rm def}(x)\simeq\frac{F^{\rm signal}x^2(3L-x)}{6D'(\omega)},
\end{equation}
so that the tip displacement $q_{\rm def}=u_{\rm def}(L)\simeq F^{\rm signal}L^3/[3D'(\omega)]$. The curvature of the estimator weighting field is therefore
\begin{equation}
w_{\rm tip}''(x)=\left(\frac{u_{\rm def}''(x)}{u_{\rm def}(L)}\right)^*\simeq\frac{3(L-x)}{L^3}.
\end{equation}
Unlike the optimal weighting field in Eq.~\eqref{eq:cantilever_nonuniform_optimal_curvature}, this is independent of the spatial distribution of mechanical loss to leading order in the loss tangent. Substituting into the one-dimensional estimator loss-stiffness of Eq.~\eqref{eq:beam_loss_reduction_general} and using Eq.~\eqref{suppeq_bend_ave} gives
\begin{equation}
k''(w_{\rm tip},\omega)\simeq\frac{9D'(\omega)}{L^6}\int_0^L(L-x)^2\phi(x,\omega)\,dx = \frac{3D'(\omega)}{L^3}\langle\phi(x,\omega)\rangle_\mathrm{bend},
\end{equation}
so that the thermal force-noise spectrum for the tip-deflection measurement is
\begin{equation}
S_\mathrm{th}^{\rm tip}(\omega)\simeq\frac{12k_BT D'(\omega)}{\omega L^3}\langle\phi(x,\omega)\rangle_\mathrm{bend}.
\label{suppeq_tip_conv}
\end{equation}

\subsection{Comparison of absolute and conventional limits}

Inspecting Eqs.~\eqref{suppeq_tip_abs}~and~\eqref{suppeq_tip_conv}, we see that the optimal and conventional force sensitivities  are determined by the weighted harmonic and arithmetic means of the material loss tangent, respectively. Their ratio is
\begin{equation}
\frac{S_\mathrm{th}^{\rm tip}(\omega)}{S_\mathrm{th}^{\rm min}(\omega)}\simeq\langle\phi(x,\omega)\rangle_\mathrm{bend}\left\langle\frac{1}{\phi(x,\omega)}\right\rangle_\mathrm{bend}\geq1,
\label{eq:cantilever_nonuniform_ratio_supp}
\end{equation}
where the inequality follows from the Cauchy--Schwarz inequality, with equality only for spatially uniform loss tangent. Physically, the optimal estimator suppresses the contribution of highly dissipative regions by redistributing the curvature of its weighting field towards regions of low mechanical loss.

To illustrate the magnitude of the improvement that can be achieved, consider a cantilever containing two regions with loss tangents $\phi_1$ and $\phi_2$, with region 2 occupying a fraction $\lambda=\ell/L$ of the cantilever length. The weighted averages are
\begin{equation}
\langle\phi(x,\omega)\rangle_\mathrm{bend}=(1-p)\phi_1+p\phi_2,\qquad \left\langle\frac{1}{\phi(x,\omega)}\right\rangle_\mathrm{bend}=\frac{1-p}{\phi_1}+\frac{p}{\phi_2},
\end{equation}
where
\begin{equation}
p=\frac{3}{L^3}\int_{\mathrm{region}\,2}(L-x)^2\,dx
\end{equation}
is the fraction of the static bending energy stored in region 2. Evaluating this integral gives $p=1-(1-\lambda)^3$ when region 2 is adjacent to the clamp, and $p=\lambda^3$ when it is adjacent to the free end.

Substituting into Eq.~\eqref{eq:cantilever_nonuniform_ratio_supp}, we obtain
\begin{equation}
\frac{S_\mathrm{th}^{\rm tip}(\omega)}{S_\mathrm{th}^{\rm min}(\omega)}\simeq1+p(1-p)\frac{(\phi_2-\phi_1)^2}{\phi_1\phi_2}.
\label{eq:cantilever_two_loss_ratio}
\end{equation}
The importance of a dissipative region depends strongly on its position. For example, a region occupying 10\% of the cantilever length accounts for 27.1\% of the static bending energy when located adjacent to the clamp, compared with only 0.1\% when located adjacent to the free end.

For a given pair of loss tangents, the conventional sensitivity is furthest from the absolute thermodynamic limit when $p=1/2$, in which case
\begin{equation}
\frac{S_\mathrm{th}^{\rm tip}}{S_\mathrm{th}^{\rm min}}\simeq1+\frac{(\phi_2-\phi_1)^2}{4\phi_1\phi_2}.
\end{equation}
For strongly contrasting loss tangents, $\phi_2\gg\phi_1$, this ratio approaches $\phi_2/(4\phi_1)$. Thus, spatially non-uniform loss can cause arbitrarily large departures from the absolute thermodynamic limit within this model, even for quasistatic displacement measurements of a simple mechanical structure.

\section{Sensitivity of eigenmode measurements compared to the absolute thermodynamic limit}
\label{sec:supp_eigen_sens}

Equation~\eqref{eq:modal_continuum_noise} in Section~\ref{sec:force_sens_eig} of the main text gives the thermal-force noise of an eigenmode-based signal force measurement. Here, we compare that limit to the absolute thermodynamic force-sensitivity limit, showing that an appropriately weighted set of measurements on all mechanical eigenmodes can approach the absolute limit and that in certain circumstances, it can also be approached for a measurement on a single eigenmode.

Comparing Eq.~\eqref{eq:modal_continuum_noise} with the absolute thermodynamic force-sensitivity limit in Eq.~\eqref{SFF_min_minimization_opt_2}, we define
\begin{equation}
\eta_n\equiv\frac{S_\mathrm{th}^{\rm min}(\omega)}{S_\mathrm{th}^{(n)}(\omega)}=\frac{k''({\bf w}_{\rm opt},\omega)}{k_n''(\omega)}\leq1, \label{eq:modal_compliance_fraction}
\end{equation}
quantifying how closely an estimator using only mode $n$ approaches the absolute limit. 

Measurements of several mechanical several mechanical modes could be employed to improve the force sensitivity, approaching closer to $S_\mathrm{th}^{\rm min}(\omega)$. We consider an estimator combining the individual modal weightings as ${\bf w}=\sum_n a_n{\bf w}_n$, with $\sum_n a_n=1$. Its thermal-force noise is
\begin{equation}
S_\mathrm{th}({\bf w},\omega)=\frac{4k_BT}{\omega}\sum_{n,m}a_n^*k_{nm}''(\omega)a_m,
\end{equation}
where the intermodal loss-stiffness is
\begin{equation}
k_{nm}''(\omega)=\int_V\boldsymbol\epsilon^*({\bf w}_n):{\bf C}''({\bf r},\omega):\boldsymbol\epsilon({\bf w}_m)\,dV.
\end{equation}
Even when the eigenmodes diagonalise the storage stiffness, so that $k_{nm}'(\omega) = 0$, they need not diagonalise the loss stiffness. The off-diagonal terms, $k_{nm}''(\omega)$ with $n \neq m$, quantify correlations between the thermal-force fluctuations of different eigenmodes~\cite{Levin1998}. These correlations must be accounted for when optimally combining measurements of the modes.

Thermal-force noise associated with different mechanical modes is uncorrelated when $k_{nm}''=0$ for $n\neq m$, as occurs, for example, for proportional structural or viscous damping~\cite{Levin1998}. For any subset ${\cal A}$ of such modes, minimizing the thermal-force noise over their combination gives the optimal modal coefficients
\begin{equation}
a_{n,\mathrm{opt}}=\frac{1/k_n''(\omega)}{\displaystyle\sum_{m\in{\cal A}}1/k_m''(\omega)}=\frac{\eta_n}{\displaystyle\sum_{m\in{\cal A}}\eta_m}.
\end{equation}
The minimum thermal-force noise achievable using this subset is
\begin{equation}
S_\mathrm{th}^{({\cal A})}(\omega)=\frac{S_\mathrm{th}^{\rm min}(\omega)}{\displaystyle\sum_{n\in{\cal A}}\eta_n}.
\end{equation}
Thus, the sum of the $\eta_n$ for the selected modes quantifies how closely their optimal combination approaches the absolute thermodynamic limit. For a complete set of modes that diagonalises the dissipation, $\sum_n\eta_n=1$, and their optimal combination attains the absolute limit.

For such dissipation-orthogonal modes, a single mode approaches the absolute limit when its inverse estimator loss stiffness dominates the sum over all modes. Thus, achieving a high mechanical quality factor, such that one eigenmode dominates the mechanical response at the frequency of interest,  is not by itself sufficient to approach the absolute thermodynamic limit. For spatially uniform structural damping, ${\bf C}''({\bf r},\omega)=\phi(\omega){\bf C}'({\bf r},\omega)$, we have $k_n''=\phi(\omega)k_n'$, so the corresponding criterion is that the mode dominates the signal-weighted elastic compliance calculated using ${\bf C}'({\bf r},\omega)$. If the storage stiffness is frequency independent, this is equivalent to the mode dominating the static compliance of the real body.

\section{Sensitivity of eigenmode measurement with common mechanical resonators}
\label{sec:supp_eigenmode_exs}

We now apply the results from the main text to eigenmode-based sensing with an Euler-Bernoulli cantilever and two different force distributions.
In each case, we compare the absolute thermodynamic force sensitivity to that obtained when the measurement is restricted to the fundamental mechanical eigenmode. This provides a direct connection between the absolute limits developed here and the modal force sensitivities more commonly considered in mechanical sensing experiments.

\subsection{Cantilever subject to a transverse tip force}

We first consider a uniform Euler--Bernoulli cantilever similar to that treated in Section~\ref{sec:cant_nonuni_loss}, with length $L$, cross-sectional area $A$, second moment of area $I$, and density $\rho$. As in Section~\ref{sec:cant_nonuni_loss}, we subject the cantilever to a transverse signal force at its free end. For this signal force, the unbiasedness condition is $w(L)=1$. Unlike Section~\ref{sec:cant_nonuni_loss}, we take the complex Young's modulus, $E(\omega)=E'(\omega)+iE''(\omega)$, to be spatially uniform, with  dissipative bending rigidity given by $D''(\omega)=E''(\omega)I$. We compare the absolute thermodynamic force sensitivity to that obtained by measuring the fundamental flexural eigenmode.

\subsubsection{Absolute thermodynamic limit}

The absolute thermodynamic force noise spectrum can be obtained directly from Eq.~\eqref{suppeq_tip_abs} by assuming that the loss tangent $\phi(x,\omega)$ is spatially uniform, with the result
\begin{equation}
S_{\rm th}^{\rm min}(\omega)=\frac{4k_BT}{\omega}\frac{3D''(\omega)}{L^3}.
\label{eq:cantilever_absolute}
\end{equation}

\subsubsection{Sensitivity of fundamental flexural mode}

We now restrict the measurement to the fundamental flexural eigenmode. In the Euler--Bernoulli approximation, the conservative transverse displacement satisfies~\cite{WeaverTimoshenkoYoung1990,Blevins1979}
\begin{equation}
D'\frac{\partial^4u}{\partial x^4}+\rho A\frac{\partial^2u}{\partial t^2}=0,
\end{equation}
with clamped boundary conditions $u(0)=u'(0)=0$ and free boundary conditions $u''(L)=u'''(L)=0$. The fundamental mode shape is
\begin{equation}
u_1(x)=\cosh\left(\frac{\beta_1x}{L}\right)-\cos\left(\frac{\beta_1x}{L}\right)-\sigma_1\left[\sinh\left(\frac{\beta_1x}{L}\right)-\sin\left(\frac{\beta_1x}{L}\right)\right],
\label{mode_shapexxx}
\end{equation}
where
\begin{equation}
\cos\beta_1\cosh\beta_1=-1,\qquad \beta_1=1.875104\ldots,\qquad \sigma_1=\frac{\cosh\beta_1+\cos\beta_1}{\sinh\beta_1+\sin\beta_1}.
\end{equation}
The resonance frequency is $\omega_1=(\beta_1/L)^2\sqrt{D'/(\rho A)}$. Since the signal is a transverse point force at the tip, the unbiased estimator weighting field associated with measurement of this mode is
\begin{equation}
w_1(x)=\frac{u_1(x)}{u_1(L)}.
\end{equation}
Substituting into the one-dimensional estimator loss-stiffness of Eq.~\eqref{eq:dd_string_loss_reduction_supp} gives
\begin{equation}
k''(w_1,\omega)=D''(\omega)\int_0^L|w_1''(x)|^2\,dx=\frac{\beta_1^4D''(\omega)}{4L^3}=3.09059\ldots\,\frac{D''(\omega)}{L^3}.
\label{eq:cantilever_modal_loss_stiffness}
\end{equation}
The corresponding thermal force-noise spectrum from Eq.~(\ref{eq:modal_continuum_noise}) is then
\begin{equation}
S_{\rm th}^{(1)}(\omega)=\frac{4k_BT}{\omega}\frac{\beta_1^4D''(\omega)}{4L^3}. \label{supeq:asdgadrgdr}
\end{equation}

\subsubsection{Comparison}

Comparison of Eqs.~\eqref{eq:cantilever_absolute}~and~\eqref{supeq:asdgadrgdr} gives
\begin{equation}
\frac{S_{\rm th}^{(1)}}{S_{\rm th}^{\rm min}}=\frac{\beta_1^4}{12}=1.03020\ldots .
\label{eq:cantilever_ratio}
\end{equation}
Thus, measurement of the fundamental flexural mode of a uniform cantilever subject to a transverse tip force achieves a thermal force-noise spectrum only approximately $3\%$ above the absolute thermodynamic limit. 

\subsection{Cantilever subject to tension at its upper surface}

The close approach of the fundamental flexural mode to the absolute thermodynamic limit in the preceding example is not generic, but depends on the spatial distribution and orientation of the signal force. To illustrate this, we consider a uniform cantilever subject to a longitudinal signal force applied at its free end, at a distance $e$ above the neutral axis.
From Eq.~\eqref{eq:dd_string_vector_displacement}, the longitudinal displacement of the beam at the point of application of the signal force is
\begin{equation}
u_x(L,e)=u_\parallel(L)-eu'(L).
\label{eq:surface_tension_delta}
\end{equation}
The unbiasedness condition for the estimator weighting field is therefore
\begin{equation}
w_\parallel(L)-ew'(L)=1.
\label{eq:unbiasedness_condition}
\end{equation}
From Eq.~\eqref{eq:beam_loss_reduction_general}, its estimator loss-stiffness is
\begin{equation}
k''({\bf w},\omega)=\int_0^L\left[E''(\omega)A|w_\parallel'(x)|^2+D''(\omega)|w''(x)|^2\right]dx.
\end{equation}

\subsubsection{Absolute thermodynamic limit}

To determine the absolute thermodynamic limit, we again apply the fictitious static elasticity method described in Section~\ref{sec:opt_weight_field}. The longitudinal force $F_{\rm stat}$ applied to the upper surface of the fictitious beam produces a uniform axial force and a uniform bending moment $-eF_{\rm stat}$. The corresponding longitudinal strain and bending curvature are
\begin{equation}
u_{\parallel,{\rm fict}}'(x)=\frac{F_{\rm stat}}{E''(\omega)A},\qquad u_{\rm fict}''(x)=-\frac{eF_{\rm stat}}{D''(\omega)}.
\end{equation}
Integrating subject to the clamped boundary conditions $u_{\parallel,{\rm fict}}(0)=u_{\rm fict}(0)=u_{\rm fict}'(0)=0$ gives
\begin{equation}
u_{\parallel,{\rm fict}}(x)=\frac{F_{\rm stat}x}{E''(\omega)A},\qquad u_{\rm fict}(x)=-\frac{eF_{\rm stat}x^2}{2D''(\omega)}.
\end{equation}
The generalized displacement associated with the applied force is therefore
\begin{equation}
q_{\rm fict}=u_{\parallel,{\rm fict}}(L)-eu_{\rm fict}'(L)=F_{\rm stat}\left[\frac{L}{E''(\omega)A}+\frac{e^2L}{D''(\omega)}\right].
\label{eq:surface_tension_qfic}
\end{equation}
Normalizing the fictitious deformation by $q_{\rm fict}$ gives the optimal weighting fields $w_{\parallel,{\rm opt}}(x)=u_{\parallel,{\rm fict}}(x)/q_{\rm fict}$ and $w_{\rm opt}(x)=u_{\rm fict}(x)/q_{\rm fict}$, which satisfy the unbiasedness condition $w_{\parallel,{\rm opt}}(L)-ew_{\rm opt}'(L)=1$. Substituting into the one-dimensional estimator loss-stiffness of Eq.~\eqref{eq:beam_loss_reduction_general} gives 
\begin{equation}
k''({\bf w}_{\rm opt},\omega)=\frac{F_{\rm stat}^2}{q_{\rm fict}^2}\left[\frac{L}{E''(\omega)A}+\frac{e^2L}{D''(\omega)}\right]=\frac{F_{\rm stat}}{q_{\rm fict}}=\left[\underbrace{\frac{L}{E''(\omega)A}+\frac{e^2L}{D''(\omega)}}_\text{Fictitious compliance}\right]^{-1}.
\label{eq:surface_tension_loss_stiffness}
\end{equation}
The two terms in the fictitious compliance arise from longitudinal and transverse deformation, respectively. For a rectangular beam of thickness $h$, with the force applied at the upper surface, $e=h/2$ and $I=Ah^2/12$. Since $D''(\omega)=E''(\omega)I$, the optimal estimator loss-stiffness reduces to
\begin{equation}
k''({\bf w}_{\rm opt},\omega)= \left[\frac{L}{E''(\omega)A}+\frac{3L}{E''(\omega)A}\right]^{-1} = \frac{E''(\omega)A}{4L},
\label{eq:surface_tension_rectangular}
\end{equation}
and the absolute thermodynamic force-noise spectrum is
\begin{equation}
S_{\rm th}^{\rm min}(\omega)=\frac{4k_BT}{\omega}\frac{E''(\omega)A}{4L}.
\end{equation}
Three quarters of the fictitious compliance arises from bending and one quarter from longitudinal deformation.

\subsubsection{Sensitivity of fundamental flexural mode}

We now consider measurement of the fundamental flexural eigenmode. Since this mode has no longitudinal centerline displacement, its overlap with the signal force is determined entirely by the rotation of the free end. Using the mode shape $u_1(x)$ of Eq.~\eqref{mode_shapexxx}, the unbiased estimator weighting field is
\begin{equation}
w_1^{\rm flex}(x)=-\frac{u_1(x)}{e u_1'(L)}.
\label{eq:surface_tension_flex_weight}
\end{equation}
The weighting field differs from that in the preceding example only in its normalization. Consequently, using Eq.~\eqref{eq:cantilever_modal_loss_stiffness}, its estimator loss-stiffness is
\begin{equation}
k''(w_1^{\rm flex},\omega)=\frac{\beta_1^4D''(\omega)}{4L^3}\left|\frac{u_1(L)}{e u_1'(L)}\right|^2.
\end{equation}
Evaluating the mode shape gives
\begin{equation}
    \left|{\frac{u_1(L)}{e u_1'(L)}}\right|^2 = \frac{L^2}{e^2} 0.527769\ldots
\end{equation}
and hence, using the result from Eq.~\eqref{eq:cantilever_modal_loss_stiffness},
\begin{equation}
k''(w_1^{\rm flex},\omega)=1.63112\ldots\times\frac{D''(\omega)}{e^2L}.
\label{eq:estimator_loss_stiffness_flex_mode}
\end{equation}
The corresponding thermal force-noise spectrum is
\begin{equation}
S_\mathrm{th}^{(1,\rm flex)}(\omega)=\frac{4k_BT}{\omega}\,1.63112\ldots\times\frac{D''(\omega)}{e^2L}.
\end{equation}

\subsubsection{Comparison}

For a rectangular beam with the signal force applied at its upper surface, noting $I = Ah^2/12$ and $e=h/2$, the ratio of the fundamental-mode and absolute thermal force-noise spectra is therefore
\begin{equation}
\frac{S_{\rm th}^{(1,{\rm flex})}(\omega)}{S_{\rm th}^{\rm min}(\omega)}=1.63112\ldots\times \frac{4I}{Ae^2}=2.17483\ldots .
\label{eq:surface_tension_flex_ratio}
\end{equation}

The larger departure from the absolute thermodynamic limit than in the preceding example has two origins. First, the signal force couples to the end rotation rather than the transverse tip displacement, so that the fundamental flexural mode is less well matched to the optimal transverse weighting field. Second, the signal force also couples to longitudinal deformation, which cannot be exploited by a measurement restricted to transverse motion.

To isolate the contribution from transverse displacement measurements, we consider the minimum loss-stiffness achievable when the estimator is restricted to purely transverse weighting fields. Imposing the constraint $w_\parallel(x)=0$, the unbiasedness condition (Eq.~\eqref{eq:unbiasedness_condition}) reduces to $w'(L)=-1/e$. The corresponding generalized displacement, considering only the transverse measurement channel, is $q_{\rm fict, \perp}=-eu_{\rm fict}'(L)=\frac{e^2F_{\rm stat}L}{D''(\omega)}$. The optimal transverse weighting field is then $w_{\rm opt,\perp}(x)=-x^2/(2eL)$ which gives the corresponding estimator loss-stiffness
\begin{equation}
k''(w_{\rm opt,\perp},\omega)=\frac{D''(\omega)}{e^2L} = \frac{E''(\omega)A}{3L}.
\label{eq:k_loss_stiffness_cantilever_top_force}
\end{equation}
Comparing this result to Eq.~\eqref{eq:estimator_loss_stiffness_flex_mode} and Eq.~\eqref{eq:surface_tension_rectangular}, the fundamental flexural mode therefore has a thermal force-noise spectrum a factor of $1.63112\ldots$ above the optimum achievable using transverse motion alone, while this transverse-only optimum is itself a factor of $4/3$ above the unrestricted absolute thermodynamic limit for the rectangular beam.

For completeness, the longitudinal eigenmodes of the cantilever are~\cite{WeaverTimoshenkoYoung1990,Blevins1979}
\begin{equation}
u_{\parallel,n}(x)=\sin\left[\frac{(2n-1)\pi x}{2L}\right].
\end{equation}
These have unit-magnitude displacement at the free end, where the signal force is applied ($u_{\parallel,n}(L)= (-1)^{n-1}$). Therefore, $|w_{\parallel,n}'(x)|^2 = |u_{\parallel,n}'(x)|^2$ and their estimator loss-stiffnesses follow directly from the longitudinal contribution in Eq.~\eqref{eq:beam_loss_reduction_general}:
\begin{equation}
k''(w_n^{\rm long},\omega)=E''(\omega)A\int_0^L|u_{\parallel,n}'(x)|^2\,dx=\frac{E''(\omega)A\pi^2(2n-1)^2}{8L}.
\end{equation}
Comparing to Eq.~\eqref{eq:surface_tension_rectangular}, the fundamental longitudinal mode ($n=1$) alone therefore accounts for a fraction $8/\pi^2=0.8106\ldots$ of the longitudinal contribution to the fictitious compliance, or $2/\pi^2=0.2026\ldots$ of the total fictitious compliance for the rectangular beam. Thus, whereas longitudinal modes have no overlap with a transverse tip force, they constitute an appreciable signal channel for surface tension. The optimal estimator exploits both longitudinal and transverse deformation.

\section{Curvature of eigenmode estimator weighting fields for a dissipation-diluted slender beam}
\label{suppsec:dis_eigen}

In this Section, we derive the estimator weighting fields associated with the eigenmodes of a uniform, doubly clamped beam under tension, within the Euler--Bernoulli approximation. The exact eigenmodes of the conservative Euler--Bernoulli problem are combinations of trigonometric and hyperbolic functions~\cite{Bokaian1990}. The hyperbolic terms enforce the zero-slope boundary conditions and, in the high-tension limit, describe the bending boundary layers near the clamping points.

The eigenmode displacement fields $u_n(x)$ satisfy~\cite{Bokaian1990}
\begin{equation}
D'u_n''''(x)-T_0u_n''(x)=\mu\Omega_n^2u_n(x),
\end{equation}
where $D'$ is the elastic bending rigidity, $T_0$ is the static tensile force, $\mu$ is the mass per unit length, and $\Omega_n$ is the angular eigenfrequency of mode $n$. Expressed in terms of $x-L/2$ to make the symmetry about the longitudinal center of the beam explicit, the eigenmode solutions from Ref.~~\cite{Bokaian1990} can be written as
\begin{equation}
u_n(x)\propto
\begin{cases}
\cos[k_n(x-L/2)]-c_n\cosh[\alpha_n(x-L/2)], & n\ \mathrm{odd},\\
\sin[k_n(x-L/2)]-d_n\sinh[\alpha_n(x-L/2)], & n\ \mathrm{even},
\end{cases}
\label{eq:dd_string_exact_eigenmodes}
\end{equation}
where
\begin{equation}
c_n=\frac{\cos(k_nL/2)}{\cosh(\alpha_nL/2)},\qquad d_n=\frac{\sin(k_nL/2)}{\sinh(\alpha_nL/2)},
\label{eq:supp_cn_dn_def}
\end{equation}
and
\begin{equation}
\alpha_n=\sqrt{k_n^2+\ell_b^{-2}},\qquad \ell_b=\sqrt{\frac{D'}{T_0}}.
\label{eq:supp_alphan_lb_def}
\end{equation}
Here $k_n$ is the sinusoidal wavenumber, $\alpha_n$ is the inverse decay length associated with the hyperbolic component, and $\ell_b$ is the characteristic bending length. The wavenumbers are determined by imposing the clamped boundary conditions, giving the characteristic equations~\cite{Bokaian1990}
\begin{equation}
k_n\tan(k_nL/2)=-\alpha_n\tanh(\alpha_nL/2),\qquad n\ \mathrm{odd},
\label{eq:dd_string_symmetric_eigenvalues}
\end{equation}
and
\begin{equation}
k_n\cot(k_nL/2)=\alpha_n\coth(\alpha_nL/2),\qquad n\ \mathrm{even}.
\label{eq:dd_string_antisymmetric_eigenvalues}
\end{equation}
For the transverse point force applied at the beam center in Section~\ref{sec:dd_string} of the main text, the antisymmetric (even-numbered) modes have zero signal overlap and cannot individually provide unbiased force estimators. For the symmetric (odd-numbered) modes, the unbiased estimator weighting fields are obtained by normalizing the displacement field such that $w_n(L/2)=1$, following Section~\ref{sec:force_sens_eig}. The resulting weighting field is
\begin{equation}
w_n(x)=w_{n,\mathrm{int}}(x)+w_{n,\mathrm{clamp}}(x),\qquad n\ \mathrm{odd},
\label{eq:supp_wn_split}
\end{equation}
with interior sinusoidal component
\begin{equation}
w_{n,\mathrm{int}}(x)=\frac{1}{1-c_n}\cos[k_n(x-L/2)],
\label{eq:supp_wn_int_exact}
\end{equation}
and near-clamp bending component
\begin{equation}
w_{n,\mathrm{clamp}}(x)=\frac{c_n}{c_n-1}\cosh[\alpha_n(x-L/2)]=\frac{c_n}{2(c_n-1)}\left[e^{\alpha_n(x-L/2)}+e^{\alpha_n(L/2-x)}\right].
\label{eq:supp_wn_clamp_exact}
\end{equation}
As the tension increases, the characteristic bending length $\ell_b$ decreases, localizing the hyperbolic component and its associated bending curvature increasingly close to the clamping points~\cite{Sementilli2022,Langman2018}. In the main text, we consider the strongly dissipation-diluted regime, for which $\epsilon\equiv\ell_b/L\ll1$. For fixed mode number $n$, the wavenumbers then approach
\begin{equation}
k_n\simeq\frac{n\pi}{L-2\ell_b},
\end{equation}
where the effective reduction in length from $L$ to $L-2\ell_b$ arises from the zero-slope boundary conditions at the clamping points~\cite{Langman2018}.

To obtain the curvature expansions used in the main text, we expand the exact eigenmode expressions in the limit $\epsilon=\ell_b/L\ll1$, for fixed mode number $n$. From the eigenvalue equation, the sinusoidal wavenumber and inverse boundary-layer decay length become
\begin{equation}
k_n=\frac{n\pi}{L}\left[1+2\epsilon+4\epsilon^2+\left(8-\frac{5}{3}n^2\pi^2\right)\epsilon^3+O(\epsilon^{4})\right],\qquad \alpha_n=\frac{1}{\ell_b}\left[1+\frac{n^2\pi^2}{2}\epsilon^2+O(\epsilon^3)\right].
\label{eq:supp_kn_alphan_expansion}
\end{equation}
The second-order correction to $\alpha_n$ modifies the spatial profile of the boundary-layer deformation. For example, near the left clamp, where $x=O(\ell_b)$,
\begin{equation}
e^{-\alpha_n x}=e^{-x/\ell_b}\left[1-\frac{n^2\pi^2\epsilon^2}{2}\frac{x}{\ell_b}+O(\epsilon^3)\right],
\end{equation}
with an equivalent expression near the right clamp. Expanding the remaining coefficients of the exact eigenmode expressions and differentiating twice gives
\begin{eqnarray}
w_{n,\mathrm{int}}''(x) &=& -\frac{n^2\pi^2}{L^2}\left[\cos\left(\frac{n\pi(x-L/2)}{L}\right)+O(\epsilon)\right], \label{eq:dd_string_clamp_curvature_expansion_int_supp}\\
w_{n,\mathrm{clamp}}''(x) &=& (-1)^{(n-1)/2}\frac{n\pi}{L\ell_b}\left[\left(1+2\epsilon+4\epsilon^2\right)G(x)-\frac{n^2\pi^2\epsilon^2}{2}H(x)+O(\epsilon^3)\right], \label{eq:dd_string_clamp_curvature_expansion_clamp_supp}
\end{eqnarray}
where
\begin{equation}
G(x)=e^{-x/\ell_b}+e^{-(L-x)/\ell_b},\qquad H(x)=\frac{x}{\ell_b}e^{-x/\ell_b}+\frac{L-x}{\ell_b}e^{-(L-x)/\ell_b}. \label{eq:fnGsupp}
\end{equation}
Notably, the second-order corrections to the amplitude of the clamp curvature cancel, leaving all terms proportional to $G(x)$ with the same spatial dependence and mode-number dependence apart from the overall factor $(-1)^{(n-1)/2}n$. The first mode-dependent correction to the boundary-layer spatial profile appears at second order, through $H(x)$. We retain these terms because they determine the residual clamp curvature after combining two eigenmodes in Section~\ref{subsec:dd_string_two_modes}. For the interior curvature, only the leading-order term is required.

\section{Analytic solution for the single-mode estimator loss stiffness of a dissipation-diluted slender beam}
\label{suppsec:dd_string_analytic_loss}

In this Section, we evaluate the one-dimensional estimator loss stiffness (Eq.~\eqref{eq:dd_string_loss_reduction} of the main text, equivalently Eq.~\eqref{eq:dd_string_loss_reduction_supp} of Section~\ref{suppsec:dd_string_1d}) analytically for any symmetric ($n$ odd) eigenmode of a uniform, doubly clamped, tensioned Euler--Bernoulli beam across arbitrary values of the dilution parameter $\epsilon\equiv\ell_b/L\in(0,\infty)$. We then recover both the strongly dissipation-diluted string expansion ($\epsilon\ll 1$) and the untensioned clamped--clamped beam limit ($\epsilon\to\infty$), derive the exact string--beam crossover $\epsilon_{\mathrm{cross}}^{(n)}$, and verify the closed-form result against direct numerical quadrature.

\subsection{Exact closed-form loss stiffness for arbitrary $\epsilon$}

Starting from the exact unbiased symmetric ($n$ odd) eigenmode estimator weighting field of Section~\ref{suppsec:dis_eigen} [Eqs.~\eqref{eq:supp_wn_split}--\eqref{eq:supp_wn_clamp_exact}], we introduce the centerd longitudinal coordinate $y\equiv x-L/2\in[-L/2,L/2]$ and note that $\frac{c_n}{c_n-1}=-\frac{c_n}{1-c_n}$ in Eq.~\eqref{eq:supp_wn_clamp_exact}. Differentiating Eqs.~\eqref{eq:supp_wn_split}--\eqref{eq:supp_wn_clamp_exact} twice with respect to $x$ (with $\dd/\dd x=\dd/\dd y$) gives the exact curvature decomposition
\begin{align}
w_n''(x) &= w_{n,\mathrm{int}}''(x)+w_{n,\mathrm{clamp}}''(x), \nonumber\\
w_{n,\mathrm{int}}''(x) &= -\frac{k_n^2}{1-c_n}\cos(k_n y), \qquad
w_{n,\mathrm{clamp}}''(x) = -\frac{c_n\alpha_n^2}{1-c_n}\cosh(\alpha_n y).
\label{eq:supp_wn_curv_exact}
\end{align}
In the weak-loss regime ($D''(\omega)\ll D'$), the spatial mode shapes are well approximated by the real eigenmodes of the conservative storage operator (Eq.~\eqref{eq:dd_string_eigen_equation}), for which $k_n$, $\alpha_n$, and $c_n$ are real, so $w_n''(x)$ is real and $|w_n''(x)|^2=[w_{n,\mathrm{int}}''(x)+w_{n,\mathrm{clamp}}''(x)]^2$.
Substituting Eq.~\eqref{eq:supp_wn_curv_exact} into Eq.~\eqref{eq:dd_string_loss_reduction} (equivalently Eq.~\eqref{eq:dd_string_loss_reduction_supp}) and changing the integration variable from $x\in[0,L]$ to $y=x-L/2\in[-L/2,L/2]$ decomposes the single-mode estimator loss stiffness into three elementary spatial integrals:
\begin{align}
k_n''(\omega) &\equiv k''(w_n,\omega)
= D''(\omega)\int_0^L |w_n''(x)|^2\,\dd x \nonumber\\
&= \frac{D''(\omega)}{(1-c_n)^2}\left[k_n^4 I_{n,\mathrm{int}} + 2c_n k_n^2\alpha_n^2 I_{n,\mathrm{cross}} + c_n^2\alpha_n^4 I_{n,\mathrm{clamp}}\right],
\label{eq:supp_kn_loss_three_integrals}
\end{align}
where
\begin{align}
I_{n,\mathrm{int}} &\equiv \int_{-L/2}^{L/2}\cos^2(k_n y)\,\dd y, \qquad
I_{n,\mathrm{clamp}} \equiv \int_{-L/2}^{L/2}\cosh^2(\alpha_n y)\,\dd y, \nonumber\\
I_{n,\mathrm{cross}} &\equiv \int_{-L/2}^{L/2}\cos(k_n y)\cosh(\alpha_n y)\,\dd y.
\label{eq:supp_three_integrals_def}
\end{align}

We evaluate the interior--clamp cross integral $I_{n,\mathrm{cross}}$ first. Integrating by parts twice [equivalently verifying by direct differentiation that $\frac{\dd}{\dd y}\!\left(\frac{\alpha_n\cos(k_n y)\sinh(\alpha_n y)+k_n\sin(k_n y)\cosh(\alpha_n y)}{k_n^2+\alpha_n^2}\right)=\cos(k_n y)\cosh(\alpha_n y)$] and evaluating at $y=\pm L/2$ yields
\begin{eqnarray}
I_{n,\mathrm{cross}}
&=& \left[\frac{\alpha_n\cos(k_n y)\sinh(\alpha_n y)+k_n\sin(k_n y)\cosh(\alpha_n y)}{k_n^2+\alpha_n^2}\right]_{-L/2}^{L/2} \nonumber\\
&=& \frac{2\cos(k_n L/2)\cosh(\alpha_n L/2)}{k_n^2+\alpha_n^2}\left[\alpha_n\tanh\!\left(\frac{\alpha_n L}{2}\right)+k_n\tan\!\left(\frac{k_n L}{2}\right)\right]=0,
\label{eq:supp_In_cross_zero}
\end{eqnarray}
where the bracket vanishes identically for every $\epsilon>0$ by the symmetric-mode clamped characteristic equation (Eq.~\eqref{eq:dd_string_symmetric_eigenvalues}). Thus, whereas Section~\ref{subsec:dd_string_fundamental} of the main text bounded the cross term asymptotically for $\epsilon\ll 1$ using the Cauchy--Schwarz inequality, for the exact decomposition of Eq.~\eqref{eq:supp_wn_split} the interior and boundary-layer curvatures are strictly orthogonal across all $\epsilon\in(0,\infty)$.

To evaluate the remaining two integrals in Eq.~\eqref{eq:supp_three_integrals_def}, we introduce the dimensionless wavenumbers and amplitude ratio from Eqs.~\eqref{eq:supp_cn_dn_def}--\eqref{eq:supp_alphan_lb_def} with $\epsilon\equiv\ell_b/L$:
\begin{equation}
K_n\equiv k_n L,\qquad
A_n\equiv \alpha_n L=\sqrt{K_n^2+\epsilon^{-2}},\qquad
c_n=\frac{\cos(K_n/2)}{\cosh(A_n/2)},
\label{eq:supp_Kn_An_def}
\end{equation}
so that $A_n^2-K_n^2=\epsilon^{-2}$ and the characteristic equation~\eqref{eq:dd_string_symmetric_eigenvalues} takes the dimensionless form
\begin{equation}
K_n\tan\!\left(\frac{K_n}{2}\right)=-A_n\tanh\!\left(\frac{A_n}{2}\right),\qquad n\ \mathrm{odd}.
\label{eq:supp_char_eq_dimless}
\end{equation}
Applying the half-angle identities $\cos^2\theta=\frac{1}{2}(1+\cos 2\theta)$ and $\cosh^2\theta=\frac{1}{2}(1+\cosh 2\theta)$ to $I_{n,\mathrm{int}}$ and $I_{n,\mathrm{clamp}}$ in Eq.~\eqref{eq:supp_three_integrals_def} and using Eq.~\eqref{eq:supp_Kn_An_def} gives
\begin{align}
I_{n,\mathrm{int}} &= \int_{-L/2}^{L/2}\frac{1+\cos(2k_n y)}{2}\,\dd y=\frac{L}{2}\left(1+\frac{\sin K_n}{K_n}\right), \nonumber\\
I_{n,\mathrm{clamp}} &= \int_{-L/2}^{L/2}\frac{1+\cosh(2\alpha_n y)}{2}\,\dd y=\frac{L}{2}\left(1+\frac{\sinh A_n}{A_n}\right).
\label{eq:supp_In_int_clamp}
\end{align}
Substituting Eqs.~\eqref{eq:supp_In_cross_zero} and~\eqref{eq:supp_In_int_clamp} into Eq.~\eqref{eq:supp_kn_loss_three_integrals} and rewriting $k_n=K_n/L$ and $\alpha_n=A_n/L$ (Eq.~\eqref{eq:supp_Kn_An_def}) gives the dimensionless loss stiffness
\begin{equation}
\frac{k_n''(\omega)L^3}{D''(\omega)}
=\frac{1}{2(1-c_n)^2}\left[K_n^4\left(1+\frac{\sin K_n}{K_n}\right)+c_n^2 A_n^4\left(1+\frac{\sinh A_n}{A_n}\right)\right].
\label{eq:supp_kn_loss_raw_sum}
\end{equation}
The hyperbolic factor in the second bracket can be eliminated in two elementary steps. First, substituting $c_n=\cos(K_n/2)/\cosh(A_n/2)$ from Eq.~\eqref{eq:supp_Kn_An_def} and the double-angle identity $\sinh A_n=2\sinh(A_n/2)\cosh(A_n/2)$ yields
\begin{equation}
c_n^2\,\frac{\sinh A_n}{A_n}
=\frac{\cos^2(K_n/2)}{\cosh^2(A_n/2)}\,\frac{2\sinh(A_n/2)\cosh(A_n/2)}{A_n}
=\frac{2\cos^2(K_n/2)\tanh(A_n/2)}{A_n}.
\label{eq:supp_clamp_term_step1}
\end{equation}
Second, substituting $\tanh(A_n/2)=-(K_n/A_n)\tan(K_n/2)$ from Eq.~\eqref{eq:supp_char_eq_dimless} into Eq.~\eqref{eq:supp_clamp_term_step1} and applying $2\cos^2(K_n/2)\tan(K_n/2)=2\sin(K_n/2)\cos(K_n/2)=\sin K_n$ gives
\begin{equation}
c_n^2\,\frac{\sinh A_n}{A_n}
=-\frac{K_n\sin K_n}{A_n^2},
\qquad\Longrightarrow\qquad
c_n^2 A_n^4\left(1+\frac{\sinh A_n}{A_n}\right)=c_n^2 A_n^4-A_n^2 K_n\sin K_n.
\label{eq:supp_clamp_term_reduction}
\end{equation}
Substituting Eq.~\eqref{eq:supp_clamp_term_reduction} into Eq.~\eqref{eq:supp_kn_loss_raw_sum}, expanding $K_n^4(1+\sin K_n/K_n)=K_n^4+K_n^3\sin K_n$, and eliminating $A_n^2-K_n^2=\epsilon^{-2}$ from Eq.~\eqref{eq:supp_Kn_An_def} yields the exact closed-form single-mode estimator loss stiffness for arbitrary $\epsilon\in(0,\infty)$:
\begin{eqnarray}
\frac{k_n''(\omega)L^3}{D''(\omega)}
&=& \frac{K_n^4 + K_n^3\sin K_n + c_n^2 A_n^4 - A_n^2 K_n\sin K_n}{2(1-c_n)^2} \nonumber\\
&=& \frac{K_n^4 + c_n^2 A_n^4 - (A_n^2-K_n^2)K_n\sin K_n}{2(1-c_n)^2} \nonumber\\
&=& \frac{K_n^4 + c_n^2 A_n^4 - \epsilon^{-2} K_n \sin K_n}{2(1-c_n)^2},\qquad n\ \mathrm{odd}.
\label{eq:supp_exact_modal_loss_closed}
\end{eqnarray}

Substituting Eq.~\eqref{eq:supp_exact_modal_loss_closed} into Eq.~\eqref{eq:modal_continuum_noise} ($S_{\mathrm{th}}^{(n)}(\omega)=\frac{4k_B T}{\omega}k_n''(\omega)$) gives the exact single-mode thermal-force noise spectrum for any odd mode $n$ and arbitrary $\epsilon>0$. Dividing by the absolute thermodynamic limit of Eq.~\eqref{eq:dd_string_absolute_noise} (equivalently dividing Eq.~\eqref{eq:supp_exact_modal_loss_closed} by the optimal loss stiffness $k''(w_{\mathrm{opt}},\omega)L^3/D''(\omega)=192$ of Eq.~\eqref{eq:dd_string_absolute_loss}, via Eqs.~\eqref{SFF_min_minimization_opt_2} and~\eqref{eq:modal_continuum_noise}) yields the unapproximated single-mode thermal-force noise ratio plotted in Fig.~\ref{fig:cm_sec5_twomode}({\bf c}):
\begin{equation}
\frac{S_{\mathrm{th}}^{(n)}(\omega)}{S_{\mathrm{th}}^{\min}(\omega)}
=\frac{k_n''(\omega)}{k''(w_{\mathrm{opt}},\omega)}
=\frac{K_n^4 + c_n^2 A_n^4 - \epsilon^{-2} K_n \sin K_n}{384\,(1-c_n)^2},\qquad n\ \mathrm{odd}.
\label{eq:supp_exact_modal_noise_ratio}
\end{equation}
For arbitrary $\epsilon=\ell_b/L>0$, the dimensionless wavenumber $K_n(\epsilon)$ has no closed-form algebraic expression in $\epsilon$: whereas the exact root $K_n(\epsilon)$ remains bounded in $(n\pi,\beta_n)$ for all $\epsilon>0$, substituting the truncated small-$\epsilon$ polynomial expansion for $K_n=k_n L$ from Eq.~\eqref{eq:supp_kn_alphan_expansion} of Section~\ref{suppsec:dis_eigen} into Eqs.~\eqref{eq:supp_exact_modal_loss_closed}--\eqref{eq:supp_exact_modal_noise_ratio} causes $K_n^4$ to diverge polynomially as $\epsilon\to\infty$ rather than saturating at the untensioned beam limits of Eq.~\eqref{eq:supp_untensioned_beam_limit}. To establish the existence and uniqueness of $K_n(\epsilon)$ on each odd branch $(n\pi,\beta_n)\subset(n\pi,(n+1)\pi)$ (where $\beta_n$ is the untensioned clamped--clamped root defined in Eq.~\eqref{eq:supp_untensioned_beam_limit} below and $\cos(K/2)\neq 0$), define $F(K)\equiv K\tan(K/2)+A(K)\tanh[A(K)/2]$ with $A(K)=\sqrt{K^2+\epsilon^{-2}}$. Differentiating with respect to $K$ yields $F'(K)=\frac{K+\sin K}{2\cos^2(K/2)}+\frac{K}{A}\left[\tanh(A/2)+\frac{A}{2}\operatorname{sech}^2(A/2)\right]>0$ for all $K\in(n\pi,(n+1)\pi)$ (since $K>\pi>1\ge -\sin K$ and $A>0$). Moreover, $\lim_{K\to n\pi^+}F(K)=-\infty$, whereas $F(\beta_n)=A(\beta_n)\tanh[A(\beta_n)/2]-\beta_n\tanh(\beta_n/2)>0$ because $A(\beta_n)=\sqrt{\beta_n^2+\epsilon^{-2}}>\beta_n$ for every finite $\epsilon>0$ and $z\tanh(z/2)$ is strictly increasing for $z>0$. Hence $F(K)=0$---and equivalently the pole-free form of Eqs.~\eqref{eq:supp_Kn_An_def}--\eqref{eq:supp_char_eq_dimless},
\begin{equation}
K_n\sin\!\left(\frac{K_n}{2}\right)+\sqrt{K_n^2+\epsilon^{-2}}\,\cos\!\left(\frac{K_n}{2}\right)\tanh\!\left(\frac{1}{2}\sqrt{K_n^2+\epsilon^{-2}}\right)=0,
\label{eq:supp_char_eq_polefree}
\end{equation}
---admits a unique root $K_n(\epsilon)\in(n\pi,\beta_n)$ for every $\epsilon>0$, which is readily solved numerically and substituted directly into Eqs.~\eqref{eq:supp_exact_modal_loss_closed}--\eqref{eq:supp_exact_modal_noise_ratio}.

\subsection{Asymptotic limits and string--beam crossover}

We now extract the two physical limiting regimes directly from Eqs.~\eqref{eq:supp_exact_modal_loss_closed}--\eqref{eq:supp_exact_modal_noise_ratio}.

\paragraph{Strongly dissipation-diluted string regime ($\epsilon\ll 1$).}
For fixed odd mode number $n$ and $\epsilon\ll 1$, writing $K_n=n\pi+\delta_n$ and multiplying Eq.~\eqref{eq:supp_kn_alphan_expansion} by $L$ yields
\begin{equation}
\delta_n=n\pi\left[2\epsilon+4\epsilon^2+\left(8-\frac{5}{3}n^2\pi^2\right)\epsilon^3+O(\epsilon^4)\right].
\label{eq:supp_delta_n_series}
\end{equation}
From Eqs.~\eqref{eq:supp_kn_alphan_expansion} and~\eqref{eq:supp_Kn_An_def}, $A_n=\epsilon^{-1}[1+\frac{1}{2}n^2\pi^2\epsilon^2+O(\epsilon^3)]$, so $\cosh(A_n/2)=\frac{1}{2}e^{A_n/2}[1+O(e^{-A_n})]$. Because $n$ is odd, $\cos(K_n/2)=\cos[(n\pi+\delta_n)/2]=(-1)^{(n+1)/2}\sin(\delta_n/2)=O(\epsilon)$ by Eq.~\eqref{eq:supp_delta_n_series}; substituting into Eq.~\eqref{eq:supp_Kn_An_def} gives $c_n=\cos(K_n/2)/\cosh(A_n/2)=O(\epsilon e^{-1/(2\epsilon)})$, so $(1-c_n)^{-2}-1=O(\epsilon e^{-1/(2\epsilon)})$ and $c_n^2 A_n^4=O(\epsilon^{-2}e^{-1/\epsilon})$ are exponentially small beyond all algebraic orders in $\epsilon$. Likewise, for odd $n$, $\sin K_n=\sin(n\pi+\delta_n)=-\sin\delta_n=-\delta_n+\frac{1}{6}\delta_n^3+O(\epsilon^5)$. Substituting Eq.~\eqref{eq:supp_delta_n_series} [with $\frac{1}{6}\delta_n^3=\frac{4}{3}n^3\pi^3\epsilon^3+O(\epsilon^4)$] gives
\begin{equation}
\sin K_n=-n\pi\left[2\epsilon+4\epsilon^2+\left(8-3n^2\pi^2\right)\epsilon^3+O(\epsilon^4)\right].
\label{eq:supp_sinKn_series}
\end{equation}
Multiplying Eq.~\eqref{eq:supp_sinKn_series} by $-\epsilon^{-2}K_n=-\epsilon^{-2}n\pi[1+2\epsilon+4\epsilon^2+O(\epsilon^3)]$ (see Eq.~\eqref{eq:supp_kn_alphan_expansion}) and expanding $K_n^4=n^4\pi^4[1+2\epsilon+O(\epsilon^2)]^4$ produces the two algebraic numerator terms of Eq.~\eqref{eq:supp_exact_modal_loss_closed}:
\begin{align}
-\epsilon^{-2}K_n\sin K_n
&= \frac{2n^2\pi^2}{\epsilon}\left[1+4\epsilon+\left(12-\frac{3}{2}n^2\pi^2\right)\epsilon^2+O(\epsilon^3)\right], \nonumber\\
K_n^4 &= n^4\pi^4\left[1+8\epsilon+O(\epsilon^2)\right].
\label{eq:supp_numerator_terms_series}
\end{align}
Substituting Eq.~\eqref{eq:supp_numerator_terms_series} together with $(1-c_n)^{-2}=1+O(\epsilon e^{-1/(2\epsilon)})$ (whose product with the leading $O(\epsilon^{-1})$ numerator term gives an $O(e^{-1/(2\epsilon)})$ correction) and $c_n^2 A_n^4=O(\epsilon^{-2}e^{-1/\epsilon})$ into Eq.~\eqref{eq:supp_exact_modal_loss_closed} gives the small-$\epsilon$ expansion of the single-mode loss stiffness:
\begin{align}
\frac{k_n''(\omega)L^3}{D''(\omega)}
&= \underbrace{\frac{n^2\pi^2}{\epsilon}\left[1+4\epsilon+\left(12-\frac{n^2\pi^2}{2}\right)\epsilon^2+O(\epsilon^3)\right]}_{k''_{n,\mathrm{clamp}}(\omega)\,L^3/D''(\omega)\ \text{[cf.\ Eq.~\eqref{eq:dd_string_modal_loss_components}]}}
+ \underbrace{\frac{n^4\pi^4}{2}\left[1+6\epsilon+O(\epsilon^2)\right]}_{k''_{n,\mathrm{int}}(\omega)\,L^3/D''(\omega)\ \text{[cf.\ Eq.~\eqref{eq:dd_string_modal_loss_int}]}}
+ O\!\left(e^{-1/(2\epsilon)}\right) \nonumber\\
&= \frac{n^2\pi^2}{\epsilon}\left[1+\frac{n^2\pi^2+8}{2}\,\epsilon+\frac{5n^2\pi^2+24}{2}\,\epsilon^2+O(\epsilon^3)\right]+O\!\left(e^{-1/(2\epsilon)}\right).
\label{eq:supp_kn_loss_series}
\end{align}
Dividing Eq.~\eqref{eq:supp_kn_loss_series} by $192$ (Eq.~\eqref{eq:dd_string_absolute_loss}, equivalently expanding Eq.~\eqref{eq:supp_exact_modal_noise_ratio}) yields the corresponding expansion of the thermal-force noise ratio,
\begin{equation}
\frac{S_{\mathrm{th}}^{(n)}(\omega)}{S_{\mathrm{th}}^{\min}(\omega)}
=\frac{n^2\pi^2}{192\,\epsilon}\left[1+\frac{n^2\pi^2+8}{2}\,\epsilon+\frac{5n^2\pi^2+24}{2}\,\epsilon^2+O(\epsilon^3)\right]+O\!\left(e^{-1/(2\epsilon)}\right),
\label{eq:supp_modal_noise_series}
\end{equation}
extending Eq.~\eqref{eq:dd_string_noise_ratio} of the main text. The leading $O(\epsilon^{-1})$ terms in Eqs.~\eqref{eq:supp_kn_loss_series}--\eqref{eq:supp_modal_noise_series} recover Eqs.~\eqref{eq:dd_string_modal_loss} and~\eqref{eq:dd_string_noise_ratio}. At first subleading order in Eq.~\eqref{eq:supp_kn_loss_series}, the $\frac{1}{2}n^4\pi^4$ piece arises from the interior bending curvature (Eq.~\eqref{eq:dd_string_modal_loss_int}, obtained by integrating the leading term of Eq.~\eqref{eq:dd_string_clamp_curvature_expansion_int_supp}), while the $4n^2\pi^2$ piece arises from squaring the $(1+2\epsilon)$ clamp-curvature prefactor in Eq.~\eqref{eq:dd_string_clamp_curvature_expansion_clamp_supp} (whereas the $O(\epsilon^2)$ coefficient inside brackets also incorporates the $O(\epsilon)$ wavenumber shift in Eq.~\eqref{eq:supp_wn_int_exact} and the $O(\epsilon^3)$ shift in Eq.~\eqref{eq:supp_kn_alphan_expansion}). Denoting the exact ratio Eq.~\eqref{eq:supp_exact_modal_noise_ratio} by $R_n(\epsilon)$ and the leading string asymptote Eq.~\eqref{eq:dd_string_noise_ratio} by $R_{n,\mathrm{string}}(\epsilon)\equiv n^2\pi^2/(192\epsilon)$, setting the first subleading term of the relative excess $[R_n(\epsilon)-R_{n,\mathrm{string}}(\epsilon)]/R_{n,\mathrm{string}}(\epsilon)$ in Eq.~\eqref{eq:supp_modal_noise_series} equal to $1/e$ gives the analytical departure scale $\epsilon_{1/e}^{(n)}\equiv\frac{2}{e(n^2\pi^2+8)}$ [for $n=1$, $\epsilon_{1/e}^{(1)}\simeq 0.0412$, compared with $\epsilon\simeq 0.0356$ where the exact relative excess $[R_1(\epsilon)-R_{1,\mathrm{string}}(\epsilon)]/R_{1,\mathrm{string}}(\epsilon)$ equals $1/e$].

\paragraph{Untensioned clamped--clamped beam regime ($\epsilon\to\infty$) and string--beam crossover.}
In the opposite limit of vanishing tension ($T_0\to 0$, so $\ell_b=\sqrt{D'/T_0}\to\infty$ and $\epsilon\to\infty$), we have $\epsilon^{-2}\to 0$. From Eqs.~\eqref{eq:supp_Kn_An_def}--\eqref{eq:supp_char_eq_dimless}, both $K_n$ and $A_n$ approach the untensioned clamped--clamped beam eigenvalue $\beta_n$ satisfying $\tan(\beta_n/2)=-\tanh(\beta_n/2)$ (equivalently $\cos\beta_n\cosh\beta_n=1$ for odd $n$, with $\beta_1\simeq 4.73004$, $c_1\simeq -0.13286$ for $n=1$, and $\beta_3\simeq 10.99561$, $c_3\simeq 5.792\times 10^{-3}$ for $n=3$). Taking $\epsilon^{-2}\to 0$ and $K_n,A_n\to\beta_n$ in Eqs.~\eqref{eq:supp_exact_modal_loss_closed}--\eqref{eq:supp_exact_modal_noise_ratio} yields the untensioned clamped--clamped beam loss stiffness and thermal-force noise plateau
\begin{align}
\lim_{\epsilon\to\infty}\frac{k_n''(\omega)L^3}{D''(\omega)}
&= \frac{\beta_n^4}{2}\,\frac{1+c_n^2}{(1-c_n)^2}, \qquad
c_n = \frac{\cos(\beta_n/2)}{\cosh(\beta_n/2)}, \nonumber\\
R_{\mathrm{beam}}^{(n)} &\equiv \lim_{\epsilon\to\infty}\frac{S_{\mathrm{th}}^{(n)}(\omega)}{S_{\mathrm{th}}^{\min}(\omega)}
= \frac{\beta_n^4}{384}\,\frac{1+c_n^2}{(1-c_n)^2},
\label{eq:supp_untensioned_beam_limit}
\end{align}
evaluating to $R_{\mathrm{beam}}^{(1)}=1.033659\ldots$ ($\lim_{\epsilon\to\infty}k_1''L^3/D''=198.4625\ldots$) for the fundamental mode and $R_{\mathrm{beam}}^{(3)}=38.51288\ldots\simeq 38.513$ ($\lim_{\epsilon\to\infty}k_3''L^3/D''=7394.47\ldots$) for the third mode. These two untensioned plateaus set the $\epsilon\to\infty$ ($k_{13}''\to 0$) two-mode $(1+3)$ estimator limits discussed in Section~\ref{subsec:dd_string_two_modes} of the main text: the fixed-weight ($a=3/4$) asymptote $(3/4)^2 R_{\mathrm{beam}}^{(1)}+(1/4)^2 R_{\mathrm{beam}}^{(3)}\simeq 2.99$, the optimal weight $a_{\mathrm{opt}}(\infty)=R_{\mathrm{beam}}^{(3)}/(R_{\mathrm{beam}}^{(1)}+R_{\mathrm{beam}}^{(3)})\simeq 0.974$, and the optimal two-mode plateau $[(R_{\mathrm{beam}}^{(1)})^{-1}+(R_{\mathrm{beam}}^{(3)})^{-1}]^{-1}\simeq 1.007$.

Equating the leading string asymptote $R_{n,\mathrm{string}}(\epsilon)=n^2\pi^2/(192\epsilon)$ [Eq.~\eqref{eq:dd_string_noise_ratio}] to the untensioned beam plateau $R_{\mathrm{beam}}^{(n)}$ (Eq.~\eqref{eq:supp_untensioned_beam_limit}) defines the exact string--beam asymptote crossover
\begin{equation}
\epsilon_{\mathrm{cross}}^{(n)}=\frac{n^2\pi^2}{192\,R_{\mathrm{beam}}^{(n)}}=\frac{2n^2\pi^2}{\beta_n^4}\,\frac{(1-c_n)^2}{1+c_n^2}.
\label{eq:supp_string_beam_crossover}
\end{equation}
For $n=1$, Eq.~\eqref{eq:supp_string_beam_crossover} gives $\epsilon_{\mathrm{cross}}^{(1)}\simeq 0.0497$,
where Eq.~\eqref{eq:supp_exact_modal_noise_ratio} yields $R_1(\epsilon_{\mathrm{cross}}^{(1)})\simeq 1.596$ versus $R_{1,\mathrm{string}}(\epsilon_{\mathrm{cross}}^{(1)})=R_{\mathrm{beam}}^{(1)}\simeq 1.034$. At this crossover, the relative excess above the string asymptote is $(R_1-R_{1,\mathrm{string}})/R_{1,\mathrm{string}}\simeq 54.4\%$, while normalised to the exact noise the string asymptote of Eq.~\eqref{eq:dd_string_noise_ratio} underestimates $R_1$ by $(R_1-R_{1,\mathrm{string}})/R_1=1-1.0337/1.5956\simeq 35.2\%$; as $\epsilon$ increases further, $R_{1,\mathrm{string}}(\epsilon)$ unphysically drops below unity for $\epsilon>\pi^2/192\simeq 0.0514$, and its fractional underestimate relative to $R_1$ subsequently reaches $1/e\simeq 36.8\%$ at $\epsilon\simeq 0.0526$.

\end{document}